\documentclass[a4paper,reqno]{amsart}
\usepackage[parfill]{parskip}  
\usepackage[T1]{fontenc}
\usepackage[english]{babel}
\usepackage{amssymb,bbm,enumerate}
\usepackage{bm}
\usepackage{xcolor}
\usepackage[linktocpage=true,colorlinks=true, linkcolor=blue, citecolor=red, urlcolor=green]{hyperref}
\usepackage{multirow} 
\usepackage{graphicx}
\usepackage{mathrsfs}

\usepackage{float}
\restylefloat{table}
\usepackage{tabu}
\usepackage[makeroom]{cancel}

\renewcommand{\ker}{\Ker}

\newcommand{\bb}[1]{\mathbb{#1}}
\newcommand{\mc}[1]{\mathcal{#1}}
\newcommand{\mf}[1]{\mathfrak{#1}}

\newcommand{\beq}{\begin{equation}}
\newcommand{\eeq}{\end{equation}}

\newcommand{\subheading}[1]{ \par\medskip  \noindent{\scriptsize$\bullet$}\ \textit{#1}\par }
\newcommand{\bulletpoint}{\par\noindent{\scriptsize$\bullet$}\ }

\newcommand{\vac}{|0\rangle}

\DeclareMathOperator{\End}{End}
\DeclareMathOperator{\Aut}{Aut}

\DeclareMathOperator*{\res}{Res}

\DeclareMathOperator{\ad}{ad}

\DeclareMathOperator{\Der}{Der}
\DeclareMathOperator{\Ker}{Ker}

\DeclareMathOperator{\op}{op}
\DeclareMathOperator{\Op}{Op}

\DeclareMathOperator{\genWak}{\widetilde{\operatorname{Wak}}_{\mathfrak{sl}_2}(D^\times)}
\DeclareMathOperator{\Wak}{\operatorname{Wak}_{\mathfrak{sl}_2}(D^\times)}

\newcommand{\slt}{\mathfrak{sl}_2}
\newcommand{\slth}{\widehat{\mathfrak{sl}}_2}
\newcommand{\C}{\mathbb{C}}
\newcommand{\Z}{\mathbb{Z}}

\theoremstyle{plain}
\newtheorem{theorem}{Theorem}[section]
\newtheorem{lemma}[theorem]{Lemma}

\newtheorem{proposition}[theorem]{Proposition}
\newtheorem{corollary}[theorem]{Corollary}

\theoremstyle{definition}
\newtheorem{definition}[theorem]{Definition}
\newtheorem{example}[theorem]{Example}

\theoremstyle{remark}
\newtheorem{remark}[theorem]{Remark}

\numberwithin{equation}{section}

\definecolor{light}{gray}{.9}

\usepackage{float}
\restylefloat{table}
\usepackage{mathtools}
\usepackage{tikz}
\usetikzlibrary{chains}
\usetikzlibrary{cd}
\usepackage{tkz-euclide}

\tikzset{node distance=2em, ch/.style={circle,draw,on chain,inner sep=2pt},chj/.style={ch,join},every path/.style={shorten >=4pt,shorten <=4pt},line width=1pt,baseline=-1ex}

\usepackage{datenumber}

\newcounter{dateone}
\newcounter{datetwo}

\newcommand{\difftoday}[3]{%
\setmydatenumber{dateone}{\the\year}{\the\month}{\the\day}%
\setmydatenumber{datetwo}{#1}{#2}{#3}%
\addtocounter{datetwo}{-\thedateone}%
\textcolor{red}{\the\numexpr-\thedatetwo day(s) late}
}

\title{Generalized Wakimoto modules and opers: $\slt$}

\author{Andrea Raimondo}

\address{Dipartimento di Ingegneria Gestionale, dell’Informazione e della Produzione, Universit\`a di Bergamo, Italy, and INFN, Sezione di Milano-Bicocca, Piazza della Scienza 3, 20126 Milano, Italy.} \email{andrea.raimondo@unibg.it}

\begin{document}

\pagestyle{plain}

\begin{abstract}
We construct a generalized Wakimoto realization of the affine vertex algebra $V_k(\mathfrak{sl}_2)$ at arbitrary level, equivariant under formal changes of coordinates. At the critical level, the resulting modules are naturally parametrized by $\mathfrak{sl}_2$-oper connections on the punctured formal disc $D^\times$, extending the standard parametrization by Miura opers. We construct vertex-algebra automorphisms whose induced twists of generalized Wakimoto modules correspond to upper-unipotent gauge transformations of oper connections. Under the Feigin--Frenkel identification, the central-character map extends the Miura transformation to a surjective map onto the space of $\mathfrak{sl}_2$-opers on $D^\times$, and its fibers are precisely the orbits of these twists. We also classify the modules in each fiber up to isomorphism: two generalized Wakimoto modules with the same central character are isomorphic if and only if their associated Cartan connections are related by a scalar gauge transformation.
\end{abstract}

\maketitle

\tableofcontents

\section{Introduction}
The Wakimoto realization expresses affine Kac--Moody currents in terms of free fields, providing families of representations known as Wakimoto modules. Originally constructed by Wakimoto for $\widehat{\mathfrak{sl}}_2$ and extended by Feigin and Frenkel to general simple Lie algebras \cite{Wakimoto1986,FeiginFrenkel1988}, these representations have important applications in representation theory and conformal field theory, including the derivation of character formulas for critical-level representations \cite{Frenkel2005} and the construction of conformal blocks and solutions of the Knizhnik--Zamolodchikov equations \cite{FeiginFrenkelReshetikhin1994}. 
Of particular relevance here is the appearance of critical-level Wakimoto modules in the Feigin--Frenkel description of the critical center in terms of opers \cite{Frenkel2005,fr07}. 

Our aim is to attach a critical-level module of Wakimoto type to each $\slt$-oper connection on the punctured formal disc, before passing to the gauge quotient. We obtain these modules from a generalized Wakimoto homomorphism defined uniformly in the level and equivariant under formal changes of coordinates. We begin by recalling the standard construction.

\subsection*{The standard Wakimoto construction for $\slt$}
Let $k\in\C$, and let $V_k(\mathfrak{sl}_2)$ be the universal $\slt$ vertex algebra of level $k$, with standard generators $e,h,f$. Let $M$ be the Weyl vertex algebra, generated by $a,a^*$, and let $\pi^{k+2}_0$ be the Heisenberg vertex algebra generated by $b$. The standard Wakimoto homomorphism \cite{FrenkelBenZvi2004,Frenkel2005,fr07}
\[
\omega_k:V_k(\mathfrak{sl}_2)
\longrightarrow M\otimes\pi^{k+2}_0
\]
is given by
\begin{align*}
\omega_k(e)&=a,\\
\omega_k(h)&=-2:a^*a:+b,\\
\omega_k(f)&=-:(a^*)^2a:+k\partial a^*+ba^*.
\end{align*}
At the critical level $k=-2$, the Heisenberg factor becomes commutative, and a Laurent series $u\in\mc K=\mathbb C((z))$ defines a one-dimensional
$\pi^0_0$-module $\mathbb C_u$, on which the field $b(z)$ acts as $u(z)\operatorname{Id}$. The corresponding critical Wakimoto module is
$$\mc W_{(u)}=M\otimes\C_u,$$
with $\slth$-module structure induced by the critical Wakimoto map $\omega_{-2}$. 

Critical level Wakimoto modules and the critical center admit compatible geometric descriptions in terms of Miura opers and opers, respectively. For a simple Lie algebra $\mathfrak g$, critical Wakimoto modules for $\widehat{\mathfrak g}$ are naturally parametrized by Miura opers on $D^\times$ on the Langlands dual Lie algebra ${}^L\mathfrak g$, where $D^\times=\operatorname{Spec}\mc K$ is the punctured formal disc. On the other hand, the Feigin--Frenkel theorem canonically identifies the center $Z_{\kappa_c}(\widehat{\mathfrak g})$ of the completed enveloping algebra at the critical level with the algebra of functions on the space of ${}^L\mathfrak g$-opers on $D^\times$. These descriptions are compatible: the central character of a Wakimoto module is determined by the Miura transformation \cite{Frenkel2005,fr07}. We now describe these identifications explicitly in the $\slt$ case, where the Langlands dual Lie algebra is again $\slt$ and opers are naturally identified with projective connections.

The scalar field $u(z)$ appearing in the Wakimoto module $\mc{W}_{(u)}$ admits a geometric interpretation, which comes from formal coordinate changes. At any level, the vertex algebras appearing in the standard Wakimoto construction admit natural quasi-conformal structures, which are preserved by $\omega_k$ and provide the transformation laws for the fields. It follows from this that at critical level the field $u(z)$ transforms as the coefficient of a connection on $\Omega^{-1}(D^\times)$: equivalently, the family $\operatorname{Wak}_{\mathfrak{sl}_2}(D^\times)$ of critical Wakimoto modules is naturally parametrized by $\operatorname{Conn}(\Omega^{-1}(D^\times))$. Setting $p=-u/2$, the connection $\partial_z+u(z)$ on $\Omega^{-1}(D^\times)$ determines the connection $\partial_z+p(z)$ on $\Omega^{1/2}(D^\times)$, and hence the $\slt$-Miura oper represented by
$$
\nabla=
\partial_z+
\begin{pmatrix}
p(z)&0\\
1&-p(z)
\end{pmatrix},
$$
where the latter identification follows from the transformation laws of Miura opers.

In the $\mathfrak{sl}_2$ case, the completed critical center $Z_{-2}(\slth)$ is topologically generated by the modes of the critical Segal--Sugawara field. Under the Wakimoto realization, this field acts on $\mc W_{(u)}$ by the scalar field
$$q(z)=\frac14u(z)^2-\frac12u'(z),$$
which therefore determines the central character of
$\mc W_{(u)}$. The Feigin--Frenkel theorem gives the canonical isomorphisms
$$Z_{-2}(\slth)\simeq \operatorname{Fun}\operatorname{Op}_{\slt}(D^\times) \simeq \operatorname{Fun}\operatorname{ProjConn}(D^\times),
$$
from which it follows that continuous central characters are naturally identified with $\mathfrak{sl}_2$-opers, or equivalently with projective connections.  Under these identifications, assigning to $\mc W_{(u)}$ its central
character gives the composition
\beq\label{intro:miura u}
\partial_z+u(z)
\longmapsto
\mc W_{(u)}
\longmapsto
\partial_z^2-
\left(\frac14u(z)^2-\frac12u'(z)\right).
\eeq
This construction has a geometric counterpart in terms of opers. Recall that the space of $\mathfrak{sl}_2$-opers on
$D^\times$ is the gauge quotient
$$\operatorname{Op}_{\slt}(D^\times)=\operatorname{op}_{\slt}(D^\times)/N_+(\mc K),$$
where $\operatorname{op}_{\slt}(D^\times)$ is the space of oper  connections (or Drinfeld-Sokolov operators)
$$
\nabla^{\op}_{(p,r)}=\partial_z+
\begin{pmatrix}
p(z)&r(z)\\
1&-p(z)
\end{pmatrix}
,
\qquad p,r\in\mc K,
$$
and $N_+(\mc K)$ acts by upper-unipotent gauge transformations \cite{DS85,bedr02,fr07}.
The preceding identifications fit into the following
commutative diagram.
$$
\begin{tikzcd}[column sep=large,row sep=large]
\operatorname{Conn}\bigl(\Omega^{-1}(D^\times)\bigr)
  \arrow[rr, "\sim"]
  \arrow[d, "\sim"']
&&
\operatorname{Conn}\bigl(\Omega^{1/2}(D^\times)\bigr)
  \arrow[d, "\sim"]
\\
\operatorname{Wak}_{\mathfrak{sl}_2}(D^\times)
  \arrow[rr, "\sim"]
  \arrow[d]
&&
\operatorname{MOp}_{\mathfrak{sl}_2}(D^\times)
  \arrow[d]
\\
\operatorname{Hom}_c
  \bigl(Z_{-2}(\widehat{\mathfrak{sl}}_2),\mathbb C\bigr)
  \arrow[rr, "\sim"]
  \arrow[dr, "\sim"']
&&
\operatorname{Op}_{\mathfrak{sl}_2}(D^\times)
  \arrow[dl, "\sim"]
\\
& \operatorname{ProjConn}(D^\times) &
\end{tikzcd}
$$
The arrow from Wakimoto modules to continuous central characters assigns to each module its central character. The space $\operatorname{MOp}_{\slt}(D^\times)$ is the space of Miura
opers, which is identified with the $r=0$ subspace of $\operatorname{op}_{\slt}(D^\times)$. The composite of the two vertical arrows in the right-hand
column is the Miura transformation, represented -- in local coordinates --  by
$$
\partial_z+p(z)
\longmapsto 
\nabla^{\op}_{(p,0)}
\longmapsto
\left[\nabla^{\op}_{(p,0)}\right]=\left[\nabla^{\op}_{(0,p^2+p')}\right]
$$
where the last operator is the canonical representative of the underlying oper. Under the identification of $\mathfrak{sl}_2$-opers with projective connections, this becomes
$$\partial_z+p(z) \longmapsto\partial_z^2-\bigl(p(z)^2+p'(z)\bigr),$$
which is consistent with \eqref{intro:miura u} after the substitution $p=-u/2$. All arrows in the diagram are equivariant with respect to formal changes of coordinates.

\subsection*{The generalized Wakimoto construction for $\slt$}
The Miura transformation is not surjective over $\mc K=\C((z))$,  as shown by the following elementary argument: if $\partial^2_z-q(z)$ is a projective connection on $D^\times$ with
$$q(z)=\frac{a}{z^{2m+1}}+O(z^{-2m}),\qquad a\neq 0,m\geq 1,$$
then there is no $p\in\mc{K}$ such that $q=p^2+p'$. Consequently, not every continuous character of the critical center is realized by a standard Wakimoto module.

This limitation is relevant to quantum integrable systems, where Wakimoto modules enter Bethe Ansatz constructions. In particular, Feigin and Frenkel explicitly identify the obstruction caused by a third-order pole when discussing a possible Bethe Ansatz construction for quantum KdV models \cite[Section~5.5]{FF}. We focus here on the local generalized Wakimoto construction and its compatibility with the geometry of oper connections. Applications to Gaudin models and Bethe Ansatz constructions are not pursued in this paper.

A concrete starting point for the present work was the critical-level realization introduced by Adamovi\'c, L\"u and Zhao \cite{AdamovicLuZhao2016} to construct non-degenerate Whittaker modules for $\slth$. Their application involves central parameters with a pole of order three, which lie outside the image of the standard Miura transformation. More generally, the underlying realization allows an arbitrary scalar central parameter $q(z)\in\mc K$, thus providing affine modules realizing every continuous character of the completed critical center. Through the Feigin--Frenkel description of the center, these parameters correspond to $\slt$-opers expressed in canonical form. For the coordinate action on oper connections considered here, the canonical form is not preserved: a change of coordinates generally introduces a Cartan component.

For the purposes of the present work, it is moreover important to retain the freedom to choose other representatives of an oper. In the analysis of singularities, it can be advantageous to work with noncanonical representatives having both Cartan and positive-root components, for instance to reduce pole orders at prescribed points \cite{MR1}. Such representatives also occur in the study of $\lambda$-opers associated with affine Gaudin models \cite{MMR25}.

To associate a Wakimoto module to each oper connection at critical level, we construct, for arbitrary $k$, a generalized Wakimoto realization\footnote{The term ``generalized Wakimoto realization'' is also used for constructions associated with arbitrary parabolic subalgebras of a simple Lie algebra \cite{DeBoerFeher1997}; see also \cite{Frenkel2005}. Here we use the term in a different sense, referring to the extension of the standard $\widehat{\mathfrak{sl}}_2$ construction introduced below.}  
$$\widetilde\omega_k: V_k(\mathfrak{sl}_2)\longrightarrow \operatorname{Loc}M\otimes\pi^{k+2}_0\otimes\operatorname{Witt}^{k+2}_0.$$
Here $\operatorname{Loc}M$ is the localization of the Weyl vertex algebra obtained by adjoining an inverse of $a$, while $\operatorname{Witt}^{k+2}_0$ is generated by $d$ with
$$[d_\lambda d]=(k+2)(\partial d+2\lambda d).$$
The images of the affine generators are
\begin{align*}
\widetilde\omega_k(e)&=a,\\
\widetilde\omega_k(h)&=-2:a^*a:+b,\\
\widetilde\omega_k(f)&=-:(a^*)^2a:+k\partial a^*+ba^*+da^{-1}.
\end{align*}
The map $\widetilde\omega_k$ preserves quasi-conformal structures extending those of the standard Wakimoto realization, and hence is equivariant under formal changes of coordinates. For $k\neq-2$, it also preserves the conformal vectors.

At the critical level, both auxiliary factors are commutative. Specializing the fields $b(z)$ and $d(z)$ to scalar Laurent series $u,v\in\mc K$ gives the generalized Wakimoto modules
$$\mc W_{(u,v)}=\operatorname{Loc}M\otimes\C_u\otimes\C_v.$$
We denote this parametrized family by $\genWak$. We prove the following results.

\bulletpoint Generalized Wakimoto modules are naturally parametrized
by arbitrary $\slt$-oper connections, extending the standard
parametrization by Miura opers. Under formal coordinate changes,
$u$ transforms as the coefficient of a connection on
$\Omega^{-1}(D^\times)$ and $v$ as the coefficient of a quadratic
differential. The assignment $\mc L(u,v)=(-u/2,v)$ gives the
equivariant bijection
\[
\mc L:\genWak \xrightarrow{\sim}\operatorname{op}_{\slt}(D^\times),
\qquad
\mc W_{(u,v)} \longmapsto
\partial_z+
\begin{pmatrix}
-\frac12u(z)&v(z)\\
1&\frac12u(z)
\end{pmatrix}.
\]
The standard Wakimoto module $\mc W_{(u)}$ is naturally a submodule of $\mc W_{(u,0)}$ via the inclusion $M\subset\operatorname{Loc}M$.

\bulletpoint We construct vertex-algebra automorphisms whose induced action on generalized Wakimoto modules coincides, under the above parametrization, with the upper-unipotent gauge action on oper connections.
After adjoining a commutative vertex algebra $\mc S$ generated by
$s$, we define an automorphism $U_s$ which fixes $a$, $s$, and the
Heisenberg and Witt factors, and sends
\[
a^*\longmapsto a^*+sa^{-1}.
\]
Its action on the critical generalized Wakimoto fields is
\begin{align*}
U_s\bigl(\widetilde\omega_{-2}(e)\bigr)&=a,\\
U_s\bigl(\widetilde\omega_{-2}(h)\bigr)&=-2:a^*a:+b-2s,\\
U_s\bigl(\widetilde\omega_{-2}(f)\bigr)&=-:(a^*)^2a:-2\partial a^*  +(b-2s)a^*+(d+bs-s^2-\partial s)a^{-1}.
\end{align*}
The transformed fields therefore retain the generalized Wakimoto
form, with modified auxiliary parameters.
After scalar specialization $s(z)=\sigma(z)$, twisting the module action gives the transformation
$$\mc{W}_{(u,v)}\mapsto \mc{W}_{G_\sigma(u,v)},$$
where
$$G_\sigma(u,v)=\bigl(u-2\sigma,\,v+u\sigma-\sigma^2-\sigma'\bigr),\qquad \sigma\in\mc K.$$
We denote the resulting group of transformations by $G_{\mc K}$. The correspondence $\mathcal L$ intertwines $G_\sigma$ with the gauge transformation $\exp(\sigma e)$ on oper connections. Both actions are compatible with formal coordinate changes when $\sigma$ transforms as the coefficient of a one-form.  Thus $\mathcal L$ induces a bijection
$$\overline{\mathcal L}:\frac{\genWak}{G_{\mc K}}\xrightarrow{\;\;\sim\;\;}\frac{\operatorname{op}_{\slt}(D^\times)}{N_+(\mc K)}=\operatorname{Op}_{\slt}(D^\times),$$
which is equivariant with respect to formal changes of coordinates.

\bulletpoint The map sending each generalized Wakimoto module to its central character is surjective, and its fibers are precisely the $G_{\mc K}$-orbits. The critical Segal--Sugawara field acts on $\mc W_{(u,v)}$ by the scalar field
$$C_{(u,v)}(z)=\frac14u(z)^2-\frac12u'(z)+v(z).$$
For $(p,r)=\mc L(u,v)$, this is precisely the coefficient $p^2+p'+r$ of the oper in canonical form. Thus the projective connection determined by the central character agrees with the one obtained by gauge reduction.

The above described correspondences are summarized by the following commutative diagram.
\[
\begin{tikzcd}[column sep=1.5em,row sep=large]
\operatorname{Conn}\bigl(\Omega^{-1}(D^\times)\bigr)
\times\Omega^2(D^\times)
  \arrow[rr, "\mathcal L", "\sim"']
  \arrow[d, "\sim"']
&&
\operatorname{Conn}\bigl(\Omega^{1/2}(D^\times)\bigr)
\times\Omega^2(D^\times)
  \arrow[d, "\sim"]
\\
\genWak
  \arrow[rr, "\mathcal L", "\sim"']
  \arrow[d, two heads]
&&
\operatorname{op}_{\mathfrak{sl}_2}(D^\times)
  \arrow[d, two heads]
\\
\genWak/G_{\mc K}
  \arrow[rr, "\overline{\mathcal L}", "\sim"']
  \arrow[d, "\overline\Phi", "\sim"']
&&
\operatorname{op}_{\mathfrak{sl}_2}(D^\times)/N_+(\mc K)
  \arrow[d, equals]
\\
\operatorname{Hom}_c
  \bigl(Z_{-2}(\widehat{\mathfrak{sl}}_2),\mathbb C\bigr)
  \arrow[rr, "\sim"]
  \arrow[dr, "\sim"']
&&
\operatorname{Op}_{\mathfrak{sl}_2}(D^\times)
  \arrow[dl, "\sim"]
\\
& \operatorname{ProjConn}(D^\times) &
\end{tikzcd}
\]
All maps are compatible with formal coordinate changes.
The lower triangle is the same as in the standard construction.

\bulletpoint The quotient $\genWak/G_{\mc K}$ classifies generalized Wakimoto modules by central character, not up to isomorphism. Using Friedan--Martinec--Shenker (FMS) bosonization to construct intertwiners, and comparing the action of the Cartan modes, we prove that
$$\mc W_{G_\sigma(u,v)}\simeq\mc W_{(u,v)}\quad\Longleftrightarrow\quad\sigma\in\mathbb Z z^{-1}+\mc O.$$
Since $p=-u/2$, the transformation $G_\sigma$ sends the associated connection $\partial_z+p$ on $\Omega^{1/2}(D^\times)$ to $\partial_z+p+\sigma$. This shift is a scalar gauge transformation exactly when $\sigma=-g'/g$ for some $g\in\mc K^\times$, or equivalently when $\sigma\in\mathbb Z z^{-1}+\mc O$. Thus two generalized Wakimoto modules are isomorphic if and only if their associated $\slt$-opers coincide and their associated connections on $\Omega^{1/2}(D^\times)$ are gauge equivalent. More precisely, we obtain a canonical bijection
$$ \frac{\genWak}{\sim}\;\simeq\; \frac{\operatorname{Conn}\bigl(\Omega^{1/2}(D^\times)\bigr)}{\mc K^\times}\times\operatorname{Op}_{\slt}(D^\times),$$
where $\sim$ denotes isomorphism of $\slth$-modules and $\mc K^\times$ acts by scalar gauge transformations.

The paper is organized as follows. Section~\ref{sec:fd} develops the finite-dimensional model that motivates the affine construction. In Sections~\ref{sec:genwak} and~\ref{sec:transformations} we introduce the generalized Wakimoto realization at arbitrary level and study its behaviour under formal changes of coordinates. Section~\ref{sec:wakimoto-oper} relates the critical-level modules to $\slt$-oper connections, and Section~\ref{sec:automorphism} realizes the gauge action on these connections through twists of the corresponding modules. In Section~\ref{sec:center} we describe their central characters and identify the fibers of the central-character map.

Section~\ref{sec:bosonization} recalls Friedan--Martinec--Shenker bosonization and compares our realization with two earlier constructions: the noncritical realization of Semikhatov \cite{Semikhatov1994}, following the presentation of Adamovi\'c \cite{Adamovic2019}, and the critical-level realization of Adamovi\'c, L\"u and Zhao \cite{AdamovicLuZhao2016}. Finally, in Section~\ref{sec:isomorphism} we construct explicit intertwiners, classify the modules in $\genWak$ up to isomorphism, and use the intertwiners to identify highest weight vectors in suitable FMS sectors.

\section{Finite dimensional case}\label{sec:fd}

We begin with a finite-dimensional analogue of the construction developed below.
\subsection{Realization of $\slt$ on pseudodifferential operators.}
Let
$$\slt=\C f\oplus\C h\oplus\C e, \qquad [h,e]=2e,\qquad [h,f]=-2f,\qquad [e,f]=h.$$
There is a well-known family of highest weigh $\slt$-modules, realized as differential operators on the space of polynomials in one variable, say $\C[y]$. Explicitly, one has
\begin{subequations}\label{slt finite diff}
\begin{align}
\rho_{(b)}(e)&=\partial_y,\\
\rho_{(b)}(h)&=-2y\partial_y+b,\\
\rho_{(b)}(f)&=-y^2\partial_y+by,
\end{align}
\end{subequations}
where $b\in\C$. We now construct a family of $\slt$-Whittaker modules using pseudodifferential operators.  Recall \cite{Ko78} that a $\slt$-module $V$ is a Whittaker module if there exist $v\in V$ and $\gamma\in \C$ such that
$$ev=\gamma v,\qquad U(\slt)v=V.$$
The vector $v$ is called Whittaker vector; if  $\gamma\neq 0$ the Whittaker module $V$ is said to be non-degenerate.  The formalism of pseudodifferential operators that we need can be found, for instance, in \cite{miwa2000solitons}: given a function $F$ of $y$ and $n\in\bb{Z}$, we denote by $\partial_y^n F$ the composition of the operator of multiplication by $F$ with the operator $\partial_y^n$. We have:
\beq\label{de n F}
\partial_y^n F
=
\sum_{k\geq0}
{n\choose k}F^{(k)}\partial_y^{n-k},
\eeq
where
\beq\label{binom n Z}
{n\choose k}=\frac{\prod_{j=0}^{k-1}(n-j)}{k!}.
\eeq
Note that the above quantity makes sense also for $n\in\C$. For $n\in\Z_{\geq0}$ the sum in \eqref{de n F} is finite, otherwise it is in general
infinite. For example,
\[
\partial_y^{-1}F
=
\sum_{k\geq0}
(-1)^kF^{(k)}\partial_y^{-k-1},
\]
and, in particular,
\beq\label{de-1 y de}
\partial_y^{-1}y=y\partial_y^{-1}-\partial_y^{-2}.
\eeq
The above identities hold in the algebra of formal pseudodifferential operators. We now specify an action of these
operators on the vector space
\[
V_\gamma=\C[y]e^{\gamma y},
\qquad
\gamma\in\C^\times.
\]
The operator $\partial_y$ acts on $V_\gamma$ by differentiation. We
define the action of $\partial_y^{-1}$ on the basis
$\{y^ke^{\gamma y}\}_{k\geq0}$ by
\beq\label{de -1 yk}
\partial_y^{-1} \left(y^ke^{\gamma y}\right)=\left( \sum_{s=0}^k \frac{(-1)^s s!}{\gamma^{s+1}} {k\choose s} y^{k-s} \right)e^{\gamma y},
\eeq
from which it follows that
\[\partial_y\partial_y^{-1}=\partial_y^{-1}\partial_y=1\]
as operators on $V_\gamma$. We can now consider the following realization of $\slt$ on
$V_\gamma$. Let
\beq\label{pi(b,d) fd}
\rho_{(b,d)}:\slt\to\End(V_\gamma)
\eeq
be defined by
\begin{subequations}\label{slt finite pseudo}
\begin{align}
\rho_{(b,d)}(e)&=\partial_y,\\
\rho_{(b,d)}(h)&=-2y\partial_y+b,\\
\rho_{(b,d)}(f)&=-y^2\partial_y+by+d\partial_y^{-1}.
\end{align}
\end{subequations}
For $d=0$ the realization \eqref{slt finite pseudo} reduces to \eqref{slt finite diff}, that is $\rho_{(b,0)}=\rho_{(b)}$.
In this case one can also consider $\gamma=0$, and the submodule in $V_0$ generated by $1$  is a highest weight $\slt$-module of highest weight $b$. For $d\neq0$, the map \eqref{pi(b,d) fd} requires $\gamma\neq0$, since the
action of $\partial_y^{-1}$ on $V_\gamma$ was defined above only for $\gamma\in\C^\times$.

\begin{proposition}
Let $\gamma\in\C^\times$. For every $b,d\in\C$, the assignment \eqref{slt finite pseudo}
defines a $\slt$-module structure on $V_\gamma$. Moreover,
$e^{\gamma y}$ is a Whittaker vector:
$$\rho_{(b,d)}(e)\,e^{\gamma y}=\gamma e^{\gamma y}.$$
and $V_\gamma$ is a non-degenerate Whittaker module. The Casimir element
$$C=\frac12\left(ef+fe+\frac12h^2\right)$$
of $\slt$ acts on $V_\gamma$ as
\beq\label{pi_{b,d}(C)}
\rho_{(b,d)}(C)=\left(\frac{b^2}{4}+\frac b2+d\right)\text{Id}.
\eeq
\end{proposition}

\begin{proof}
We only need to verify the effect of the additional pseudodifferential term $d\partial_y^{-1}$. Since $[\partial_y,\partial_y^{-1}]=0$ we have $[e,d\partial_y^{-1}]$=0 and therefore $[e,f]=h$. Moreover, using \eqref{de-1 y de} we get
\[[y\partial_y,\partial_y^{-1}]=y\partial_y\partial_y^{-1}-\partial_y^{-1}y\partial_y=y-(y\partial_y^{-1}-\partial_y^{-2})\partial_y=\partial_y^{-1},\]
and hence
\[
[h,d\partial_y^{-1}] =-2d[y\partial_y,\partial_y^{-1}]= -2d\partial_y^{-1}.
\]
Together with the usual differential-operator relations, this gives $[h,f]=-2f.$
Thus \eqref{slt finite pseudo} defines a representation of $\slt$.  The vector $e^{\gamma y}$ is a Whittaker vector, and it generates $V_\gamma$  under the action of $h$. Therefore, $V_\gamma$ is a (non-degenerate, since $\gamma\neq 0$) Whittaker module.  Finally, using
$$C=fe+\frac12h+\frac14h^2,$$
we obtain
$$\rho_{(b,d)}(C)=\left(-y^2\partial_y+by+d\partial_y^{-1}\right)\partial_y+\frac12(-2y\partial_y+b)+\frac14(-2y\partial_y+b)^2, $$
from which \eqref{pi_{b,d}(C)} follows.
\end{proof}

\subsection{Isomorphisms of representations \eqref{pi(b,d) fd}}
The family of realizations \eqref{pi(b,d) fd} is stable under a natural
family of automorphisms of the algebra of formal pseudodifferential
operators. For $s\in\C$, consider the automorphism $U_s$ defined on the
generators by
\beq\label{Us fin generators}
U_s(\partial_y^n)=\partial_y^n,\qquad n\in\Z,
\qquad
U_s(y)=y+s\partial_y^{-1}.
\eeq
Let
$$G_s:\C^2\longrightarrow\C^2, \qquad G_s(b,d)=(b-2s,d+bs+s-s^2).$$

\begin{proposition}
Let $\gamma\in\C^\times$.  For every $s\in\C$ and $(b,d)\in\C^2$:
\begin{enumerate}
\item The automorphism $U_s$ maps the realization
$\rho_{(b,d)}$ to the realization $\rho_{G_s(b,d)}$, namely
\beq\label{finite Us}
U_s\left(\rho_{(b,d)}(x)\right) = \rho_{G_s(b,d)}(x), \qquad x\in\slt.
\eeq

\item The automorphism $U_s$ is
implemented on $V_\gamma$ by an invertible operator $\partial_y^s$:
\beq\label{Us Ad partials}
U_s=\operatorname{Ad}(\partial_y^s).
\eeq
In particular,
\beq\label{finite intertwiner}
\partial_y^s\rho_{(b,d)}(x)\partial_y^{-s}
=
\rho_{G_s(b,d)}(x),
\qquad x\in\mathfrak{sl}_2,
\eeq
so that $\partial_y^s$ is an intertwiner between the corresponding
$\mathfrak{sl}_2$-modules.

\item Choosing $s=b/2$, the realization $\rho_{(b,d)}$ is transformed
to the canonical form
\[
\rho_{(b,d)}
\longmapsto
\rho_{\left(0,d+\frac{b^2}{4}+\frac b2\right)}.
\]
Moreover, the Casimir has the same eigenvalue on all realizations in
the same $U_s$-orbit:
\beq\label{Us C = C}
\rho_{(b,d)}(C)
=
\rho_{G_s(b,d)}(C)
=
\left(\frac{b^2}{4}+\frac b2+d\right)\operatorname{Id}.
\eeq
\end{enumerate}
\end{proposition}

\begin{proof}
\emph{(i).}
Since $U_s(\partial_y)=\partial_y$, the identity \eqref{finite Us} is
immediate for $x=e$. For $x=h$, we have
\[
U_s\left(\rho_{(b,d)}(h)\right)
=
-2(y+s\partial_y^{-1})\partial_y+b
=
-2y\partial_y+b-2s
=
\rho_{G_s(b,d)}(h).
\]
For $x=f$, using \eqref{de-1 y de} and
$\partial_y^{-1}\partial_y=1$, we obtain
\begin{align*}
U_s\left(\rho_{(b,d)}(f)\right)
&=
-(y+s\partial_y^{-1})^2\partial_y
+b(y+s\partial_y^{-1})
+d\partial_y^{-1}
\\
&=
-y^2\partial_y
+(b-2s)y
+(d+bs+s-s^2)\partial_y^{-1}
\\
&=
\rho_{G_s(b,d)}(f).
\end{align*}
This proves \eqref{finite Us}.

\medskip

\emph{(ii).}
Let $\widetilde{\partial}=\partial_y-\gamma.$ On an element $P(y)e^{\gamma y}\in V_\gamma$ one has $\widetilde{\partial}\bigl(P(y)e^{\gamma y}\bigr)=P'(y)e^{\gamma y},$ hence $\widetilde{\partial}$ is locally nilpotent on $V_\gamma$. We may therefore define, for every $s\in\C$,
\beq\label{partial s}
\partial_y^s=(\gamma+\widetilde{\partial})^s=\sum_{k\geq0}{s\choose k}\gamma^{s-k}\widetilde{\partial}^{\,k},
\eeq
where the sum is finite on every vector of $V_\gamma$. For $k\in\Z_{\geq 1}$ one has
\[
[\widetilde{\partial}^{\,k},\partial_y]=0,
\qquad
[\widetilde{\partial}^{\,k},y]
=
k\widetilde{\partial}^{\,k-1}.
\]
Using \eqref{partial s}, we consequently obtain
\[
[\partial_y^s,\partial_y^n]=0, \quad n\in\Z,
\qquad
[\partial_y^s,y]=s\partial_y^{s-1}.
\]
Thus
\[
\partial_y^s\partial_y^n\partial_y^{-s}= \partial_y^n, \qquad \partial_y^s y\partial_y^{-s} =y+s\partial_y^{-1}.
\]
Comparing these identities with \eqref{Us fin generators}, we conclude that $U_s=\operatorname{Ad}(\partial_y^s).$ Equation \eqref{finite Us} therefore gives
\[
\partial_y^s\rho_{(b,d)}(x)\partial_y^{-s}
=
\rho_{G_s(b,d)}(x),
\]
which proves \eqref{finite intertwiner}.

\medskip

\emph{(iii).}
Taking $s=b/2$ in the expression for $G_s$ gives
\[ 
g_{b/2}(b,d)= \left( 0,d+\frac{b^2}{4}+\frac b2\right).
\]
Thus every realization in the family is isomorphic to one in canonical form, with $b=0$. Finally, using \eqref{pi_{b,d}(C)},
\begin{align*}
\rho_{G_s(b,d)}(C)
&=
\left(
\frac{b-2s}{2}
\right)^2
+
\frac{b-2s}{2}
+
d+bs+s-s^2
\\
&=
\frac{b^2}{4}+\frac b2+d,
\end{align*}
we obtain \eqref{Us C = C}.
\end{proof}

\section{Generalized Wakimoto realization}\label{sec:genwak}
In this section we introduce a generalized Wakimoto realization for the universal affine vertex algebra $V_k(\mf{sl}_2)$ at level $k$. 

\subsection{Vertex algebras conventions} \label{subsec:vertex-algebras}
For a vertex algebra $V$, we denote by
$$Y(-,z):V\longrightarrow \End(V)[[z,z^{-1}]]$$
the state-field correspondence. Thus, for $A\in V$,
$$A(z)=Y(A,z)=\sum_{n\in\Z}A_{(n)}z^{-n-1}$$
is the corresponding field.  We use the formalism of $\lambda$-brackets for vertex algebras \cite{Kac2017,DeSoleKacValeri2025}. The $\lambda$-bracket of $a,b\in V$ is defined as
$$[a_\lambda b]=\sum_{m\geq 0}\frac{\lambda^m}{m!}(a_{(m)}b),$$
where $a_{(m)}b$, $m\in\bb{Z},$ is the $m-$th product of the vertex algebra.  As usual, scalar terms in a $\lambda$-bracket are identified with the corresponding multiples of the vacuum vector. We denote by $\partial$ the translation operator in $V$. The normal ordered product of two elements is defined by
$$:ab:=a_{(-1)}b.$$
Whenever $[a_\lambda b]=0$, we omit the normal-ordering symbols and write $ab$ for $:ab:$, as in this case the order of the two factors is immaterial. Products involving three or more elements are understood to be
right-associated; for instance,
$$:abc:=:a(:bc:): .$$
We will repeatedly use the following standard identities:
\begin{subequations}
\begin{align}
[\partial a_\lambda b]&=-\lambda [a_\lambda b],\\
[ a_\lambda \partial b]&=(\partial+\lambda) [a_\lambda b],\\
[a_\lambda b]&=-[b_{-\lambda-\partial}a],\\
[a_\lambda[b_\mu c]]&=[[a_\lambda b]_{\lambda+\mu}c]+[b_\mu [a_\lambda c]],\\
[a_\lambda :bc:]&=:[a_\lambda b]c:+:b[a_\lambda c]:+\int_0^\lambda [[a_\lambda b]_\mu c]d\mu.\label{wick}
\end{align}
\end{subequations}
The latter identity is known as non-commutative Wick formula. The normal ordered product satisfies the quasi-associativity and quasi-commutativity conditions, given respectively by:
\begin{align}
:(:ab:)c:&=:a(:bc:):+\sum_{j\geq 0}\left(a_{(-j-2)}(b_{(j)}c)+b_{(-j-2)}(a_{(j)}c)\right),\label{normal-comm}\\
:ab:&=:ba:+\int^0_{-\partial}[a_\lambda b]d\lambda.\label{normal-ass}
\end{align}
We will also use modules over vertex algebras. Recall that a module over a vertex algebra $V$ is a vector space $\mc{M}$ equipped with a linear map
$$Y_{\mc{M}}(-,z):V\longrightarrow \End(\mc{M})[[z,z^{-1}]],$$
given by
$$Y_{\mc{M}}(A,z)=\sum_{n\in\Z}A^{\mc{M}}_{(n)}z^{-n-1}$$
for every $A\in V$, satisfying the usual truncation, vacuum and Jacobi axioms. We refer to $Y_M$ as the module vertex-operator map. If $\omega:V\to W$ is a vertex algebra homomorphism and $\mc{M}$ is a $W$-module, then $\mc{M}$ becomes a $V$-module with
$$Y^V_{\mc{M}}(A,z)=Y^W_{\mc{M}}(\omega(A),z),$$
for every $A\in V$.

\subsection{Vertex algebras used in the generalized Wakimoto realization}
To fix the notation, we  briefly recall the vertex algebras that will be used throughout the paper, together with their realizations in terms of modes. 
\subheading{The affine vertex algebra}
Let $(\cdot,\cdot)$ be the normalized invariant bilinear form on $\slt$, with $(e,f)=1$ and $(h,h)=2$. For $x\in\slt$ and $n\in\Z$, write $x_n=x\otimes t^n$. The affine Lie algebra $\slth=\slt[t,t^{-1}]\oplus\C K$ has central element $K$
and commutation relations
\beq\label{slth relations}
[x_m,y_n] = [x,y]_{m+n} + m\delta_{m,-n}(x,y)K.
\eeq
For $k\in\C$, let $V_k(\slt)$ be the universal affine vertex algebra of level $k$. We use the same symbol $x$ for an element of $\slt$ and the corresponding state $x_{-1}\vac$ in $V_k(\slt)$. With this convention,
$$x(z)=Y(x,z)=\sum_{n\in\Z}x_nz^{-n-1},\qquad x_n=x_{(n)},$$
where on the right $x_n$ acts on the vacuum module. In particular, the generating states $e,h,f$ satisfy the $\lambda$-bracket relations
\begin{subequations}
\begin{align}
[e_\lambda e]&=0,\\
[e_\lambda h]&=-2e,\\
[e_\lambda f]&=h+k\lambda,\\
[h_\lambda h]&=2k\lambda,\\
[h_\lambda f]&=-2f,\\
[f_\lambda f]&=0.
\end{align}
\end{subequations}

\subheading{The Weyl vertex algebra}
Let $M$ be the Weyl vertex algebra, with generating states
$a=a_{-1}\vac$ and $a^*=a^*_0\vac$. We use the mode expansions
\[
a(z)=\sum_{n\in\Z}a_nz^{-n-1},\qquad
a^*(z)=\sum_{n\in\Z}a_n^*z^{-n},
\]
so that $a_n=a_{(n)}$ and $a_n^*=a^*_{(n-1)}$. In particular, 
$$[a_m,a_n]=0, \qquad[a_m^*,a_n^*]=0, \qquad [a_m,a_n^\ast]=\delta_{m,-n}\operatorname{Id}.$$
The defining $\lambda$-brackets are
\[
[a_\lambda a^*]=1,\qquad
[a_\lambda a]=[a^*_\lambda a^*]=0.
\]

\subheading{The localized Weyl vertex algebra}
Given $a=a_{-1}\vac \in M$ as above, we denote by $\operatorname{Loc}M=M[a^{-1}]$ the vertex-algebraic localization obtained by adjoining an inverse to $a$ with respect to the $(-1)$-product. Thus
$$a_{(-1)}:\operatorname{Loc}M\longrightarrow\operatorname{Loc}M$$
is invertible. If $a^{-1}$ denotes the inverse state, then
$$a_{(-1)}a^{-1}=(a^{-1})_{(-1)}a =\vac.$$
The corresponding field is
\[
a^{-1}(z)=Y(a^{-1},z)=\sum_{m\in\Z}a^{-1}_mz^{-m+1},
\]
so that $a^{-1}_m=a^{-1}_{(m-2)}$, and  
$$a^{-1}=a^{-1}_1\vac, \qquad a^{-1}_m\vac=0,\qquad m\geq 2.$$
For $n\in\Z$, we denote by $a^n$ the $n$-th power of $a$ in $\operatorname{Loc}M$, with 
$$a^0=\vac,\qquad a^1=a.$$
The vertex algebra $\operatorname{Loc}M$  is the vertex algebra denoted by $\Pi_0$ in \cite[Ch. 7]{fr07} and by $\Pi(0)$ in \cite{AdamovicLuZhao2016}.
\subheading{The Heisenberg vertex algebra}
For $\kappa\in\C$, let $\pi_0^\kappa$ be the universal
Heisenberg vertex algebra generated by a state $b$ with
$$[b_\lambda b]=2\kappa\lambda.$$
We write
$$b(z)=Y(b,z)=\sum_{n\in\Z}b_nz^{-n-1},\qquad b_n=b_{(n)}.$$
In particular,
$$[b_m,b_n] =2\kappa  m\delta_{m,-n}\operatorname{Id}.$$
\subheading{The rescaled Witt vertex algebra}
For $\kappa\in\C$, let $\operatorname{Witt}^\kappa$ be the
Lie algebra with basis $d_n$, $n\in\Z$, and relations
\[
[d_m,d_n]=\kappa(m-n)d_{m+n}.
\]
We denote by $\operatorname{Witt}^\kappa_0$ its universal
vacuum vertex algebra, with $d_n\vac=0$ for $n\geq-1$.
The generating state $d=d_{-2}\vac$ has field
\[
d(z)=\sum_{n\in\Z}d_nz^{-n-2},\qquad d_n=d_{(n+1)},
\]
and satisfies
\[
[d_\lambda d]=\kappa(\partial d+2\lambda d).
\]
In particular, $\operatorname{Witt}^0_0$ is the commutative
differential algebra $\C[\partial^j d\mid j\geq0]$.

\subheading{The Virasoro vertex algebra}
For $c\in\C$, let $\operatorname{Vir}_0^c$ be the universal
Virasoro vertex algebra of central charge $c$. Its conformal
vector $L$ satisfies
\[
[L_\lambda L]=\partial L+2\lambda L+\frac{c}{12}\lambda^3.
\]
We write
\[
L(z)=Y(L,z)=\sum_{n\in\Z}L_nz^{-n-2},
\qquad L_n=L_{(n+1)}.
\]
In particular, $L=L_{-2}\vac$ and $L_n\vac=0$ for $n\geq-1$. The modes satisfy the Virasoro commutation relations
$$[L_m,L_n]=(m-n)L_{m+n}+\frac{c}{12}(m^3-m)\delta_{m,-n}\operatorname{Id}.$$

We shall need the following identities in the localized Weyl vertex algebra.
\begin{lemma} \label{lemma: LocM relations}
Let $m,n\in\Z$. The following identities hold in $\operatorname{Loc}M$:
\begin{subequations}\label{localized weyl relations}
\begin{align}
:a^m a^n:& = a^{m+n}\label{a^alpha a^beta  a^(alpha+beta)}\\
 \partial a^n &=n a^{n-1}\partial a,\\
 [{a^m}_\lambda a^n]&=0,\label{a^alpha lambda a^beta}\\
[{a^n}_\lambda a^*]&=n a^{n-1}, \label{a^beta lambda a*}\\
 [{a^n}_\lambda :a^*a:]&=n a^n, \label{lemma-3}  \\
    [{a^n}_\lambda :{a^*}^2a:]&=2n:a^*a^n:+n(n-2)\partial a^{n-1} +\lambda n(n-1) a^{n-1}.\label{lemma-6}
\end{align}
\end{subequations}
\end{lemma}
\begin{proof}
The first three identities follow from the definition of the integral powers in the localization and from the translation property of the vertex algebra.  To prove \eqref{a^beta lambda a*}  we argue by induction in the two
directions. The case $n=1$ is the defining relation $[a_\lambda a^*]=1.$
For $n=-1$, since
$$0=[{a^*}_\lambda 1]=[{a^*}_\lambda aa^{-1}]=[{a^*}_\lambda a]a^{-1}+a[{a^*}_\lambda a^{-1}]=-a^{-1}+a[{a^*}_\lambda a^{-1}]$$
we get $[a^{-1}{}_\lambda a^*]=-a^{-2}.$ The identities \eqref{a^alpha a^beta  a^(alpha+beta)} then allow one to proceed inductively to all positive and negative
integers, yielding \eqref{a^beta lambda a*}. For the identity \eqref{lemma-3} we have:
\begin{align*}
 [{a^n}_\lambda :a^*a:]&=:[{a^n}_\lambda a^*]a:+:a^*[{a^n}_\lambda a]:+\int_0^\lambda [[{a^n}_\lambda a^*]_\mu a]d\mu\\
& =:n a^{n-1}a:+\int_0^\lambda [{n a^{n-1}}_\mu a]d\mu=n a^n.
 \end{align*}
 To prove \eqref{lemma-6} we proceed as follows.    From \eqref{a^alpha lambda a^beta} ,\eqref{a^beta lambda a*} it follows that 
 $$a_{(j)}a^{n-1}=0,\qquad {a^*}_{(j)}a^{n-1}=-(n-1)a^{n-2}\delta_{j,0},\qquad j\geq 0,$$ 
 so that  by quasi-associativity:
  \begin{align*}
 :(:a^*a:)a^{n-1}:&= :a^*(:aa^{n-1}:):+\sum_{j\geq 0}\left({a^*}_{(-j-2)}(a_{(j)}a^{n-1})+a_{(-j-2)}({a^*}_{(j)}a^{n-1})\right)\\
 &=:a^*a^{n}:-(n-1)a_{(-2)}a^{n-2}=:a^*a^{n}:-(n-1):(\partial a) a^{n-2}:\\
 &=:a^*a^{n}:-\partial a^{n-1},
  \end{align*}
  where we used the standard identity $a_{(-2)}b=:(\partial a) b:$ . It follows from this and from quasi-commutativity that
 \begin{align*}
 :a^{n-1}(:a^*a:):&=:(:a^*a:)a^{n-1}:+\int^0_{-\partial}[{a^{n-1}}_\lambda :a^*a:]d\lambda\\
&= :(:a^*a:)a^{n-1}:+(n-1)\int^0_{-\partial}a^{n-1}d\lambda\\
&= :(:a^*a:)a^{n-1}:+(n-1)\partial a^{n-1}\\
&=:a^*a^{n}:+(n-2)\partial a^{n-1}.
 \end{align*}
Finally:
 \begin{align*}
      [{a^n}_\lambda :{a^*}^2a:]&=   [{a^n}_\lambda :a^*(:a^*a:):]\\
      &= :[{a^n}_\lambda a^*](:a^*a:):+:a^*[{a^n}_\lambda :a^*a:]:+\int_0^\lambda [[{a^n}_\lambda a^*]_\mu :a^*a:]d\mu\\
      &= :n a^{n-1}(:a^*a:):+n:{a^*}a^n:+n \int_0^\lambda [{a^{n-1}}_\mu :a^*a:]d\mu\\
            &= :n a^{n-1}(:a^*a:):+n:{a^*}a^n:+\lambda n(n-1)a^{n-1}\\
            &=2n :a^*a^{n}:+n(n-2)\partial a^{n-1}  +\lambda n(n-1)a^{n-1},
 \end{align*}
which is the required formula. 
\end{proof}

\subsection{A generalised Wakimoto realization}
The standard Wakimoto realization of $\widehat{\mathfrak{sl}}_2$
originates in the construction of Fock representations given by
Wakimoto \cite{Wakimoto1986}. In the vertex-algebraic formulation
developed subsequently by Feigin and Frenkel (see for instance \cite{FrenkelBenZvi2004,fr07}), it is expressed as an injective
homomorphism of vertex algebras
\beq\label{map standard wak}
\omega_k:V_k(\mathfrak{sl}_2) \longrightarrow W_k,
\eeq
where 
$$W_k=M\otimes\pi^{k+2}_0,$$
explicitly given by:
\begin{subequations}\label{standard wakimoto k}
\begin{align}
\omega_k(e)&=a,\\
\omega_k(h)&=-2:a^*a:+b,\\
\omega_k(f)&=-:{a^*}^2a:+k\partial a^*+ba^*,
\end{align}
\end{subequations}
where $a,a^*\in M$ and $b\in\pi^{k+2}_0$.  We now enlarge this construction by replacing $M$ with $\operatorname{Loc}M$ and adjoining the scaled Witt vertex algebra. Thus $a,a^{-1},a^*\in\operatorname{Loc}M$, $b\in\pi^{k+2}_0$, and $d\in\operatorname{Witt}^{k+2}_0$.  The $\lambda$-brackets between generators belonging to distinct tensor factors vanish. We have the following:
\begin{theorem}
The assignment
\begin{subequations}\label{gen wakimoto}
\begin{align}
\widetilde{\omega}_k(e)&=a,\\
\widetilde{\omega}_k(h)&=-2:a^*a:+b,\\
\widetilde{\omega}_k(f)&=-:{a^*}^2a:+k\partial a^*+ba^*+da^{-1},
\end{align}
\end{subequations}
defines an injective homomorphism of vertex algebras
\beq\label{tilde omega k}
\widetilde{\omega}_k:V_k(\mf{sl}_2)\to \widetilde{W}_k,
\eeq
where
$$\widetilde{W}_k=\operatorname{Loc}M\otimes \pi^{k+2}_0\otimes \operatorname{Witt}_0^{k+2}.$$
\end{theorem}
\begin{proof} For $x=e,h,f$ we denote $x=\omega_k(x)$ and $\tilde{x}=\widetilde{\omega}_k(x)$. Since $\tilde{e}=e$ and $\tilde{h}=h$, it is enough to verify that
$$[e_\lambda \tilde{f}]=h+\lambda k,\qquad [h_\lambda \tilde{f}]=-2\tilde{f},\qquad [\tilde{f}_\lambda \tilde{f}]=0.$$
By the standard Wakimoto, we have
$$[e_\lambda f]=h+\lambda k,\qquad [h_\lambda f]=-2f,\qquad [f_\lambda f]=0,$$
and since $\tilde{f}=f+da^{-1}$ we get:
\begin{align*}
[e_\lambda \tilde{f}]&=[e_\lambda f+da^{-1}]=h+\lambda k.
\end{align*}
Moreover,
\begin{align*}
[h_\lambda \tilde{f}]&=[h_\lambda f+da^{-1}]=-2f+[h_\lambda da^{-1}]\\
&=-2f -2[:a^*a:_\lambda da^{-1}]+[b_\lambda da^{-1}] \\
&=-2f -2d[:a^*a:_\lambda a^{-1}]+[b_\lambda d]a^{-1} .
\end{align*}
Using \eqref{lemma-3} we obtain $[:a^*a:_\lambda a^{-1}]=a^{-1}$, so that 
\begin{align*}
[h_\lambda \tilde{f}]&=-2f -2da^{-1}+[b_\lambda d]a^{-1}=-2\tilde{f}+[b_\lambda d]a^{-1}
\end{align*}
Since $[b_\lambda d]=0$ we get the desired result. Finally,
\begin{align*}
[\tilde{f}_\lambda \tilde{f}]=&[{f+da^{-1}}_\lambda f+da^{-1}]\\
=&[f_\lambda f]+[{da^{-1}}_\lambda da^{-1}]+[f_\lambda da^{-1}]+[{da^{-1}}_\lambda f]\\
=&[{da^{-1}}_\lambda da^{-1}]+[f_\lambda da^{-1}]+[{da^{-1}}_\lambda f].
\end{align*}
We consider the above three terms separately. For the first, since
$$[d_\lambda da^{-1}]=[d_\lambda d]a^{-1}=(k+2)\left((\partial d) a^{-1}+2\lambda da^{-1}\right),$$
it follows that
$$[{da^{-1}}_\lambda d]=-[d_{-\partial-\lambda} da^{-1}]=(k+2)\left((\partial d) a^{-1}+2d\partial a^{-1}+2\lambda da^{-1}\right),$$
so that
\begin{align}
[{da^{-1}}_\lambda da^{-1}]&=[{da^{-1}}_\lambda d]a^{-1}=(k+2)\left((\partial d) a^{-1}+2d\partial a^{-1}+2\lambda da^{-1}\right)a^{-1}\notag\\
&=(k+2)\left(\partial +2\lambda \right)da^{-2}.\label{260825-1}
\end{align}
In addition,
\begin{align*}
[f_\lambda da^{-1}]&=[{-:{a^*}^2a:+k\partial a^*+ba^*}_\lambda da^{-1}]\\
&=-[{:{a^*}^2a:}_\lambda da^{-1}]+k[{\partial a^*}_\lambda da^{-1}]+[{ba^*}_\lambda da^{-1}]\\
&=-d[{:{a^*}^2a:}_\lambda a^{-1}]+kd[{\partial a^*}_\lambda a^{-1}]+bd[{a^*}_\lambda a^{-1}].
\end{align*}
Using \eqref{lemma-6} and skewsymmetry we get 
$$[{:{a^*}^2a:}_\lambda a^n]=-2n:a^*a^n:+n\partial a^{n-1} +\lambda n(n-1) a^{n-1},$$
from which follows
$$[{:{a^*}^2a:}_\lambda a^{-1}]=2:a^*a^{-1}:-\partial a^{-2} +2\lambda a^{-2}.$$ 
Therefore
$$[f_\lambda da^{-1}]=-2d:a^*a^{-1}:+d\partial a^{-2} +bda^{-2}-(k+2)\lambda da^{-2},$$
and so
\begin{align*}
[f_\lambda da^{-1}]+[{da^{-1}}_\lambda f]&=[f_\lambda da^{-1}]-[f_{-\partial-\lambda} da^{-1}]=-(k+2)(\partial+2\lambda) da^{-2}.
\end{align*}
Combining the latter equality with \eqref{260825-1} we obtain $[\tilde{f}_\lambda \tilde{f}]=0$. To prove that \eqref{tilde omega k} is injective, note that  we have
$$\rho\circ\widetilde{\omega}_k=\iota\circ\omega_k,$$
where $\rho:\operatorname{Loc}M\otimes \pi^{k+2}_0\otimes \operatorname{Witt}_0^{k+2}\to \operatorname{Loc}M\otimes \pi^{k+2}_0$ is the natural projection and $\iota: M\otimes \pi^{k+2}_0\to\operatorname{Loc}M\otimes \pi^{k+2}_0$ is the natural inclusion. Since the standard Wakimoto map $\omega_k$ is injective, the right hand side in the identity above is injective, and therefore $\eqref{tilde omega k}$ is injective.
\end{proof}
One of the important features of Wakimoto realizations is that they can be used to construct $\widehat{\mathfrak{sl}}_2$-modules.  For the standard Wakimoto realization \eqref{map standard wak} we have that  if $X$ is a module over $M$ and $Y$ is a module over $\pi_0^{k+2}$, then the tensor product $X\otimes Y$ is naturally a module over $M\otimes\pi_0^{k+2}$.  By pulling this module back along $\omega_k$, we obtain a $V_k(\mathfrak{sl}_2)$-module, and hence a $\widehat{\mathfrak{sl}}_2$-module of level $k$.  The generalized Wakimoto realization \eqref{tilde omega k} gives an analogous construction. Let $X$, $Y$, and $Z$ be modules over $\operatorname{Loc}M$, $\pi_0^{k+2}$, and $\mathrm{Witt}_0^{k+2}$, respectively.  Their tensor product $X\otimes Y\otimes Z$ is a module over the target of $\widetilde\omega_k$.  Pulling this module back along $\widetilde\omega_k$ therefore gives a $V_k(\mathfrak{sl}_2)$-module, and hence a $\widehat{\mathfrak{sl}}_2$-module of level $k$.  In both cases, if the starting modules are smooth then the resulting $\slth$-module is also smooth. 
\begin{remark}\label{rem:adamovic1}
At noncritical level, the realization above can be obtained, after Fridan-Martinec-Shenker bosonization and a change of Heisenberg generators, from the Virasoro--lattice embedding of Semikhatov \cite{Semikhatov1994} (see also \cite{Adamovic2019}), through a further realization of its auxiliary Virasoro factor. At critical level, Adamovi\'c, L\"u and Zhao \cite{AdamovicLuZhao2016} constructed
an embedding
$$V_{-2}(\slt)\longrightarrow \operatorname{Loc}M\otimes Z(V_{-2}(\slt))$$
in connection with nondegenerate Whittaker-type modules. The relation between these constructions and our realization is made explicit in Section~\ref{sec:bosonization}.
\end{remark}

\section{(Quasi-)conformal structure and transformation laws}\label{sec:transformations} 
We determine how the fields in the generalized Wakimoto realization transform under formal changes of coordinates. We extend the standard Feigin--Frenkel quasi-conformal action on $M\otimes\pi_0^{k+2}$ \cite{FrenkelBenZvi2004,fr07} to the target of the generalized Wakimoto homomorphism and show that this homomorphism is equivariant at every level, including the critical level. For $k\neq-2$, it also preserves the conformal vectors.

\subsection{Formal coordinate changes}
\label{subsec:formal-coordinate-changes}

Let $\mc{O}=\C[[z]]$ and $\mc{K}=\C((z))$. We consider the group of formal changes of coordinates preserving the
origin, 
$$\Aut\mc{O}=\left\{\varphi(z)=a_1z+a_2z^2+\cdots \;\middle|\; a_1\in\mathbb C^\times \right\},$$ whose Lie algebra is $\Der_0\mc{O}=z\mc{O}\,\partial_z$. We define  the composition law in $\Aut\mc{O}$ as
$$(\varphi_1\circ\varphi_2)(z)=\varphi_2(\varphi_1(z)),$$
and with this convention, the infinitesimal coordinate change $\varphi_\varepsilon(z)=z+\varepsilon\mu(z)$ corresponds, under the identification $\operatorname{Lie}\Aut\mc{O}\simeq \Der_0\mc{O}$, to the derivation $-\mu(z)\partial_z$. We will also use the larger Lie algebra $\Der\mc{O}=\mc{O}\,\partial_z,$ with standard generators
$$L_n=-z^{n+1}\partial_z, \qquad n\geq -1.$$
If $\mu(z)=\sum_{m\geq-1}\mu_m z^{m+1}\in\mc{O}$ we denote
\beq
L_\mu=\sum_{m\geq-1}\mu_mL_m\in \Der\mc{O}.
\eeq
Within the theory of vertex algebras, the action of formal changes of coordinates is encoded by the quasi-conformal structure of a vertex algebra, \cite[Chapter~6]{FrenkelBenZvi2004}, which we briefly recall. Assume that a vertex algebra $V$ admits an action of $\Der\mc{O}$ with $L_nA=0$ for every $A\in V$ and $n\gg 0$. Using the same notation for $L_\mu\in\Der\mc{O}$ and the corresponding element in $\End(V)$, the induced action on the fields is given by
$$\delta_\mu Y(A,z)=[L_\mu,Y(A,z)]=\sum_{m\in\Z}[L_\mu,A_{(m)}]z^{-m-1}.$$
The quasi-conformal condition relates the action of  $\Der\mc{O}$ on the space of states to the induced action on fields through the state-field correspondence, as follows:
\begin{definition}
A quasi-conformal structure on a vertex algebra $V$ is an action of $\Der\mathcal O$ on $V$ with the following properties.  If $A\in V$ and $\mu(z)\in\mc{O}$ then
\beq\label{def:delta mu}
\delta_\mu Y(A,z)=\sum_{n\geq-1}\frac{\mu^{(n+1)}(z)}{(n+1)!}Y(L_{n} A,z).
\eeq
Moreover, the element $L_{-1}$ acts on $V$ as the translation operator $\partial$, the element $L_{0}$ acts semi-simply with integral eigenvalues, and the Lie subalgebra $\Der_+\mc{O}=z^2\mc{O}\partial_z$ acts locally nilpotently.
\end{definition}
Under the above assumptions on $L_0$ and $\Der_+\mc{O}$, the restriction of the $\Der\mc{O}$ action to $\Der_0\mathcal O$ integrates to an action of $\Aut\mathcal O$. In practice, there are two standard ways to determine a quasi-conformal structure on a vertex algebra: the first applies to the case of conformal vertex algebra, the second to commutative vertex algebras. We review both of them below.

Every conformal vertex algebra is naturally quasi-conformal. Let $V$ be a conformal vertex algebra with conformal vector $T$, with
$$Y(T,z)=T(z)=\sum_{n\in\Z}L_nz^{-n-2}.$$
It then follows that
$$[T_\lambda T]=\partial T+2\lambda T+\frac{c}{12}\lambda^3,$$
for some conformal charge $c$, so that  $L_n=T_{(n+1)}$ ($n\geq-1$), define the corresponding $\Der\mc{O}$-action on $V$. In particular, condition \eqref{def:delta mu} becomes
\beq\label{delta mu T A}
\delta_\mu Y(A,z)=\sum_{j\geq0}\frac{\mu^{(j)}(z)}{j!}\,Y(T_{(j)}A,z).
\eeq
The infinitesimal transformation law of $A(z)$ can therefore be read directly from its $\lambda$-bracket with $T$:
$$[T_\lambda A]=\sum_{j\geq0}\frac{\lambda^j}{j!}\,T_{(j)}A.$$
We record the cases that will occur below. 
\begin{example}
Here and below, $\partial_z$ denotes formal differentiation with respect to $z$. In particular,
$$Y(\partial A,z)=\partial_zY(A,z),$$
where, as above, $\partial$ denotes the translation operator on $V$.  For scalar-valued series we also use the prime notation for the derivative.
\begin{enumerate}[i)]
\item
If  $[T_\lambda A]=\partial A+\beta\lambda A,$ then
$$\delta_\mu A(z)=\mu(z) \partial_zA(z)+\beta\mu'(z)A(z),$$
so that $A(z)$ transforms as a $\beta$-differential. Equivalently, under
$z\mapsto\varphi(z)$,
$$A^\varphi(z)=A(\varphi(z))\bigl(\varphi'(z)\bigr)^\beta.$$
\item
If $[T_\lambda A]=\partial A+\lambda A-\beta\lambda^2,$ where scalar terms are identified, as usual, with the corresponding multiples of the vacuum vector, then
$$\delta_\mu A(z)=\mu(z) \partial_zA(z)+\mu'(z)A(z)-\beta\mu''(z).$$
Thus $A(z)$ is the coefficient of a connection acting on $\beta$-differentials, and transforms according to
$$A^\varphi(z)=A(\varphi(z))\varphi'(z)-\beta\frac{\varphi''(z)}{\varphi'(z)},$$
under $\varphi\in\Aut\mc{O}$.
\item
If $[T_\lambda A]=\partial A+2\lambda A-\frac12\lambda^3,$ then
$$\delta_\mu A(z)=\mu(z) \partial_zA(z)+2\mu'(z)A(z)-\frac12\mu'''(z).$$
Accordingly, $A(z)$ transforms as a projective connection:
$$A^\varphi(z)=A(\varphi(z))\bigl(\varphi'(z)\bigr)^2-\frac12\{\varphi,z\},$$
where
$$\{\varphi,z\}=\frac{\varphi'''(z)}{\varphi'(z)}-\frac32\left(\frac{\varphi''(z)}{\varphi'(z)}\right)^2$$
is the Schwarzian derivative.
\end{enumerate}
\end{example}
We will also use the following characterization of quasi-conformal structures on commutative vertex algebras. 
\begin{lemma}[{\cite[Lemma 6.3.5]{FrenkelBenZvi2004}}]\label{lemmaFBZ}
Let \(V\) be a commutative vertex algebra. Then \(V\) is quasi-conformal if and only if it is equipped with an action of \(\Der\mathcal O\) by derivations of the underlying commutative algebra such that \(L_{-1}\) acts as the translation operator \(\partial\), \(L_0\) acts semisimply with integral eigenvalues, and \(\Der_+\mathcal O\) acts locally nilpotently.
\end{lemma}

\subsection{Conformal structure at non critical level}\label{subsec:wakimoto-transformations}
For $k\neq -2$ the vertex algebras $V_{k}(\slt)$ and $W_{k}=M\otimes \pi^{k+2}_0$ are naturally conformal vertex algebras, and the standard Wakimoto map \eqref{standard wakimoto k} preserves these  conformal structures \cite[Ch.12]{FrenkelBenZvi2004}. We first review this construction and then prove that the analogue result holds for the generalized Wakimoto map \eqref{gen wakimoto}. Let $S$ denote the Segal-Sugawara vector of $V_k(\mathfrak{sl}_2)$, that is:
\beq\label{def:S}
S=\frac{1}{2}\left(:ef:+:fe:+\frac12:h^2:\right),
\eeq
and $S(z)=Y(S,z)$ is the Segal-Sugawara field. For $x=e,h,f$ one has
\beq\label{S lambda x}
[S_\lambda x]=(k+2)\left(\partial x+\lambda x\right),
\eeq
from which it follows that
\beq\label{S lambda S}
[S_\lambda S]=(k+2)\left(\partial S+2\lambda S+\frac{k}{4}\lambda^3\right).
\eeq
An immediate consequence of this relation is that for $k\neq -2$ the vector
\beq\label{def:T}
T=\frac{1}{k+2}S,
\eeq
satisfies
\beq\label{Sk lambda Sk}
[T_\lambda T]=\partial T+2\lambda T+\frac{k}{4(k+2)}\lambda^3,
\eeq
and it is therefore a conformal vector in $V_{k}(\slt)$, with central charge given by
\beq\label{c = 3k/(k+2)}
c=\frac{3k}{k+2}.
\eeq
In addition, we obtain from \eqref{S lambda x} that for $x=e,h,f$ we have
\beq\label{Sk lambda x}
[T_\lambda x]=\partial x+\lambda x,
\eeq
so that $e,h,f$ have conformal weight $1$. Consider the standard Wakimoto realization \eqref{standard wakimoto k}. The vector $:\partial a^*a:$ is a conformal vector in $M$ with central charge $2$, while for $k\neq -2$ the vector
\beq\label{feiginfuchsvector}
\frac{1}{k+2}\left(\frac14:b^2:-\frac12\partial b\right),
\eeq
is the (rescaled) Feigin-Fuchs conformal vector in $\pi^{k+2}_0$, of central charge $\frac{k-4}{k+2}$. Under the standard Wakimoto realization one has
\beq\label{w_k(T)}
\omega_k(T)=:\partial a^*a:+\frac{1}{k+2}\left(\frac14:b^2:-\frac12\partial b\right),
\eeq
which is a conformal vector in $W_{k}=M\otimes \pi^{k+2}_0$ with  the same central charge \eqref{c = 3k/(k+2)} as the conformal vector $T$ of $V_{k}(\slt)$. Thus, the standard Wakimoto realization preserves the above conformal structures.
For the generalized realization \eqref{gen wakimoto}, we use the conformal vector $:\partial a^* a:$ in $\operatorname{Loc}M$, the Feigin-Fuchs vector \eqref{feiginfuchsvector} in $\pi^{k+2}_0$ and for the $\operatorname{Witt}^{k+2}_0$ sector with $k\neq -2$ we choose
\beq\label{d/(k+2)}
\frac{1}{k+2}d,
\eeq
which is conformal of central charge $0$. We have the following:
\begin{proposition}
\label{prop:generalized-conformal-field}
Let $k\neq -2$, then
\beq\label{tilde{w}_k(T)}
\widetilde{\omega}_k(T)=:\partial a^*a:+\frac{1}{k+2}\left(\frac14:b^2:-\frac12\partial b+d\right).
\eeq
The vector $\widetilde{\omega}_k(T)$ is the conformal vector in $\widetilde{W}_k=\operatorname{Loc}M\otimes \pi^{k+2}_0\otimes \operatorname{Witt}^{k+2}_0$, of central charge $c=\frac{3k}{k+2}$. Therefore, at non-critical level the generalized Wakimoto map preserves the conformal structures.
\end{proposition}
\begin{proof}
For $k\neq -2$, we have
$$\widetilde{\omega}_k(T)-\omega_k(T)=\frac{1}{2(k+2)} \left(:a(da^{-1}):+:(da^{-1})a:\right)=\frac{d}{k+2},$$
where the last equality follows since $a$, $a^{-1}$ and $d$ commute pairwise and $:aa^{-1}:=1$. Substituting the expression for $\omega_k(T)$ from \eqref{feiginfuchsvector} gives \eqref{tilde{w}_k(T)}.
\end{proof}
In the standard Wakimoto realization  \eqref{standard wakimoto k}, for $k\neq -2$ the conformal vector \eqref{w_k(T)} satisfies the following relations:
\begin{subequations}
\begin{align}
[\omega_k(T)_\lambda a]&=\partial a+\lambda a,\label{eq:S-a-beta}\\
[\omega_k(T)_\lambda a^*]&=\partial a^*,\label{eq:S-a-star}\\
[\omega_k(T)_\lambda b]&=\partial b+\lambda b+\lambda^2\label{eq:S-b},
\end{align}
together with
\begin{align}
[\omega_k(T)_\lambda\omega_k(x)]&=\partial \omega_k(x)+\lambda\omega_k(x),\label{eq:S-ehf}
\end{align}
for $x=e,h,f$.
\end{subequations}
Since 
$$\widetilde\omega_k(T)=\omega_k(T)+\frac{d}{k+2},$$ 
and $d$ belongs to a separate tensor factor, the action on the standard Wakimoto fields $a$, $a^*$ and $b$ is unchanged. The following proposition extends these formulas to the localized Weyl algebra and the Witt factor.
\begin{proposition}
\label{prop:wakimoto-transformation-laws}
For $k\neq-2$, the following identities hold:
\begin{subequations}
\begin{align}
[\widetilde{\omega}_k(T)_\lambda a^n]&=\partial a^n+n\lambda a^n,\qquad n\in\Z,\label{eq:gen-S-a-beta}\\
[\widetilde{\omega}_k(T)_\lambda a^*]&=\partial a^*,\label{eq:gen-S-a-star}\\
[\widetilde{\omega}_k(T)_\lambda b]&=\partial b+\lambda b+\lambda^2,\label{eq:gen-S-b}\\
[\widetilde{\omega}_k(T)_\lambda d]&=\partial d+2\lambda d\label{eq:gen-S-d}.
\end{align}
Moreover, 
\begin{align}
[\widetilde{\omega}_k(T)_\lambda \widetilde{\omega}_k(x)]&=\partial \widetilde{\omega}_k(x)+\lambda \widetilde{\omega}_k(x),\label{eq:gen-S-ehf}
\end{align}
for $x=e,h,f$. 
\end{subequations}
\end{proposition}
\begin{proof}
The identity \eqref{eq:gen-S-a-beta} follows, by skew-symmetry,  from
$$[a^n{}_\lambda \widetilde{\omega}_k(T)]=[a^n{}_\lambda :\partial a^* a:],$$
which in turn can be obtained using Lemma \ref{lemma: LocM relations} and the non-commutative Wick formula. The identitiy \eqref{eq:gen-S-a-star} (resp. \eqref{eq:gen-S-b})  holds due to \eqref{eq:S-a-star} (resp. \eqref{eq:S-b}) and the fact that $a^*$ (resp. $b)$ commutes with $d$. For \eqref{eq:gen-S-d} we get
$$[\widetilde{\omega}_k(T)_\lambda d]=\frac{1}{2(k+2)}[2d_\lambda d]=\partial d+2\lambda d.$$
Finally, \eqref{eq:gen-S-ehf} follows directly from \eqref{Sk lambda x}, since \(\widetilde{\omega}_k\) is a vertex algebra homomorphism.
\end{proof}
Thus, at non-critical level, the generalized Wakimoto realization preserves the above conformal structures. We will use these results in the next subsection to describe the corresponding quasi-conformal structures and coordinate transformation laws at arbitrary level.

\subsection{Quasi-conformal structure at any level and transformation laws}

We now describe the quasi-conformal structures involved in the generalized Wakimoto realization at arbitrary level. For $k\neq-2$, these structures are induced by the conformal structures considered in the previous subsection. At the critical level the corresponding conformal vectors are no longer available on some of the factors, but the quasi-conformal structures still make sense. We follow \cite{FrenkelBenZvi2004,fr07}.

We begin with the affine vertex algebra $V_k(\mathfrak{sl}_2)$. For every level $k$, this vertex algebra carries the natural action of $\Der\mc O$ induced by the action of
\[
L_n=-t^{n+1}\partial_t,\qquad n\geq-1,
\]
on the loop algebra elements $x_m=x\otimes t^m$. The action on $V_k(\mathfrak{sl}_2)$ follows from the relations
\beq\label{Ln xm}
L_n\vac=0,\qquad [L_n,x_m]=-mx_{m+n},
\eeq
for $n\geq -1$ and $m\in\Z$.
This implies in particular that
$$L_n x_m\vac=-m\,x_{m+n}\vac, \qquad x\in\mathfrak{sl}_2,$$
so that on the generating states $x=x_{-1}\vac$, $x=e,h,f$, we have
\[
L_{-1}x=\partial x,\qquad
L_0x=x,\qquad
L_nx=0,\qquad n\geq1.
\]
For $k\neq-2$, this quasi-conformal structure agrees with the one induced by action \eqref{Sk lambda x} of the Sugawara conformal vector.
It follows that, at every level,
$$\delta_\mu x(z)=\mu(z)\partial_zx(z)+\mu'(z)x(z),\qquad x=e,h,f,$$
so that the affine currents transform as $\End(V_{k}(\slt))$-valued differential forms.

The conformal structure on $\operatorname{Loc}M$ is independent of the level and therefore defines a quasi-conformal structure for every $k$. From \eqref{eq:gen-S-a-beta} and using \eqref{delta mu T A} we have
$$\delta_\mu a^n(z)=\mu(z)\partial_za^n(z)+n\mu'(z)a^n(z), \qquad n\in\mathbb Z,$$
and
$$\delta_\mu a^*(z)=\mu(z)\partial_za^*(z).$$
Thus, $a^n(z)$ transforms as a $\End(\operatorname{Loc}M)$-valued $n$-differential, while $a^*(z)$ transforms as a $\End(\operatorname{Loc}M)$-valued function. The corresponding  $\Der\mc{O}$-action is:
$$L_{-1}a^n=\partial a^n,\qquad L_0a^n=na^n,\qquad L_ra^n=0,\qquad r\geq1,$$
for $n\in\mathbb Z$, and
$$ L_{-1}a^*=\partial a^*,\qquad L_0a^*=0,\qquad L_ra^*=0,\qquad r\geq1.$$

The situation for the remaining factors requires a little more care. At non-critical level the quasi-conformal structures on $\pi^{k+2}_0$ and $\operatorname{Witt}^{k+2}_0$ are induced, respectively, by the conformal vectors considered in the previous subsection, whereas at the critical level these conformal vectors are no longer defined and the corresponding vertex algebras become commutative. In this case Lemma~\ref{lemmaFBZ} allows us to describe the quasi-conformal structure directly in terms of an action of $\Der\mc O$ by derivations of the underlying commutative algebra. For $\pi_0^0$ this is the standard construction occurring in the critical Wakimoto realization, which we briefly recall; the same argument will then be applied to the additional factor $\operatorname{Witt}_0^0$.

The commutative vertex algebra $\pi_0^0$ carries its standard quasi-conformal structure \cite[Ch.9]{FrenkelBenZvi2004}, determined by
$$L_{-1}b=\partial b,\qquad L_0b=b,\qquad L_1b=2\vac,\qquad L_nb=0,\qquad n\geq2,$$
with the action extended by derivations to the underlying commutative algebra. By Lemma~\ref{lemmaFBZ}, this defines a quasi-conformal structure on $\pi_0^0$. For $k\neq-2$, the same action is induced by the conformal structure considered in the previous subsection, since
$$[\omega_k(T)_\lambda b]=\partial b+\lambda b+\lambda^2.$$
Consequently, at every level $k$,
\beq\label{delta mu b}
\delta_\mu b(z)=\mu(z)\partial_zb(z)+\mu'(z)b(z)+\mu''(z).
\eeq
Thus, for every $k$, the field $b(z)$ has the infinitesimal transformation law of the coefficient of a $\End(\pi^{k+2}_0)$-valued connection on $(-1)$-differentials.

It remains to consider the additional factor $\operatorname{Witt}_0^{k+2}$. At non-critical level its quasi-conformal structure is induced by the conformal vector \eqref{d/(k+2)} and, by Proposition~\ref{prop:wakimoto-transformation-laws}, we have
$$\left[\frac{d}{k+2}{}_\lambda d\right]=\partial d+2\lambda d.$$
At the critical level we have the following.

\begin{lemma}
\label{lemma:critical-Witt-quasiconformal}
The commutative vertex algebra $\operatorname{Witt}_0^0$ carries a quasi-conformal structure determined by
$$L_{-1}d=\partial d,\qquad L_0d=2d,\qquad L_nd=0,\qquad n\geq1.$$
\end{lemma}
\begin{proof}
As a differential commutative algebra, $\operatorname{Witt}_0^0= \C[d,\partial d,\partial^2d,\ldots].$ Since $L_{-1}=\partial$, the relations of $\Der\mc O$ give
$$[L_n,\partial]=(n+1)L_{n-1}.$$
Together with the action on $d$ above, this determines recursively the action on the differential generators. Explicitly, an induction on $r$ gives
$$
L_n(\partial^r d)=
\begin{cases}
\displaystyle
\frac{r!}{(r-n)!}(r+n+2)\,\partial^{r-n}d,
& -1\leq n\leq r,\\[6pt]
0,& n>r.
\end{cases}
$$
Extending the $L_n$ by derivations gives an action of $\Der\mc O$ on the underlying commutative algebra. Moreover,
$$L_0(\partial^r d)=(r+2)\partial^r d,$$
so that $L_0$ acts semisimply with integral eigenvalues, while $\Der_+\mc O$ acts locally nilpotently. The assertion then follows from Lemma~\ref{lemmaFBZ}.
\end{proof}

Notice that this quasi-conformal structure agrees with the regular specialization at $k=-2$ of the action induced at non-critical level by the conformal vector $d/(k+2)$. We therefore obtain, for every level $k$,
\beq\label{delta mu d}
\delta_\mu d(z)=\mu(z)\partial_zd(z)+2\mu'(z)d(z).
\eeq
Thus $d(z)$ transforms as a $\End(\operatorname{Witt}^{k+2}_0)$-valued quadratic differential.

The quasi-conformal structures on $V_{k}(\slt)$, $M$ and $\pi_0^{k+2}$ we just described are those entering the standard Wakimoto realization, and they imply that the standard Wakimoto homomorphism
$$\omega_k:V_k(\slt)\longrightarrow M\otimes\pi_0^{k+2}$$
is $(\Der\mc O,\Aut\mc O)$-equivariant at every level \cite[Ch.6]{fr07}.  We can now prove the corresponding equivariance statement for the generalized Wakimoto realization.

\begin{proposition}
\label{prop:generalized-wakimoto-equivariance}
For every level $k$, the generalized Wakimoto homomorphism
$$\widetilde{\omega}_k:V_k(\mathfrak{sl}_2)\longrightarrow\widetilde{W}_k,$$
where $\widetilde{W}_k=\operatorname{Loc}M\otimes\pi_0^{k+2}\otimes\operatorname{Witt}_0^{k+2}$, is $(\Der\mc O,\Aut\mc O)$-equivariant.
\end{proposition}
\begin{proof}
The standard Wakimoto homomorphism is equivariant at every level, so it suffices to consider the additional term $da^{-1}$ in $\widetilde\omega_k(f)$. Since $d$ and $a^{-1}$ belong to distinct tensor factors and transform as differentials of weights $2$ and $-1$, respectively, their product transforms as a one-form, as does the affine current $f$. This proves $\Der\mc O$-equivariance, and $\Aut\mc O$-equivariance follows by integration.
\end{proof}

\section{Generalized Wakimoto modules of critical level and oper connections}\label{sec:wakimoto-oper}
We now specialize to the critical level $k=-2$, at which both auxiliary factors in the generalized Wakimoto realization become commutative. Their one-dimensional modules give rise to a family of generalized Wakimoto modules depending on two Laurent series. We show that this family is naturally parametrized by $\slt$-oper connections on the punctured formal disc, extending the standard parametrization by Miura opers. Unless otherwise stated, from this section onwards we work exclusively at the critical level: we will therefore omit the term ``critical'' when referring to these modules.

\subsection{Generalized Wakimoto modules}\label{subsec:wakimotomodules}
At critical level, the generalized Wakimoto map reads
$$\widetilde{\omega}_{-2}:V_{-2}(\mf{sl}_2)\to \widetilde{W}_{-2},$$
with 
$$\widetilde{W}_{-2}=\operatorname{Loc}M\otimes \pi^{0}_0\otimes \operatorname{Witt}_0^{0}.$$ 
The images of the generators $e,h,f$ are
\begin{subequations}\label{gen wak k=-2}
\begin{align}
\widetilde{\omega}_{-2}(e)&=a, \label{eq:critical-wakimoto-e}\\
\widetilde{\omega}_{-2}(h)&=-2:a^*a:+b, \label{eq:critical-wakimoto-h}\\
\widetilde{\omega}_{-2}(f)&=-:{a^*}^2a:-2\partial a^*+ba^*+da^{-1}. \label{eq:critical-wakimoto-f}
\end{align}
\end{subequations}
Note that both $\pi_0^0$ and $\mathrm{Witt}_0^0$ are commutative vertex algebras. 
Recall that $\mc{K}=\C((z))$. As in the construction of standard Wakimoto modules, given 
$$u(z)= \sum_{n\in\Z}u_nz^{-n-1}\in\mc{K}$$ 
we consider the one-dimensional $\pi_0^0$-module $\mathbb C_{u}$ on which the modes $b_n$ act by the coefficients of $u(z)$:
\beq\label{chi b}
b_n \vac_{u}=u_{n}\vac_{u}.
\eeq
Since $u(z)\in \mc{K}$, the assignment 
$$Y_{\C_u}(b,z)=u(z)\mathrm{Id}$$ 
defines a one-dimensional $\pi_0^0$-module. Similarly, for every
$$v(z)=\sum_{n\in\Z}v_{n}z^{-n-2}\in\mc{K}$$
we consider the one-dimensional $\mathrm{Witt}_0^0$-module $\mathbb C_{v}$ on which
\beq\label{chi d}
d_n\vac_{v}=v_{n}\vac_{v},
\eeq
and 
$$Y_{\C_v}(d,z)=v(z)\mathrm{Id}$$ 
defines a one-dimensional $\mathrm{Witt}_0^0$-module. Fixing the Weyl factor to be $\operatorname{Loc}M$ itself, we obtain the critical generalized Wakimoto modules.  We denote by $D^\times=\operatorname{Spec}\mc K$ the punctured formal disc, so that $\mc{K}=\C((z))$ coincides with the ring of regular functions on $D^\times$: $\mc O(D^\times)=\mc K.$ We have:
\begin{definition}
The \emph{generalized Wakimoto module} given by $u,v\in\mc{K}$ is 
\beq\label{W chib chid}
\mc{W}_{(u,v)} = \operatorname{Loc}M \otimes \mathbb C_{u} \otimes \mathbb C_{v},
\eeq
with module vertex-operator map
\beq\label{def: Y W u v}
Y_{\mc{W}_{(u,v)}}(-,z):\widetilde{W}_{-2}\longrightarrow \End\left(\mc{W}_{(u,v)}\right)[[z,z^{-1}]].
\eeq
We denote by
\beq\label{wak family}
\genWak=\left\{\mathcal W_{(u,v)}\;\middle|\;u,v\in\mc{K}\right\}
\eeq
the family of generalized Wakimoto modules \eqref{W chib chid}.
\end{definition}
The generalized Wakimoto map \eqref{gen wak k=-2} endows $\mathcal W_{(u,v)} $ with a  $V_{-2}(\mathfrak{sl}_2)$-module structure, and hence a smooth $\widehat{\mathfrak{sl}}_2$-module structure at critical level. The $V_{-2}(\mathfrak{sl}_2)$-module structure is given by the fields
$$Y_{(u,v)}(-,z):V_{-2}(\slt)\longrightarrow \End\left(\mc{W}_{(u,v)}\right)[[z,z^{-1}]],$$
where
\beq\label{Y u v}
Y_{(u,v)}(x,z)=Y_{\mc{W}_{(u,v)}}(\widetilde{\omega}_{-2}(x),z).
\eeq
Explicitly, we have:
\begin{subequations}\label{gen wak u v}
\begin{align}
Y_{(u,v)}(e,z) &=a(z),\\
Y_{(u,v)}(h,z) &=-2:a^*(z)a(z):+u(z),\\ 
Y_{(u,v)}(f,z) &=-:{a^*(z)}^2a(z): -2\partial_z a^*(z) +u(z)a^*(z) +v(z)a^{-1}(z).
\end{align}
\end{subequations}
For \(v=0\), these formulas reduce to the standard Wakimoto module, as follows. From the Wakimoto map
$$\omega_{-2}:V_{-2}(\slt)\longrightarrow M\otimes \pi^0_0,$$
and choosing $u\in\mc{K}$ one defines the Wakimoto module as
\beq\label{standard wak}
\mc{W}_{(u)}=M\otimes\C_u,
\eeq
with fields
\beq\label{Y u}
Y_{(u)}(x,z)=Y_{\mc{W}_{(u)}}(\omega_{-2}(x),z).
\eeq
These fields are the restrictions of \eqref{gen wak u v} at $v=0$ to the subspace $M\otimes\C_u\subset\mc W_{(u,0)}$. Thus the standard Wakimoto module $\mc W_{(u)}$ is naturally realized as a $\slth$-submodule of $\mc W_{(u,0)}$.

\begin{remark}
The notion of Wakimoto module \eqref{standard wak} can be extended by allowing a different $M$-module $N$ in place of $M$, therefore considering $\mc{W}^N_u=N\otimes \C_u$. Wakimoto modules of this form were considered for example in \cite{FFT10}, in relation with Gaudin models with irregular singularities, and in \cite{AdamovicLuZhao2016} to construct $\slth$ Whittaker modules. Similarly, generalized Wakimoto modules can be extended to $\mc{W}^N_{(u,v)}=N\otimes\C_u\otimes\C_v$ for some $(\operatorname{Loc}M)$-module $N$. Modules of this form were considered by \cite{AdamovicLuZhao2016}  to obtain non-degenerate $\slth$ Whittaker modules. 
\end{remark}
We now consider the transformation laws of the scalar parameters appearing in the Wakimoto modules.  Under the scalar specializations \eqref{chi b} and \eqref{chi d}, that is,
$$Y_{\C_u}(b,z)=u(z)\operatorname{Id},\qquad Y_{\C_v}(d,z)=v(z)\operatorname{Id},$$
the infinitesimal transformation laws  \eqref{delta mu b} and \eqref{delta mu d} induce the infinitesimal transformations
\beq\label{delta mu u delta mu v}
(\delta_\mu u,\delta_\mu v)=(\mu u'+\mu'u+\mu'',\mu v'+2\mu'v).
\eeq
Denoting by
$$\Omega^\beta(D^\times)=\left\{ a(z)(dz)^\beta\,|\, a(z)\in\mc{K} \right\},$$
 the space of differential $\beta$-forms on $D^\times$, and by 
 $$\operatorname{Conn}(\Omega^\beta(D^\times))=\{\partial_z+u(z):\Omega^\beta(D^\times)\to\Omega^{\beta+1}(D^\times)\,|\,u(z)\in\mc{K}\},$$
  the space of connections on $\Omega^\beta(D^\times)$, we thus obtain from \eqref{delta mu u delta mu v} that $\partial_z+u(z)$ is a connection on
\(\Omega^{-1}(D^\times)\), while \(v(z)(dz)^2\) is a quadratic differential on $D^\times$. The corresponding transformations under $\varphi\in\Aut\mc{O}$ are 
\beq\label{varphi u v}
(u^\varphi,v^\varphi)=\left((u\circ\varphi)\varphi'+\frac{\varphi''}{\varphi'},(v\circ\varphi)(\varphi')^2\right).
\eeq
The result of this discussion is that there is a natural bijection
\beq\label{delta mu b d}
\begin{aligned}
\operatorname{Conn}\bigl(\Omega^{-1}(D^\times)\bigr)\times\Omega^2(D^\times)
&\xrightarrow{\ \sim\ }\genWak,\\\bigl(\partial_z+u(z),\,v(z)(dz)^2\bigr)
&\longmapsto\mathcal W_{(u,v)}.
\end{aligned}
\eeq
which is $(\Der\mc{O},\Aut\mc{O})$-equivariant. Similarly, one can define an equivariant bijection
\beq\label{equivariant wak}
\begin{aligned}
\operatorname{Conn}\bigl(\Omega^{-1}(D^\times)\bigr)&\xrightarrow{\ \sim\ }\Wak,\\
\partial_z+u(z)&\longmapsto \mathcal{W}_{(u)},
\end{aligned}
\eeq
where 
$$\Wak=\{\mc{W}_{(u)} \mid u\in\mc{K}\}$$ 
denotes the space of standard Wakimoto modules \eqref{standard wak}. The latter map is the well-known geometric parametrization of Wakimoto modules in terms of connections \cite{fr07} ,  the former gives its generalized counterpart.

\subsection{Miura opers and oper connections}
We now relate (generalized) Wakimoto modules to \(\mathfrak{sl}_2\)-Miura opers and \(\mathfrak{sl}_2\)-oper connections. We use the term oper connection for a Drinfeld–Sokolov operator before passing to the gauge quotient \cite{DS85,fr07}. Locally, generic Miura opers can be represented by a particular class of such connections. It is known \cite{fr07} that the equivariant parametrization \eqref{equivariant wak} of standard Wakimoto modules by connections on \(\Omega^{-1}(D^\times)\) is  compatible with the parametrization of generic \(\mathfrak{sl}_2\)-Miura opers by connections on \(\Omega^{1/2}(D^\times)\) \cite{fr07}. We show that, similarly, the generalized parametrization \eqref{delta mu b d} is compatible with a natural equivariant parametrization of \(\mathfrak{sl}_2\)-oper connections. We first recall the relevant definitions and coordinate transformation laws \cite{bedr02,FrenkelBenZvi2004,LacroixVicedo2018,MR1}. 
\begin{definition}
The space of $\slt$-oper connections on $D^\times$ is
$$\op_{\slt}(D^\times)=\left\{\nabla^{\operatorname{op}}_{(p,r)}=\partial_z+f+p(z)h+r(z)e \mid p,r\in\mc{K}\right\}.$$ 
The subspace
$$\operatorname{MOp}_{\slt}(D^\times)=\left\{\nabla^{\operatorname{Miura}}_p=\nabla^{\operatorname{op}}_{(p,0)}\mid p\in\mc{K}\right\}\subset \op_{\slt}(D^\times)$$
coincides with the space of $\slt$-Miura opers.
\end{definition}
In the standard matrix realization,
$$
e=
\begin{pmatrix}
0&1\\
0&0
\end{pmatrix},
\qquad
h=
\begin{pmatrix}
1&0\\
0&-1
\end{pmatrix},
\qquad
f=
\begin{pmatrix}
0&0\\
1&0
\end{pmatrix},
$$
one gets
$$
\nabla^{\operatorname{op}}_{(p,r)}=\partial_z+
\begin{pmatrix}
p&r\\
1&-p
\end{pmatrix},
$$
and under $\varphi\in\Aut\mc{O}$ the above takes the form
\beq\label{trans law op conn}
\partial_z+
\begin{pmatrix}
p&r\\
1&-p
\end{pmatrix}
\longmapsto
\partial_z+
\begin{pmatrix}
p^\varphi&r^\varphi\\
1&-p^\varphi
\end{pmatrix},
\eeq
where
\beq\label{p phi r phi}
(p^\varphi, r^\varphi)=\left((p\circ\varphi)\varphi'-\frac12\frac{\varphi''}{\varphi'},\,(r\circ\varphi)(\varphi')^2\right).
\eeq
Note that the subspace $\operatorname{MOp}_{\slt}(D^\times)\subset \op_{\slt}(D^\times)$ is stable under these transformations.
\begin{remark}
The transformation law \eqref{trans law op conn} is obtained by first pulling back the $\mathfrak{sl}_2$-connection under the change of coordinates $z\mapsto\varphi(z)$, which introduces an overall factor $\varphi'(z)$. The subsequent Cartan gauge transformation 
$$
\begin{pmatrix}
(\varphi')^{\frac12} & 0\\
0 & (\varphi')^{-\frac12}
\end{pmatrix}
\left[
\partial_z+
\begin{pmatrix}
(p\circ\varphi)\varphi'&(r\circ\varphi)\varphi'\\
\varphi'&-(p\circ\varphi)\varphi'
\end{pmatrix}
\right]
\begin{pmatrix}
(\varphi')^{-\frac12} & 0\\
0 & (\varphi')^{\frac12}
\end{pmatrix}
$$
restores the coefficient of $f$ to $1$ and gives the stated
transformation law.
\end{remark}
 It follows from \eqref{p phi r phi} that  $\partial_z+p(z)$
 transforms as a connection on $\Omega^{1/2}(D^\times)$,  and that $r(z)$ is the coefficient of a differential $2$-form. The action of $\mu(z)\partial_z\in\Der\mc{O}$ on the pair $(p,r)$ is thus given by 
 $$(\delta_\mu p,\delta_\mu r)=(\mu p'+\mu' p-\tfrac12 \mu'',\mu r'+2\mu'r).$$
and there are two natural bijections
\beq\label{param miuraop}
\begin{aligned}
\operatorname{Conn}\bigl(\Omega^{1/2}(D^\times)\bigr) &\xrightarrow{\ \sim\ } \operatorname{MOp}_{\slt}(D^\times),\\
\partial_z+p(z),&\longmapsto \nabla^{\operatorname{Miura}}_{p},
\end{aligned}
\eeq
and
\beq\label{delta mu p r}
\begin{aligned}
\operatorname{Conn}\bigl(\Omega^{1/2}(D^\times)\bigr) \times\Omega^2(D^\times) &\xrightarrow{\ \sim\ } \op_{\mathfrak{sl}_2}(D^\times),\\
\bigl(\partial_z+p(z),\,r(z)(dz)^2\bigr)&\longmapsto \nabla^{\op}_{(p,r)},
\end{aligned} 
\eeq
which are \((\Der\mc{O},\Aut\mc{O})\)-equivariant. We can now compare these parametrizations with the analogue parametrizations obtained above for the Wakimoto modules. The bijections \eqref{equivariant wak} and \eqref{param miuraop} are related by the commuting diagram
$$
\begin{array}{ccc}
\operatorname{Conn}\bigl(\Omega^{-1}(D^\times)\bigr) & \overset{\scriptstyle\sim}{\longrightarrow} & \operatorname{Wak}_{\slt}(D^\times)
\\[8pt]
\Big\downarrow{\scriptstyle\sim} && \Big\downarrow{\scriptstyle\sim}
\\[8pt]
\operatorname{Conn}\bigl(\Omega^{1/2}(D^\times)\bigr) & \overset{\scriptstyle\sim}{\longrightarrow} &\operatorname{MOp}_{\mathfrak{sl}_2}(D^\times).
\end{array}
$$
where all the maps are $(\Der\mc{O},\Aut\mc{O})$-equivariant bijections. All the maps of the above diagram can be found, in a more general setting and with slightly different notation, in \cite[Ch.~8]{fr07}.  In particular, the left vertical arrow is explicitly given by
$$\partial_z+u(z)\longmapsto \partial_z-\frac12 u(z),$$
and it is a well defined map for the following reason. For a connection $\partial_z+u(z)$ in $\Omega^{-1}(D^\times)$ the infinitesimal transformation law is  $\delta_\mu u=\mu u'+\mu'u+\mu''$. Therefore,
\begin{align*}
\delta_\mu\left(-\frac12u\right)&=-\frac12\delta_\mu\left(u\right)=-\frac12\left(\mu u'+\mu' u+\mu''\right)\\
&=\mu\left(-\frac12u\right)'+\mu'\left(-\frac12u\right)-\frac12\mu'',
\end{align*}
which is precisely the transformation law of a connection on
$\Omega^{1/2}(D^\times)$.

We now relate the two descriptions \eqref{delta mu b d} and \eqref{delta mu p r}. The following proposition gives an immediate extension -- in the $\slt$ case -- of Frenkel's identification of Wakimoto modules with Miura opers \cite{fr07} to the generalized setting considered here.
\begin{proposition}
\label{prop:gen-wakimoto-oper}
 Let 
\begin{subequations}\label{L(u,v)}
\beq
\mathcal L:\operatorname{Conn}\bigl(\Omega^{-1}(D^\times)\bigr)\times \Omega^2(D^\times)\longrightarrow\operatorname{Conn}\bigl(\Omega^{1/2}(D^\times)\bigr)\times\Omega^2(D^\times),
\eeq
be given by
$$
\mc{L}\left(\partial_z+u(z),v(z)(dz)^2\right)=\left(\partial_z-\frac12u(z),v(z)(dz)^2\right).
$$
We will write 
\beq
\mathcal L(u,v)
=
\left(-\frac12u,v\right)
\eeq
\end{subequations}
when no confusion arises. All maps in the diagram
\[
\begin{array}{ccc}
\operatorname{Conn}\bigl(\Omega^{-1}(D^\times)\bigr)\times \Omega^2(D^\times)
& \xrightarrow{\sim} &
\genWak
\\[8pt]
{\scriptstyle\sim}\Big\downarrow{\scriptstyle\mathcal L}
&&
\Big\downarrow{\scriptstyle\sim}
\\[8pt]
\operatorname{Conn}\bigl(\Omega^{1/2}(D^\times)\bigr) \times \Omega^2(D^\times)
& \xrightarrow{\sim} &
\operatorname{op}_{\mathfrak{sl}_2}(D^\times).
\end{array}
\]
are $(\Der\mc{O},\Aut\mc{O})$-equivariant bijections. In particular, the right vertical arrow is explicitly given by
$$\mathcal W_{(u,v)}\longmapsto\nabla^{\operatorname{op}}_{\mathcal L(u,v)}=\partial_z+f-\frac12u(z)h+v(z)e.$$
\end{proposition}
The statement follows immediately from the two equivariant parametrizations above and from the transformation laws of \(u\) and \(v\).

\section{Critical automorphisms and the gauge action on oper connections}\label{sec:gauge-transformations}\label{sec:automorphism}
At the critical level, we construct vertex-algebra automorphisms whose action on the generalized Wakimoto fields can be absorbed into a transformation of the auxiliary parameters, and we consider the induced action on generalized Wakimoto modules. We show that the correspondence $\mc{L}$ introduced in the previous section intertwines the action on generalized Wakimoto modules with the unipotent gauge action on $\slt$-oper connections, and therefore induces a bijection between the corresponding quotients. We also establish compatibility with formal changes of coordinates. The standard Wakimoto realization is not preserved by these automorphisms. This is consistent with the fact that Miura opers are not preserved by the unipotent gauge action.

\subsection{Automorphisms of the critical generalized Wakimoto realization}\label{subsec:generalized-wakimoto-automorphisms}
Let $\mc{S}$ be a commutative vertex algebra generated by a state $s$, namely 
$$\mc{S}=\C[\partial^n s\mid n\geq 0], \qquad[s_\lambda s]=0.$$  
We write
$$s(z)=Y(s,z)=\sum_{m\in\Z}s_mz^{-m-1}.$$
Recall the vertex algebra $\widetilde{W}_{-2}=\operatorname{Loc}M\otimes \pi^0_0\otimes \operatorname{Witt}^0_0$, which is the target of the critical generalized Wakimoto map $\widetilde{\omega}_{-2}$. We consider the vertex algebra $\widetilde{W}_{-2}\otimes \mc{S},$ and we regard $\widetilde{W}_{-2}$ as the vertex subalgebra 
$$\widetilde{W}_{-2}\otimes\vac_{\mc{S}}\subset\widetilde{W}_{-2}\otimes \mc{S}.$$ 
The assignment
\beq\label{Us}
U_s(a^n)=a^n, \qquad U_s(a^*)=a^*+s a^{-1}, \qquad U_s|_{\pi^0_0\otimes \operatorname{Witt}^0_0\otimes\mc{S}}=\operatorname{id},
\eeq
preserves the defining \(\lambda\)-brackets and the vacuum, and hence extends to an automorphism 
$$U_s: \widetilde{W}_{-2}\otimes \mc{S}\longrightarrow \widetilde{W}_{-2}\otimes \mc{S}.$$ 
The action of this automorphism on the image \eqref{gen wak k=-2} of the critical generalized Wakimoto realization is particularly important for us:
\begin{proposition}\label{prop:Us-gs}
For every $s\in\mc{S}$ and $x=e,h,f$, the automorphism $U_s$ acts on the image of the critical generalized Wakimoto map $\widetilde{\omega}_{-2}$ as follows:
\begin{subequations}\label{gen wak Us u v}
\begin{align}
U_s(\widetilde{\omega}_{-2}(e))&=a,\\
U_s(\widetilde{\omega}_{-2}(h))&=-2:a^*a:+b-2s,\\
U_s(\widetilde{\omega}_{-2}(f))&=-:{a^*}^2a:-2\partial a^*+(b-2s)a^*+(d+bs-s^2-\partial s)a^{-1}.
\end{align}
\end{subequations}
For every $s\in\mc{S}$ the map
\begin{subequations}\label{Gs b d}
\beq 
G_s: \widetilde{W}_{-2}\otimes \mc{S}\longrightarrow \widetilde{W}_{-2}\otimes \mc{S},
\eeq
given by
\beq \label{def: G_s b}
G_s(b)=b-2s,\qquad G_s(d)=d+bs-s^2-\partial s,\qquad G_s|_{\operatorname{Loc}M\otimes \mc{S}}=\operatorname{id},
\eeq
\end{subequations}
where $s$ commutes with $b$ and $d$, is a vertex algebra automorphism, and the identity
\beq\label{Us Gs}
U_s\circ \widetilde{\omega}_{-2}=G_s\circ\widetilde{\omega}_{-2}.
\eeq
holds.
\end{proposition}
\begin{proof}
For $e=a$ the result is trivial. For $h$, we have
$$U_s\bigl(-2:a^*a:+b\bigr)=-2:(a^*+sa^{-1})a:+b=-2:a^*a:+b-2s,$$
which agrees with the action of $G_s$ on $h$. For $f$, we have
$$\widetilde{\omega}_{-2}(f)=-:{a^*}^2a:-2\partial a^*+ba^*+da^{-1}$$
and so
\begin{align*}
U_s&(-:{a^*}^2a:-2\partial a^*+ba^*+da^{-1})\\
=&-:(a^*+sa^{-1})(:(a^*+sa^{-1})a:):-2\partial (a^*+sa^{-1})+b(a^*+sa^{-1})+da^{-1}\\
=&-:(a^*+sa^{-1})(:a^*a:+s):-2\partial a^*-2s\partial a^{-1}+ba^*+(d+bs-2\partial s)a^{-1}\\
=&-:{a^*}^2a:-:(sa^{-1}) (:a^*a:):-2\partial a^*-2s\partial a^{-1}+(b-s)a^*\\
&+(d+bs-2\partial s-s^2)a^{-1}.
\end{align*}
For the term $:(sa^{-1})(:a^*a:):$ we get
\begin{align*}
:(sa^{-1})&(:a^*a:):=:(:a^*a:)(sa^{-1}):+\int^0_{-\partial}[sa^{-1}{}_\lambda:a^*a:]d\lambda\\
=&:a^*(:asa^{-1}:):+\sum_{j\geq 0}\left(a^*_{(-j-2)}(a_{(j)}sa^{-1})+a_{(-j-2)}(a^*{}_{(j)}sa^{-1})\right)\\
&+\int^0_{-\partial}[sa^{-1}{}_\lambda:a^*a:]d\lambda\\
=&sa^*+a_{(-2)}(a^*{}_{(0)}sa^{-1})-\int^0_{-\partial} sa^{-1}d\lambda=sa^*+a_{(-2)}sa^{-2}-\partial(sa^{-1})\\
=&sa^*+(\partial a)sa^{-2}-(\partial s)a^{-1}-s\partial a^{-1}=sa^*-(\partial s)a^{-1}-2s\partial a^{-1}.
\end{align*}
Thus one obtains
$$U_s\bigl(\widetilde{\omega}_{-2}(f)\bigr)=\widetilde{\omega}_{-2}(f)\big|_{(b,d)\mapsto (b-2s,\,d+bs-s^2-\partial s)},$$
which is precisely the action of $G_s$. Since $e,h,f$ generate $V_{-2}(\mathfrak{sl}_2)$, the identity follows
for every $x\in V_{-2}(\mathfrak{sl}_2)$. It remains to prove that $G_s$ is an automorphism: since $\pi_0^0\otimes\operatorname{Witt}_0^0\otimes\mc{S}$ is a commutative vertex algebra, the assignment $G_s$ extends to a differential algebra endomorphism; all the relevant $\lambda$-brackets remain zero. Moreover,  $G_{-s}G_sb=G_{-s}(b-2s)=b+2s-2s=b$, and $G_{-s}G_sd=G_{-s}(d+bs-s^2-\partial s)=(d-bs-s^2+\partial s)+(b+2s)s-s^2-\partial s=d$. Hence  $G_{-s}=G^{-1}_s$.
\end{proof}
Due to the above proposition, on the image of the critical generalized Wakimoto map we can swap the automorphism $U_s$, which acts in a non-trivial way on the $\operatorname{Loc}M$ sector only, with the automorphism $G_s$, which acts non-trivially on the commutative vertex algebra $\pi^0_0\otimes \operatorname{Witt}^0_0$.

\subsection{Action on generalized Wakimoto modules}
 We now describe how the above construction reflects on Wakimoto modules. Let
$$\mc W_{(u,v)}=\operatorname{Loc}M\otimes\C_u\otimes\C_v$$
be a generalized Wakimoto module as in \eqref{W chib chid}, and recall from \eqref{gen wak u v} that the fields 
$$Y_{(u,v)}(x,z)=Y_{\mc{W}_{(u,v)}}(\widetilde{\omega}_{-2}(x),z),\qquad x=e,h,f,$$
are the corresponding $V_{-2}(\slt)$ fields under the generalized Wakimoto map. We can compare these fields with those obtained from  \eqref{gen wak Us u v} after the scalar specializations
$$(b(z),d(z),s(z))\longmapsto(u(z),v(z),\sigma(z)),$$
for some $\sigma \in\mc{K}$. These new fields have again the form of generalized Wakimoto fields, of the form
\begin{subequations}\label{U sigma e h f}
\begin{align}
Y_{G_\sigma(u,v)}(e,z) &=a(z),\\
Y_{G_\sigma(u,v)}(h,z)&=-2:a^*(z)a(z):+u_\sigma(z),\\
Y_{G_\sigma(u,v)}(f,z)&=-:{a^*(z)}^2a(z)-2\partial_za^*(z)+u_\sigma(z)a^*(z)+v_\sigma(z)a^{-1}(z).
\end{align}
\end{subequations}
where
\beq\label{Gsigma}
G_\sigma(u,v)=(u_\sigma,v_\sigma)=\bigl(u-2\sigma,\,v+u\sigma-\sigma^2-\sigma'\bigr).
\eeq
This is equivalent to say that we can consider the generalized Wakimoto module
$$\mc W_{G_\sigma(u,v)}=\operatorname{Loc}M\otimes\C_{u_\sigma}\otimes\C_{v_\sigma},$$
and that for this module the corresponging $V_{-2}(\slt)$ fields under the generalized Wakimoto map are given by
$$Y_{\mc{W}_{G_{\sigma}(u,v)}}(\widetilde{\omega}_{-2}(x),z)=Y_{G_{\sigma}(u,v)}(x,z),\qquad x=e,h,f.$$
Thus, for every $\sigma\in\mc{K}$, the transformation of parameters
$$(u,v)\longmapsto G_\sigma(u,v)$$
induces a transformation of the parametrized family of generalized Wakimoto modules,
$$\mc W_{(u,v)}\longmapsto\mc W_{G_\sigma(u,v)}.$$
The transformations $G_\sigma$ admit an intrinsic interpretation, which makes the above linear map compatible with the changes of coordinates. Recall from \eqref{delta mu b d} that $\mc W_{(u,v)}$ is intrinsically parametrized by
$$(\partial_z+u(z),v(z)(dz)^2)\in \operatorname{Conn}\bigl(\Omega^{-1}(D^\times)\bigr)\times\Omega^2(D^\times).$$
We therefore regard $\sigma(z)$ as the coefficient of a $1$-form,
$$\sigma(z)dz\in\Omega^{1}(D^\times),$$
and rewrite \eqref{Gsigma} intrinsically as
$$G_{\sigma}:\operatorname{Conn}\bigl(\Omega^{-1}(D^\times)\bigr)\times\Omega^2(D^\times)\to \operatorname{Conn}\bigl(\Omega^{-1}(D^\times)\bigr)\times\Omega^2(D^\times),$$
with
$$G_{\sigma}(\partial_z+u(z),v(z)(dz)^2)=\bigl(\partial_z+u_\sigma(z),\,v_\sigma(z)(dz)^2\bigr),$$
and where $(u_\sigma,v_\sigma)$ are as in \eqref{Gsigma}.  The above discussion leads to the following:
\begin{theorem}\label{thm:GK-action-wakimoto}
\begin{enumerate}[(i)]
\item The transformations $G_\sigma$, $\sigma\in\mc{K}$, form a group
$$G_{\mc{K}}=\{G_\sigma\mid \sigma\in\mc{K}\},$$
with $G_\sigma\circ G_\tau=G_{\sigma+\tau}$, $G_0=\operatorname{Id}$, and $G_\sigma^{-1}=G_{-\sigma}$. This group acts on the family of generalized Wakimoto modules as
\beq\label{Gsigma W}
\begin{aligned}
G_\sigma:\quad \genWak&\longrightarrow \genWak,\\
\mathcal W_{(u,v)} &\longmapsto \mc{W}_{G_\sigma(u,v)}.
\end{aligned}
\eeq
In particular, the orbit space $\genWak/G_{\mc{K}}$ is well defined.
\item The quotient map
$$\genWak\longrightarrow\frac{\genWak}{G_{\mc K}}$$
is $(\Der\mc{O},\Aut\mc{O})$-equivariant. In other words, both $\Der\mc{O}$ and $\Aut\mc{O}$ map $G_{\mc K}$-orbits to $G_{\mc K}$-orbits.
\end{enumerate}
\end{theorem}
\begin{proof}
\begin{enumerate}[(i)]
\item A direct computation gives
$$
\begin{aligned}
G_\sigma&\bigl(G_\tau(u,v)\bigr)=G_\sigma\bigl(u-2\tau,\,v+u\tau-\tau^2-\tau'\bigr)\\
&=(u-2\tau-2\sigma,v+u\tau-\tau^2-\tau'+(u-2\tau)\sigma-\sigma^2-\sigma')\\
&=\bigl(u-2(\sigma+\tau),\,v+u(\sigma+\tau)-(\sigma+\tau)^2-(\sigma+\tau)'\bigr)\\
&=G_{\sigma+\tau}(u,v).
\end{aligned}
$$
The identities $G_0=\operatorname{Id}$ and $G_\sigma^{-1}=G_{-\sigma}$ follow immediately. 
\item Given $\varphi\in\Aut\mc{O}$, we denote
\begin{subequations}\label{varphi * u v}
\beq
(u,v)^\varphi=(u^{\varphi},v^{\varphi})=\left((u\circ\varphi)\,\varphi'+\frac{\varphi''}{\varphi'},(v\circ\varphi)\,(\varphi')^2\right),
\eeq
the transformation \eqref{varphi u v}. Similarly, we let
\beq
\sigma^{\varphi}=(\sigma\circ\varphi)\,\varphi',
\eeq
\end{subequations}
for the $1$-form $\sigma(z)dz$.
The $\Aut\mc{O}$-equivariance reads
\beq\label{autO equiv}
\left(G_\sigma(u,v)\right)^\varphi=G_{\sigma^{\varphi}}\bigl(u^\varphi,v^\varphi\bigr),
\eeq
for every $\varphi\in\Aut\mc{O}$. Identity \eqref{autO equiv} follows from \eqref{Gsigma} and from the transformation laws \eqref{varphi * u v}.  To prove the  $\Der\mc{O}$-equivariance we first consider  the infinitesimal action induced by \eqref{autO equiv}, which gives the $\Der_0\mc{O}$-equivariance. After that, we show that the same action can be extended to $\partial_z$, thus obtaining the  the $\Der\mc{O}$-equivariance since $\Der\mc{O}=\Der_0\mc{O}\oplus\C\partial_z$. To obtain the infinitesimal action, consider the family
$G_\sigma$ as the map
$$G:\operatorname{Conn}\bigl(\Omega^{-1}(D^\times)\bigr)\times\Omega^2(D^\times)\times\Omega^1(D^\times)\longrightarrow\operatorname{Conn}\bigl(\Omega^{-1}(D^\times)\bigr)\times\Omega^2(D^\times),$$
given by
\beq\label{G u v s}
G(u,v,\sigma)=G_\sigma(u,v)=\bigl(u-2\sigma,\,v+u\sigma-\sigma^2-\sigma'\bigr),
\eeq
so that we can rewrite \eqref{autO equiv} as
\beq\label{autO equiv 2}
\left( G(u,v,\sigma)\right)^\varphi=G\bigl(u^{\varphi}, v^{\varphi},\sigma^{\varphi}\bigr).
\eeq
Let  $\delta_\mu=-\mu(z)\partial_z\in\Der_0\mc{O}$, with $\mu(z)\in z\mc{O}$. Differentiating the above identity we obtain the infinitesimal identity
\beq\label{autO equiv inf}
\delta_\mu G(u,v,\sigma)=dG_{(u,v,\sigma)}\bigl[\delta_\mu u,\,\delta_\mu v,\,\delta_\mu\sigma\bigr],
\eeq
where $dG_{(u,v,\sigma)}$  is the differential of  \eqref{G u v s} at $(u,v,\sigma)$:
\beq\label{dG}
dG_{(u,v,\sigma)}[\bar u,\bar v,\bar\sigma]=\bigl(\bar u-2\bar\sigma,\bar v+\sigma\bar u +(u-2\sigma)\bar\sigma -\partial_z\bar\sigma\bigr).
\eeq
The identity \eqref{autO equiv inf} follows from \eqref{autO equiv 2} and therefore holds for every $\mu(z)\in z\mc{O}$, thus giving the  $\Der_0\mc{O}$-equivariance. To obtain the full \(\Der\mc{O}\)-equivariance, it remains to verify that the infinitesimal identity \eqref{autO equiv inf} also holds for the derivation $L_{-1}=-\partial_z$, corresponding to \(\mu=1\).  On the one hand, we have
$$\delta_\mu G(u,v,\sigma)=\bigl( \mu(u-2\sigma)'  +\mu'(u-2\sigma) +\mu'',\mu\bigl(v+u\sigma-\sigma^2-\sigma'\bigr)' +2\mu'\bigl(v+u\sigma-\sigma^2-\sigma'\bigr)\bigr),$$
and therefore, for $\mu=1$, we get
\beq\label{delta mu G mu 1}
\delta_1 G(u,v,\sigma)=\bigl( u'-2\sigma' ,v'+u'\sigma+u\sigma'-2\sigma\sigma'-\sigma'' \bigr).
\eeq
On the other hand, we have:
$$dG_{(u,v,\sigma)}\bigl[\delta_\mu u,\,\delta_\mu v,\,\delta_\mu\sigma\bigr]=dG_{(u,v,\sigma)}\bigl[\mu u'+\mu'u+\mu'',\mu v'+2\mu'v,\,\mu\sigma'+\mu'\sigma\bigr].$$
For $\mu=1$ we thus obtain
$$dG_{(u,v,\sigma)}\bigl[\delta_1 u,\,\delta_1 v,\,\delta_1\sigma\bigr]=dG_{(u,v,\sigma)}\bigl[u', v',\,\sigma'\bigr].$$
Substituting these expressions into \eqref{dG}, we get \eqref{delta mu G mu 1}, thus proving \eqref{autO equiv inf} for $\mu=1$.
\end{enumerate}
\end{proof}
We remark that at this stage, \eqref{Gsigma W} is to be understood as an action on the parametrized family of generalized Wakimoto modules, rather than as a statement that the corresponding modules $\mc{W}_{(u,v)}$ and $\mc{W}_{G_\sigma(u,v)}$ are isomorphic as $\slth-$modules.  The latter question will be considered in Section \ref{sec:isomorphism}.

\subsection{Twisted vertex algebra modules} 
The action described above was identified at the level of the explicit generalized Wakimoto formulas. We now place this observation on a more structural footing by showing that the transformation
$$\mc W_{(u,v)}\longmapsto \mc W_{G_\sigma(u,v)}$$
is naturally realized through the automorphisms \(U_s\) and \(G_s\) and the corresponding twisted module structures. Since $U_s$ and $G_s$ are automorphisms of $\widetilde{W}_{-2}\otimes\mc{S}$, as first step we extend the $\widetilde{W}_{-2}-$module $\mc{W}_{(u,v)}$ to a module over $\widetilde W_{-2}\otimes\mc{S}$ by setting
$$\mc{W}_{(u,v);\sigma}=\mc{W}_{(u,v)}\otimes\C_\sigma=\operatorname{Loc}M\otimes\C_u\otimes\C_v\otimes\C_\sigma,$$
where $\C_\sigma$ is the one-dimensional $\mc{S}$-module defined by
$$Y_{\C_\sigma}(s,z)=\sigma(z)\operatorname{Id}.$$
On the subalgebra $\widetilde{W}_{-2}\simeq \widetilde{W}_{-2}\otimes \vac_{\mc{S}} \subset\widetilde W_{-2}\otimes\mc{S}\) its vertex-operator map is
$$Y_{\mc W_{(u,v);\sigma}}(A,z)=Y_{\mc W_{(u,v)}}(A,z)\otimes\operatorname{Id}_{\C_\sigma},\qquad A\in\widetilde W_{-2}.$$
To describe the action of the vertex algebra automorphisms $U_s$ and $G_s$ we need the following notion.
\begin{definition}
Let $(\mc{M},Y_{\mc{M}})$ be a module over a vertex algebra $V$, and let $g\in\Aut(V)$. The \emph{$g$-twist of $\mc{M}$} is the $V$-module $\mc{M}^g$ with underlying vector space $\mc{M}$, and fields
\beq\label{def:twistedmodule}
Y_{\mc{M}^g}(A,z)=Y_{\mc{M}}(gA,z),\qquad A\in V.
\eeq
\end{definition}
Since both $U_s$ and $G_s$ are automorphisms of $\widetilde{W}_{-2}\otimes\mc{S}$, we may consider the two twisted modules
$$\left(\mc W_{(u,v);\sigma}\right)^{U_s},\qquad\left(\mc W_{(u,v);\sigma}\right)^{G_s}.$$
The $G_s$-twist has a particularly simple interpretation, due to the fact that $G_s$ acts non-trivially only on the $\pi^0_0\otimes\operatorname{Witt}^0_0$ sector, which is commutative. Indeed, as a vector space
$$\left(\mc W_{(u,v);\sigma}\right)^{G_s}\simeq \mc W_{(u,v);\sigma}=\operatorname{Loc}M\otimes\C_u\otimes\C_v\otimes\C_\sigma,$$
and due to \eqref{def: G_s b}, we have
$$
\begin{aligned}
Y_{\left(\mc W_{(u,v);\sigma}\right)^{G_s}}(b,z)&=u(z)-2\sigma(z)=u_\sigma(z),\\
Y_{\left(\mc W_{(u,v);\sigma}\right)^{G_s}}(d,z)&=v(z)+u(z)\sigma(z)-\sigma(z)^2-\sigma'(z)=v_\sigma(z),\\
Y_{\left(\mc W_{(u,v);\sigma}\right)^{G_s}}(s,z)&=\sigma(z),
\end{aligned}
$$
while the fields $a(z)$ and $a^*(z)$ are unchanged. Under the natural linear identifications of the one-dimensional factors, these are the same fields which appear in the module
$$\mc W_{G_\sigma(u,v);\sigma}=\mc W_{G_\sigma(u,v)}\otimes\C_\sigma=\operatorname{Loc}M\otimes\C_{u_\sigma}\otimes\C_{v_{\sigma}}\otimes\C_\sigma.$$
We thus obtain
\beq\label{isom W G sigma}
\left(\mc{W}_{(u,v);\sigma}\right)^{G_s}\simeq\mc{W}_{G_\sigma(u,v)}\otimes\C_\sigma
\eeq
as \((\widetilde W_{-2}\otimes\mc{S})\)-modules. For the $U_s-$twist we have
\beq\label{Us twisted module}
\left(\mc{W}_{(u,v);\sigma}\right)^{U_s}\simeq \operatorname{Loc}M\otimes \C_u\otimes \C_v\otimes \C_\sigma
\eeq
as vector spaces. We are interested in the $V_{-2}(\slt)$-module structure obtained by restriction along the critical generalized Wakimoto map, namely by the fields
\beq\label{Y Us u v sigma}
Y_{\left(\mc{W}_{(u,v);\sigma}\right)^{U_s}}(\widetilde{\omega}_{-2}(x),z),\qquad x\in V_{-2}(\slt).
\eeq
These are the $U_s$-twisted analogues of the generalized Wakimoto fields \eqref{gen wak u v}.
\begin{proposition}\label{lem:Us-twist-wakimoto}
Let $\mc{W}_{(u,v)}$ be a generalized Wakimoto module and let $\sigma\in\mc{K}$. Endow the $U_s$-twisted module $\left(\mc W_{(u,v);\sigma}\right)^{U_s}$ with the $V_{-2}(\slt)$-module structure
defined by the fields \eqref{Y Us u v sigma}. Then there is a natural isomorphism
$$\left(\mc W_{(u,v);\sigma}\right)^{U_s}\simeq\mc W_{G_\sigma(u,v)}$$
as $V_{-2}(\slt)$-modules, where $G_\sigma$ is given by \eqref{Gsigma}.
\end{proposition}
\begin{proof}
By definition of the twisted module structure, for every $x\in V_{-2}(\slt)$ we have
$$Y_{\left(\mc W_{(u,v);\sigma}\right)^{U_s}}\bigl(\widetilde\omega_{-2}(x),z\bigr)=Y_{\mc W_{(u,v);\sigma}}\bigl(U_s\widetilde\omega_{-2}(x),z\bigr),$$
and due to \eqref{Us Gs} we have
$$Y_{\mc W_{(u,v);\sigma}}\bigl(U_s\widetilde\omega_{-2}(x),z\bigr)=Y_{\mc W_{(u,v);\sigma}}\bigl(G_s\widetilde\omega_{-2}(x),z\bigr)=Y_{\left(\mc W_{(u,v);\sigma}\right)^{G_s}}\bigl(\widetilde\omega_{-2}(x),z\bigr).$$
Thus, after restriction along the critical generalized Wakimoto map, the $U_s$- and $G_s$-twisted modules have the same $V_{-2}(\slt)$-module structure. In addition, due to the isomorphism \eqref{isom W G sigma} of $(\widetilde{W}_{-2}\otimes\mc{S})$-modules, we get
$$Y_{\left(\mc W_{(u,v);\sigma}\right)^{G_s}}\bigl(\widetilde\omega_{-2}(x),z\bigr)=Y_{G_\sigma(u,v)}(x,z)\otimes\operatorname{Id}_{\C_\sigma},$$
for every $x\in V_{-2}(\slt)$. So, we obtain 
$$\left(\mc W_{(u,v);\sigma}\right)^{U_s}\simeq\mc W_{G_\sigma(u,v)}\otimes\C_\sigma\simeq\mc W_{G_\sigma(u,v)}$$
as $V_{-2}(\slt)$-modules, where in the last isomorphism we used the fact that $\C_\sigma=\C\vac_\sigma$ is one-dimensional and  $V_{-2}(\slt)$ acts as the identity on $\C_\sigma$, so that the map
$$\mc W_{G_\sigma(u,v)}\otimes\C_\sigma\longrightarrow\mc W_{G_\sigma(u,v)},\qquad w\otimes\vac_\sigma\longmapsto w,$$
is an isomorphism of $V_{-2}(\slt)$-modules. 
\end{proof}

\subsection{Comparison with the gauge action on oper connections}
We now compare the action \eqref{Gsigma W}, induced on the critical generalized Wakimoto modules by the vertex algebra automorphism $U_s$, with the gauge action on $\mathfrak{sl}_2$-oper connections. We first briefly recall the latter \cite{DS85,fr07} (see also \cite{LacroixVicedo2018}).
\begin{definition}
The unipotent gauge group is the group
$$N_+(\mc{K})=\left\{\exp\bigl(\sigma(z)e\bigr)\;\middle|\;\sigma(z)\in\mc{K}\right\},$$
with the group structure $e^{\sigma e}\circ e^{\tau e}=e^{(\sigma+\tau)e}$, $(e^{\sigma e})^{-1}=e^{-\sigma e}$. It acts on
$\operatorname{op}_{\mathfrak{sl}_2}(D^\times)$ by 
\beq\label{gsigma op}
\begin{aligned}
e^{\ad(\sigma e)}:\quad \op_{\slt}(D^\times) &\longrightarrow \op_{\slt}(D^\times),\\ 
\mathcal \nabla &\longmapsto e^{\sigma e}\nabla e^{-\sigma e}.
\end{aligned}
\eeq
The space of $\mathfrak{sl}_2$-opers on $D^\times$ is the quotient
$$
\Op_{\slt}(D^\times)=\frac{\op_{\slt}(D^\times)}{N_+(\mc{K})}.
$$
Thus, an oper is the gauge-equivalence class
$$[\nabla^{\op}]=\left\{e^{\ad(\sigma e)}\nabla^{\op} \;\middle|\;\sigma\in\mc{K}\right\}.$$
\end{definition}
In the standard $\slt$ matrix representation, the gauge $e^{\sigma e}$ is realized as
$$
e^{\sigma s}=
\begin{pmatrix}
1&\sigma\\
0&1
\end{pmatrix}
$$
and
$$
e^{\ad(\sigma e)}\left(
\partial_z+
\begin{pmatrix}
p&r\\
1&-p
\end{pmatrix}
\right)
=
\partial_z+
\begin{pmatrix}
p+\sigma&r-2p\sigma-\sigma^2-\sigma'\\
1&-p-\sigma
\end{pmatrix}.
$$
In other words, for the oper connection
\beq\label{op conn sec 5}
\nabla^{\op}_{(p,r)}=\partial_z+f+p(z)h+r(z)e,
\eeq
with $p,r\in\mc{K}$, the action of the gauge $e^{\sigma e}$ is explicitly  given by
$$e^{\ad(\sigma e)}\nabla^{\op}_{(p,r)}=\nabla^{\op}_{g_\sigma(p,r)},$$
where
\beq\label{g sigma p r}
g_\sigma(p,r)=\left(p+\sigma,\,r-2p\sigma-\sigma^2-\sigma'\right).
\eeq

Due to \eqref{delta mu p r} the parameter $p$ in the oper connection  \eqref{op conn sec 5} is the coefficient of a connection on $\Omega^{1/2}(D^\times)$, while $r$ is the coefficient of a $2$-form on $D^\times$. The transformations laws for the coefficients $(p,r)$ of the oper connection \eqref{op conn sec 5} under $\varphi\in\Aut\mc{O}$ are given by \eqref{p phi r phi} , namely:
\begin{subequations}\label{varphi * p r}
\beq
(p^\varphi,r^\varphi)=\left((p\circ\varphi)\,\varphi'-\frac12\frac{\varphi''}{\varphi'},(r\circ\varphi)\,(\varphi')^2\right).
\eeq
It follows from this that it is natural to regard the gauge group $N_+(\mc K)$ to be parametrized by $1$-forms:
$$N_+(\mc K)=\left\{\exp\bigl(\sigma(z)e\bigr)\;\middle|\;\sigma(z)dz\in\Omega^{1}(D^\times)\right\}.$$
In particular, the transformation of the coefficient $\sigma$ under $\varphi\in\Aut\mc{O}$ is given by:
\beq
\sigma^\varphi=(\sigma\circ\varphi)\,\varphi'.
\eeq
\end{subequations}
The following proposition, which is the analogue of Theorem \ref{thm:GK-action-wakimoto} (ii), is known  \cite{bedr02,FrenkelBenZvi2004}:
\begin{proposition}\label{prop: equivariant quotient op}
Let the gauge group $N_+(\mc{K})$ be parametrized by 1-forms as above. The quotient map
\beq\label{op Op}
\op_{\slt}(D^\times)\longrightarrow\frac{\op_{\slt}(D^\times)}{N_+(\mc K)}=\Op_{\slt}(D^\times)
\eeq
is $(\Der\mc{O},\Aut\mc{O})$-equivariant. In other words, both $\Der\mc{O}$ and $\Aut\mc{O}$ map $N_+(\mc K)$-orbits to $N_+(\mc K)$-orbits.
\end{proposition}
\begin{proof}
The proof follows the same steps as the proof of Theorem \ref{thm:GK-action-wakimoto} (ii), replacing \eqref{Gsigma} with \eqref{g sigma p r} and \eqref{varphi * u v} with \eqref{varphi * p r}.
\end{proof}

The compatibility of the action \eqref{Gsigma W} on generalized Wakimoto modules and the action \eqref{gsigma op} on oper connections is obtained by considering the equivariant map $\mc{L}$ introduced in  \eqref{L(u,v)}. Indeed, we have the following:
\begin{theorem}\label{prop:gauge-equivariance}
The $(\Der\mc{O},\Aut\mc{O})$-equivariant bijection
$$\genWak\xrightarrow{\;\sim\;}\operatorname{op}_{\mathfrak{sl}_2}(D^\times),\qquad\mathcal W_{(u,v)} \longmapsto \nabla_{\mathcal L(u,v)},$$
intertwines the action \eqref{Gsigma W} of the generalized Wakimoto automorphisms with the unipotent gauge action \eqref{gsigma op}  on oper connections.
More precisely, for every
$\sigma\in\mc{K}$,
$$\mathcal L\bigl(G_\sigma(u,v)\bigr)=g_\sigma\bigl(\mathcal L(u,v)\bigr).$$
Equivalently, the map $\mc{L}$ induces a bijection $\overline{\mc{L}}$ between the $G_{\mc{K}}$-orbits of the generalized Wakimoto modules and the gauge-equivalence classes of $\mathfrak{sl}_2$-oper connections:
\begin{subequations}\label{wak/G = Op}
\beq
\overline{\mc{L}}:\frac{\genWak}{G_{\mc{K}}}\xrightarrow{\;\sim\;}\frac{\operatorname{op}_{\mathfrak{sl}_2}(D^\times)}{N_+(\mc{K})}=\operatorname{Op}_{\slt}(D^\times),
\eeq
given by
\beq
\overline{\mc{L}}\,[\mc{W}_{(u,v)}]=[\nabla^{\op}_{\mc{L}(u,v)}].
\eeq
\end{subequations}
\end{theorem}
\begin{proof}
The map $\mc{L}$ given by \eqref{L(u,v)} is bijective, and 
\begin{align*}
\mathcal L\bigl(G_\sigma(u,v)\bigr)&=\mc{L}\left(u-2\sigma,\,v+u\sigma-\sigma^2-\sigma'\right)=\left(-\frac12u+\sigma,\,v+u\sigma-\sigma^2-\sigma'\right).
\end{align*}
Similarly,
\begin{align*}
g_\sigma\bigl(\mathcal L(u,v)\bigr)&=g_\sigma\left(-\frac12u,v\right)=\left(-\frac12u+\sigma,\,v+u\sigma-\sigma^2-\sigma'\right),
\end{align*}
so that $\mathcal L\circ G_\sigma=g_\sigma\circ\mathcal L$. It follows from this that for every $\sigma\in\mc{K}$ we have
$$[\mc{L}\mc{W}_{{G_\sigma}(u,v)}]=[\nabla_{\mc{L}G_\sigma(u,v)}]=[\nabla_{g_\sigma\mc{L}(u,v)}]=[\nabla_{\mc{L}(u,v)}],$$
so the map \eqref{wak/G = Op} is well defined and bijective.
\end{proof}

\section{The critical center and generalized Wakimoto modules}\label{sec:center}

In this section we describe the action of the critical center on generalized Wakimoto modules and compare their central characters with the associated $\slt$-opers. Although the rest of the paper is formulated on the punctured formal disc, we first consider in this section the vertex-algebraic center $Z(V_{-2}(\slt))$ and then pass to the center of the completed affine enveloping algebra. The two versions of the Feigin–Frenkel theorem identify these centers with algebras of functions on $\slt$-opers on the formal disc $D$ and on the punctured disc $D^\times$, respectively \cite[Ch.4]{fr07}.

In the  $\slt$ case this relation is particularly explicit: at the critical level the Segal--Sugawara field,  which generates the center, transforms as a projective connection, and projective connections are in turn naturally identified with $\slt$-opers. We compute the image of the critical Segal-Sugawara field under the generalized Wakimoto map and show that it acts on $\mc{W}_{(u,v)}$ by the scalar field
\beq\label{C u v 1}
C_{(u,v)}(z) = \frac14u(z)^2-\frac12u'(z)+v(z),
\eeq
The resulting projective connection
$$\partial_z^2-C_{(u,v)}(z)$$
coincides with the one obtained by putting the associated oper connection into canonical form. Thus the central character of $\mc{W}_{(u,v)}$ recovers the oper determined by the geometric construction of the previous section.

For $v=0$, the map \eqref{C u v 1} is related to the usual Miura map, so that the above construction extends the standard description of Wakimoto central characters. The generalized setting has two distinguishing features, which are absent in the standard one. First, the map $(u,v)\mapsto C_{(u,v)}$ defined by \eqref{C u v 1} is surjective onto $\mc K=\C((z))$, whereas the usual Miura map is not. Consequently, every projective connection on $D^\times$, and hence every continuous character of the completed critical center, is realized by at least one generalized Wakimoto module. Second, generalized Wakimoto modules in the same $G_{\mc K}$-orbit have the same central character. We prove these statements, together with their compatibility with formal changes of coordinates, in the present section.

Before proceeding, we fix some notation. We write
$$\mc{O}(D)=\C[[z]]=\mc{O},\qquad\mc{O}(D^\times)=\C((z))=\mc{K},$$
and, for $U=D,D^\times$, denote the space of projective connections on $U$ by
$$\operatorname{ProjConn}(U)=\left\{\partial_z^2-q(z):\Omega^{-1/2}(U)\longrightarrow\Omega^{3/2}(U)\ \middle|\ q(z)\in\mathcal O(U)\right\}.$$
The action of $\operatorname{Aut}\mc{O}$ is given by
$$q\longmapsto q^\varphi=(q\circ\varphi)(\varphi')^2-\frac12\frac{\varphi'''}{\varphi'}+\frac34\left(\frac{\varphi''}{\varphi'}\right)^2,$$
for $\varphi\in\operatorname{Aut}\mc{O}$, with infinitesimal transformation law
$$\delta_\mu q=\mu q'+2\mu' q-\frac12\mu''',$$
for $-\mu(z)\partial_z\in\operatorname{Der}\mc{O}$.

\subsection{The center of the vertex algebra $V_{-2}(\slt)$} \label{subsec:centerva}
Recall that the center $Z(V)$ of a vertex algebra $V$ is defined as
$$Z(V)=\{a\in V \mid [a_\lambda b]=0\; \forall b\in V \}.$$
In \eqref{def:S} we denoted by $S$ the quadratic Segal--Sugawara vector; let
$$S(z)=\sum_{m\in\mathbb Z}S_mz^{-m-2},$$
be its expansion in modes, so that $S_{(m)}=S_{m-1}$. If follows from \eqref{S lambda x} that at critical level $k=-2$ the elements $S_m\vac$, $m\leq-2$ are central (while $S_m\vac=0$ for $m\geq-1$), and the center of $V_{-2}(\mathfrak{sl}_2)$ is generated by the modes \(S_m\) with \(m\leq -2\) (see \cite[Thm. 3.5.1]{fr07}). Equivalently,
$$Z(V_{-2}(\slt))\simeq\mathbb C[S_m\mid m\leq -2]\vac.$$
We describe the $\Der\mc{O}$ transformation of the Segal-Sugawara field $S(z)=Y(S,z)$.
\begin{lemma}\label{lem: delta mu S}
For every level $k$ the Segal-Sugawara field satisfies the following infinitesimal $\Der\mc{O}$-transformation:
\beq
\delta_\mu S(z)=\mu(z)\partial_z S(z)+2 \mu'(z) S(z)+\frac{k}{4}\mu'''(z),
\eeq
In particular, at critical level $k=-2$, the Segal-Sugawara field transforms as a $\End(V_{-2}(\slt))$-valued projective connection.
\end{lemma}
\begin{proof}
The Segal-Sugawara vector \eqref{def:S} is
$$S=\frac12\left(f_{-1}e_{-1}+e_{-1}f_{-1}+\frac12 h_{-1}h_{-1}\right)\vac,$$
and from \eqref{Ln xm} we get:
\begin{align*}
L_n S=\frac12\bigg(f_{n-1}e_{-1}+&f_{-1}e_{n-1}+e_{n-1}f_{-1}+e_{-1}f_{n-1}\\
&\quad+\frac12 h_{n-1}h_{-1}+\frac12 h_{-1}h_{n-1}\bigg)\vac,
\end{align*}
for every $n\geq -1$, from which we immediately obtain
$$L_{-1} S=\partial S,\qquad L_0 S=2S.$$
For $n\geq 1$, since $x_m\vac=0$ for $m\geq 0$, the above reduces to
$$L_n S=\frac12\left(f_{n-1}e_{-1}+e_{n-1}f_{-1}+\frac12 h_{n-1}h_{-1}\right)\vac.$$
Using the $\slth$ commutation relations \eqref{slth relations} we obtain
$$L_n S=\frac{3k}{2}\vac \delta_{n,2},\qquad n\geq 1,$$
and from \eqref{def:delta mu}, we deduce
\begin{align*}
\delta_{\mu}S(z)&=\mu(z)Y(\partial S,z)+\mu'(z)Y(2S,z)+\frac{\mu'''(z)}{6}Y(\frac{3k}{2}\vac,z)\\
&=\mu(z)\partial_zS(z)+2\mu'(z)S(z)+\frac{k}{4}\mu'''(z).
\end{align*}
For $k=-2$, the above coincides with the infinitesimal transformation law for a projective connection.
\end{proof}
For $k\neq -2$, the above result follows also from the identity
\beq\label{Sk lambda S}
[T{\,}_\lambda S]=\partial S+2\lambda S+\frac{k}{4}\lambda^3,
\eeq
which is a consequence of \eqref{def:T} and \eqref{Sk lambda Sk}. At critical level the vector $T$ is not defined, but it is possible to obtain the critical level relations by a limiting procedure from the non critical ones. This is the approach outlined in \cite[3.5.6]{fr07}

We describe the Feigin-Frenkel result  by means of central characters. 
\begin{definition}
We denote by
$$\operatorname{Hom}(Z(V_{-2}(\slt)),\C)=\left\{\chi:Z(V_{-2}(\slt))\to \C \mid \chi\, \text{is a homomorphism}\right\},$$
the space of central characters on $V_{-2}(\slt)$, that is, of unital $\C$-algebra homomorphisms from $Z(V_{-2}(\slt))$ to $\C$, where the product on the center is the normally ordered product $:ab:=a_{(-1)}b$.
\end{definition}
If $\chi$ is a central character and $\chi(S_m\vac)=c_m$ for some $c_m\in\C$, $m\leq -2$, then
$$c_{\chi}(z)=\sum_{m\leq -2}c_mz^{-m-2}\in\C[[z]],$$
and it follows from the above lemma that $c_\chi$ transforms as the coefficient of a projective connection on $D$. Conversely, every projective connection on $D$ defines a central character by the above rule. We thus get a bijection
$$\operatorname{Hom}(Z(V_{-2}(\slt)),\C)\simeq \operatorname{ProjConn}(D),$$
given by
$$\chi\longmapsto \partial^2_z-c_{\chi}(z).$$
\begin{remark}
In the $\slt$ case, projective connections on $D$ are naturally identified with with $\slt$ opers over $D$.  Thus the above identification is the $\slt$ realization, for central characters, of the Feigin--Frenkel description 
$$Z(V_{-2}(\slt))\simeq \operatorname{Fun}(\Op_{\slt}(D))$$
of the critical center in terms of functions on the space of opers. \cite[Ch. 4]{fr07}
\end{remark}
\subsection{The center of the completed universal enveloping algebra $\widetilde{U}_{-2}(\slth)$}  \label{subsec:centerva2}
The corresponding statement for the completed enveloping algebra of the affine algebra $\slth$ is the meromorphic version of the Feigin--Frenkel theorem. We start with the quotient of the universal enveloping algebra of $\slth$ by the ideal $(K+2)$:
$$U_{-2}(\slth)=U(\slth)/(K+2),$$
and we introduce its completion by the inverse limit
$$\widetilde{U}_{-2}(\slth)=\varprojlim_N U_{-2}(\slth)/I_N,$$
where the $I_N$ are the left ideals
$$I_N=U_{-2}(\slth)(\slt\otimes t^N\C[[t]]).$$
This construction endows $\widetilde{U}_{-2}(\slth)$ with a linear topology, with $\left\{I_N\right\}_{N\in\Z}$ forming a fundamental system of neighborhoods of $0$. We denote by
$$Z_{-2}(\slth)=Z\!\left(\widetilde U_{-2}(\slth)\right) \subset\widetilde{U}_{-2}(\slth) $$
the center of the completed enveloping algebra, equipped with the induced topology. By a result of Beilinson--Drinfeld \cite[Thm. 3.7.7]{bedr02} (see also \cite[Prop. 4.3.4]{fr07}), this center is canonically identified with the topological enveloping algebra associated with the vertex-algebraic center $Z(V_{-2}(\slt))$. In the present $\slt$ case, this gives the following explicit description. The modes $S_m$, $m\in\Z$, of the central field $S(z)$ belong to $Z_{-2}(\slth)$, and the latter is topologically generated by them. More precisely, introducing the family of ideals
$$J_N=(S_m\mid m>N)$$
in the polynomial algebra $\C[S_m\mid m\in\Z],$ then
$$Z_{-2}(\slth) \simeq \varprojlim_N\C[S_m\mid m\in\Z]/J_N,$$
so that $Z_{-2}(\slth)$ can be regarded as the completion of the polynomial algebra $\C[S_m\mid m\in\Z]$ with respect to the topology defined by the ideals $J_N$. This is the form of the center that will be used below.

Let $\chi:Z_{-2}(\slth)\longrightarrow\C$ be a central character, equip $\chi:Z_{-2}(\slth)$ with the above topology and $\C$ with the discrete topology. If $\chi$ is continuous, then there exists $N\in\mathbb Z$ such that $J_N\subseteq\ker\chi,$ or equivalently,
$$\chi(S_m)=0\qquad\text{for all }m>N.$$
Conversely, if $c_m=0$ for all $m>N$, the assignment
$S_m\mapsto c_m$ defines a character of $\C[S_m\mid m\in\Z]/J_N$. Composing with the natural projection from $Z_{-2}(\slth)$ gives the unique continuous central character with these values.
\begin{definition}
We denote by
$$\operatorname{Hom}_c(Z_{-2}(\slth),\C)=\left\{\chi:Z_{-2}(\slth)\to \C \mid \chi\, \text{is a continuous homomorphism}\right\},$$
the space of continuous, with respect to the above specified topologies, central characters on $\widetilde{U}_{-2}(\slth)$. 
\end{definition}
If $\chi$ is a continuous central character then
$$c_{\chi}(z)=\sum_{m\in\Z}\chi(S_m)z^{-m-2}\in\C((z)),$$
and it follows from \eqref{lem: delta mu S} that $c_\chi$ transforms as the coefficient of a projective connection on $D^\times$. Conversely, every projective connection $\partial^2_z-c(z)$ on $D^\times$ defines a continuous central character by 
$$\chi_c(S_m)=\res_{z=0}z^{m+1}c(z)dz,\qquad m\in\Z,$$
so that we obtain an equivariant bijection
\beq\label{hom projconn}
\begin{aligned}
\operatorname{ProjConn}(D^\times)\xrightarrow{\sim}&\operatorname{Hom}_c(Z_{-2}(\slth),\C),\\
\partial_z^2-c(z) &\longmapsto \chi_c.
\end{aligned}
\eeq
The continuous central characters are therefore naturally parametrized by projective connections on $D^\times$.
\begin{remark}
As on the formal disc, projective connections on $D^\times$ are naturally identified with $\slt$-opers on $D^\times$. Thus \eqref{hom projconn} expresses, at the level of continuous central characters, the Feigin--Frenkel identification
$$Z_{-2}(\slth)\simeq\operatorname{Fun}(\Op_{\slt}(D^\times));$$
see \cite[Ch.~4]{fr07}.
\end{remark}

\begin{remark}
One of the reasons for introducing the above topology  is its relation with the notion of smooth modules. A $\widetilde U_{-2}(\slth)$-module $M$ is called smooth if, for every $v\in M$, there exists $N\in\mathbb Z$ such that $I_Nv=0.$ Let $\rho:\widetilde U_{-2}(\slth)\times M\rightarrow M$ denotes the action, and endow $\widetilde U_{-2}(\slth)$ with  the topology introduced above and $M$ with the discrete topology. For every fixed $v\in M$, consider the map $\rho_v:\widetilde U_{-2}(\slth)\longrightarrow M$, with $u\mapsto \rho(u,v)$. If $\rho_v$ is continuous then  $\rho_v^{-1}(\left\{0\right\})$ is an open neighborhood of $0$. Hence, it contains some $I_N$, so that $I_Nv=\rho_v(I_N)=0$.  Thus, the smoothness of $M$  is equivalent to the continuity of $\rho_v$ for every $v\in M$. The above description of continuous central characters is thus a special case of the above general construction.
\end{remark}

\subsection{The center in the generalized Wakimoto realization}
We now describe the image of the center of $V_{-2}(\slt)$ under the generalized Wakimoto realization, and the corresponding relation between the center $Z_{-2}(\slth)$ of the completed enveloping algebra $\widetilde{U}_{-2}(\slth)$ and the generalized Wakimoto modules. In the standard Wakimoto case, the image of $Z(V_{-2}(\slt))$ under the Wakimoto realization $\omega_{-2}$ is the Feigin-Fuchs field
$$C(z)=Y(C,z)=\sum_{m\in\Z}C_mz^{-m-2},$$
where
$$C=\omega_{-2}(S)=\frac14 :b^2:-\frac12 \partial b.$$
Since the Wakimoto homomorphims is injective one can describe the critical center of $V_{-2}(\slt)$ as
$$Z\bigl(V_{-2}(\mathfrak{sl}_2)\bigr)\simeq\mathbb C[C_m\mid m\leq-2]\vac.$$
The description of the center under the generalized Wakimoto realization $\widetilde{\omega}_{-2}$ is provided by the following:
\begin{proposition}\label{prop:C properties}
Let $k=-2$, put $\widetilde{C}=\widetilde{\omega}_{-2}(S)$, and denote
$$\widetilde{C}(z)=Y(\widetilde{C},z)=\sum_{m\in\Z}\widetilde{C}_mz^{-m-2}.$$
\begin{enumerate}[i)]
\item The vector $\widetilde{C}$ has the explicit expression
\beq\label{def:C}
\widetilde{C}=\frac14 b^2-\frac12 \partial b+d,
\eeq
namely $\widetilde{C}=C+d$.
The center of the vertex algebra $V_{-2}(\slt)$ admits the realization
\beq\label{ZV -2}
Z\bigl(V_{-2}(\mathfrak{sl}_2)\bigr)\simeq\mathbb C[\widetilde{C}_m\mid m\leq-2]\vac.
\eeq
\item The field $\widetilde{C}(z)$ has the infinitesimal transformation law of a projective
connection, namely
\beq\label{delta mu C}
\delta_\mu \widetilde{C}(z)=\mu(z)\,\partial_z \widetilde{C}(z)+2\mu'(z)\widetilde{C}(z)-\frac12\mu'''(z),
\eeq
for every $-\mu(z)\partial_z\in\Der\mc{O}$.
\item $\widetilde{C}$ is invariant under the critical gauge automorphisms:
$$G_s(\widetilde{C})=\widetilde{C}.$$
for every $s\in\mc{S}$. Equivalently, at the level of fields, $G_s \widetilde{C}(z)G_s^{-1}=\widetilde{C}(z)$.
\end{enumerate}
\end{proposition}
\begin{proof}
\begin{enumerate}[i)]
\item For $k\neq -2$, since $S=(k+2)T$ and using Proposition~\ref{prop:generalized-conformal-field} we obtain
$$\widetilde{\omega}_k(S)=(k+2):\partial a^*a:+\frac14:b^2:-\frac12\partial b+d.$$
from which we get that $\widetilde{\omega}_{-2}(S)$ is equal to \eqref{def:C}. Since $\widetilde{\omega}_{-2}$ is injective and $S$ generates the center, we immediately obtain \eqref{ZV -2}.
\item Identity \eqref{delta mu C} follows from Lemma \ref{lem: delta mu S} and from the fact that the map $\widetilde{\omega}_{-2}$ preserves the quasi-conformal structure.
\item Using \eqref{Gs b d}, since the fields $b,d,s$ are pairwise commuting, and since at critical level $[b_\lambda b]=[d_\lambda d]=[s_\lambda s]=0$ we obtain
\begin{align*}
G_s(\widetilde{C})&=\frac14(b-2s)^2-\frac12\partial(b-2s)+d+bs-s^2-\partial s\\
&=\frac14b^2-\frac12\partial b+d=\widetilde{C}.
\end{align*}
The identity $G_s \widetilde{C}(z)G_s^{-1}=\widetilde{C}(z)$ then follows immediately.
\end{enumerate}
\end{proof}
We now describe how the generalized Wakimoto modules enter into the description of the critical center $Z_{-2}(\slth)$. The construction is the precise analogue of the Feigin-Frenkel description of the center through Wakimoto modules. The critical center $Z_{-2}(\slth)$ is topologically generated by the coefficients $S_m$, $m\in\Z$ of the Segal-Sugawara field, and  since $\widetilde{C}=\widetilde{\omega}_{-2}(S)$ and $\widetilde{\omega}_{-2}$ is injective, we can equivalently describe the center as topologically generated by the coefficients $\widetilde{C}_m=C_m+d_m$, $m\in\Z$. For every Wakimoto module  $\mathcal W_{(u,v)}$, the central field $\widetilde{C}(z)$ introduced above acts by the scalar field
\beq\label{C u v}
C_{(u,v)}(z)=\frac14u(z)^2-\frac12 u'(z)+v(z),
\eeq
namely
$$\left.\widetilde{C}(z)\right|_{\mathcal W_{(u,v)}}=C_{(u,v)}(z)\,\mathrm{id},$$
where since $u,v\in\mc{K}$, also $C_{(u,v)}\in\mc{K}$. We thus obtain a family of continuous  central characters
$$\chi_{(u,v)}:Z_{-2}(\slth)\longrightarrow\C,$$
explicitly given by
$$\chi_{(u,v)}(S_m)=\res_{z=0}z^{m+1}C_{(u,v)}(z)dz,\qquad m\in\Z,$$
and we can write
$$C_{(u,v)}(z)=\sum_{m\in\Z}\chi_{(u,v)}(S_m)z^{-m-2}.$$
We will say that $C_{(u,v)}(z)$ is the scalar field associated to the central character $\chi_{(u,v)}$.  The above construction defines a map
$$
\begin{aligned}
\Phi:\genWak&\longrightarrow \operatorname{Hom}_{c}\bigl(Z_{-2}(\slth),\C\bigr)\\
\mc{W}_{(u,v)}&\longmapsto \chi_{(u,v)}
\end{aligned}
$$
For comparison, in the standard Wakimoto construction the scalar
field associated with $\mc W_{(u)}$ is
\[
C_{(u,0)}(z)=\frac14u(z)^2-\frac12u'(z).
\]
The standard Wakimoto family does not realize every continuous central character. Indeed,  any $q\in\mc{K}$ of the form
$$q(z)=\frac{a}{z^{2m+1}}+O(z^{-2m}),\qquad a\neq 0,\,m\geq1,$$
cannot be written as $C_{(u,0)}$ for any $u\in\mc K$, since if $u$ has a pole of order $r\geq2$, then $C_{(u,0)}$ has a pole of order $2r$, whereas
$u\in z^{-1}\mc O$ implies $C_{(u,0)}\in z^{-2}\mc O$.
The generalized construction removes this obstruction, as the following theorem shows.
\begin{remark}
Every regular-singular projective connection admits a Miura preimage with at most a simple pole. More precisely, for every $q\in z^{-2}\mc O$ there exists $u\in z^{-1}\mc O$ such that
$$q=\frac14u^2-\frac12u';$$ 
see \cite[Cor.~9.2.5]{fr07}. Thus every continuous central character whose associated projective connection is regular-singular is already realized by a standard Wakimoto module. When $q\in\mc O$, a Miura preimage can moreover be chosen in $\mc O$. In particular, every central character of $Z(V_{-2}(\slt))$, corresponding to a projective connection on $D$, is realized by the standard construction.
\end{remark}
We know that generalized Wakimoto modules are naturally parametrized by \eqref{delta mu b d}. Similarly, due to \eqref{hom projconn}, continuous characters are parametrized by projective connections. As a consequence, we have the following result:
\begin{theorem}\label{thm:central-character-projective}
\begin{enumerate}[i)]
\item  Let
\begin{subequations}\label{def:mu}
\beq
\mu:\operatorname{Conn}\bigl(\Omega^{-1}(D^\times)\bigr) \times \Omega^2(D^\times)\longrightarrow \operatorname{ProjConn}(D^\times)
\eeq
be given by
\beq
\mu\left(\partial_z+u(z),v(z)(dz)^2\right)=\partial_z^2-\left(\frac14u(z)^2-\frac12u'(z)+v(z)\right).
\eeq
\end{subequations}
The diagram
\[
\begin{tikzcd}[column sep=large,row sep=large]
\operatorname{Conn}\bigl(\Omega^{-1}(D^\times)\bigr) \times \Omega^2(D^\times)
\arrow[r, "\mu", two heads]
 \arrow[d, "\sim", "\eqref{delta mu b d}"']
&
\operatorname{ProjConn}(D^\times)
\arrow[d, "\sim", "\eqref{hom projconn}" ']
\\
\genWak
 \arrow[r, "\Phi", two heads]
&
\operatorname{Hom}_{c}\bigl(Z_{-2}(\slth),\C\bigr),
\end{tikzcd}
\]
commutes and it is $(\Der\mc{O},\Aut\mc{O})$-equivariant. The horizontal maps are surjective.
\item The fibers of $\Phi$ are precisely the
$G_{\mathcal K}$-orbits. In particular, $\Phi$ induces a bijection
\beq\label{wak G hom}
\overline{\Phi}:\frac{\genWak}{G_{\mathcal K}}\xrightarrow{\makebox[0.8cm]{\(\sim\)}}\operatorname{Hom}_{c}\bigl(Z_{-2}(\widehat{\mathfrak{sl}}_2),\mathbb C\bigr).
\eeq
All generalized Wakimoto modules in the same equivalence class have the same central character $\chi_{(u,v)}=\overline{\Phi}([\mc{W}_{(u,v)}])$, which is the central character with associated scalar field $C_{(u,v)}(z)$.
\end{enumerate}
\end{theorem}
\begin{proof}
\begin{enumerate}[i)]
\item 
To prove that the map $\mu$ is well-defined, note that if
$$c=\frac14u^2-\frac12 u'+v,$$
where $u$ and $v$ trasform as in \eqref{varphi u v}, then
\begin{align*}
c^\varphi&=\frac14 (u^\varphi)^2-\frac{1}{2}(u^\varphi)'+v^\varphi\\
=&\frac14 \left((u\circ\varphi)\varphi'+\frac{\varphi''}{\varphi'}\right)^2-\frac{1}{2}\left((u\circ\varphi)\varphi'+\frac{\varphi''}{\varphi'}\right)'+(v\circ\varphi)(\varphi')^2\\
=&(c\circ\varphi)(\varphi')^2-\frac12\left\{\varphi,z\right\},
\end{align*}
which is the transformation law of a projective connection. The surjectivity of $\mu$ follows by noticing that $\mu(\partial_z,v(z)(dz)^2)=\partial^2_z-v(z)$. To prove that $\Phi$ is onto, let $\chi$ be a continuous character, and set
$$q_m=\chi(S_m),\qquad q(z)=\sum_{m\in\mathbb Z}q_mz^{-m-2}.$$
By continuity, $q_m=0$ for $m$ sufficiently large, so that $q(z)\in\mathcal K$. The generalized Wakimoto module $\mathcal W_{(0,q)}$ satisfies $C_{(0,q)}(z)=q(z),$ and hence
$$\chi_{(0,q)}(S_m)=q_m=\chi(S_m) \qquad m\in\mathbb Z.$$
Since the elements $S_m$ topologically generate $Z_{-2}(\slth)$, it follows that $\chi_{(0,q)}=\chi$. Therefore, $\Phi$ is surjective.
To show that the diagram commutes, note that
$$\mu(\partial_z+u(z),v(z)(dz)^2)=\partial^2_z-C_{(u,v)}(z),$$
and that the corresponding central character is $\chi_{(u,v)}=\Phi(\mc{W}_{(u,v)}).$
\item  Let $G_\sigma\in G_{\mathcal K}$, for some
$\sigma\in\mathcal K$. By the invariance of $\widetilde{C}(z)$, we have
$$C_{G_\sigma(u,v)}(z)=C_{(u,v)}(z),$$
and therefore $\chi_{G_\sigma(u,v)}=\chi_{(u,v)}.$ Hence $\Phi$ is constant on the $G_{\mathcal K}$-orbits. Conversely, assume that $\chi_{(u,v)}=\chi_{(\tilde u,\tilde v)}.$
This is equivalent to say that their associated scalar fields coincide:
\beq\label{202611310-1}
C_{(u,v)}(z)=C_{(\tilde u,\tilde v)}(z).
\eeq
Now set $\sigma=\frac{u-\tilde u}{2},$ so that $\tilde u=u-2\sigma$. Substituting this into \eqref{202611310-1} we get $\tilde v=v+u\sigma-\sigma^2-\sigma',$ so that
$$(\tilde u,\tilde v)=G_\sigma(u,v),$$
and the two modules lie in the same $G_{\mathcal K}$-orbit. Therefore, the fibers of $\Phi$ are precisely the $G_{\mathcal K}$-orbits.
\end{enumerate}
\end{proof}

\subsection{Canonical form of opers and projective connections}\label{subsec:canonical-oper-projective}
Combining \eqref{wak/G = Op}, \eqref{wak G hom} and
\eqref{hom projconn} gives a bijection
$$\Op_{\slt}(D^\times)\xrightarrow{\sim}\operatorname{ProjConn}(D^\times).$$
We now show that this bijection agrees with the standard identification of $\slt$-opers with projective connections \cite[Ch.~4]{fr07}. More precisely, we show that the oper associated with $\mc W_{(u,v)}$ by gauge reduction corresponds to the projective connection determined by its central character. Let
$$\nabla=\partial_z+
\begin{pmatrix}
p & r\\
1 & -p
\end{pmatrix}
$$
be a  $\slt$-oper connection. From the trasformation laws \eqref{p phi r phi} we know that
$$\left(\partial_z+p(z),r(z)(dz)^2\right)\in\operatorname{Conn}(\Omega^{1/2}(D^\times))\times \Omega^{2}(D^\times).$$
It follows that if $(\psi_1,\psi_2)\in \Omega^{1/2}(D^\times)\oplus \Omega^{-1/2}(D^\times)$ then\footnote{Note that if $\partial_z+p\in \operatorname{Conn}(\Omega^{1/2})$ then $\partial_z-p\in \operatorname{Conn}(\Omega^{-1/2})$, hence $(\partial_z-p)\psi_2\in\Omega^{1/2}$ for $\psi_2\in\Omega^{-1/2}$.}  
$$\Big((\partial_z+p)\psi_1+r\psi_2,(\partial_z-p)\psi_2+\psi_1\Big)\in\Omega^{3/2}(D^\times)\oplus \Omega^{1/2}(D^\times),$$
so that $\nabla$ is the local expression of  an operator
$$\nabla:\Omega^{1/2}(D^\times)\oplus \Omega^{-1/2}(D^\times)\longrightarrow \Omega^{3/2}(D^\times)\oplus \Omega^{1/2}(D^\times).$$
In particular, if
$$\nabla\begin{pmatrix}\psi_1\\\psi_2\end{pmatrix}=\begin{pmatrix}\eta_1\\\eta_2\end{pmatrix}$$
then a short computation shows that
$$\Big(\partial^2_z-\left(p^2+p'+r\right)\Big)\psi_2=\left(\partial_z+p\right)\eta_2-\eta_1,$$
from which we obtain the Sturm-Liouville operator
$$\partial^2_z-q(z):\Omega^{-1/2}(D^\times)\longrightarrow \Omega^{3/2}(D^\times),$$
with 
\beq\label{q p r}
q_{(p,r)}(z)=p(z)^2+p'(z)+r(z).
\eeq  
Under the identification $(p,r)=(-u/2,v)$, the coefficient $q_{(p,r)}$ coincides with $C_{(u,v)}$. It therefore transforms as the coefficient of a projective connection, as shown in the proof of Theorem~\ref{thm:central-character-projective}(i). This gives the map
\beq\label{genmiura}
\begin{aligned}
\mc{M}:\operatorname{Conn}\bigl(\Omega^{1/2}(D^\times)\bigr) \times\Omega^2(D^\times) &\longrightarrow\operatorname{ProjConn}(D^\times),\\
\bigl(\partial_z+p(z),\,r(z)(dz)^2\bigr)&\longmapsto \partial^2_z-q_{(p,r)}(z),
\end{aligned}
\eeq
with $q_{(p,r)}(z)$ given by \eqref{genmiura}. The restriction of this map on the first factor provides the celebrated \emph{Miura map}:
\beq\label{miura}
\begin{aligned}
\operatorname{Conn}\bigl(\Omega^{1/2}(D^\times)\bigr)  &\longrightarrow\operatorname{ProjConn}(D^\times),\\
\partial_z+p(z)&\longmapsto \partial^2_z-\big(p(z)^2+p'(z)\big),
\end{aligned}
\eeq
between the  modified KdV equation and the KdV equation. The above differential-geometric interpretation of the Miura map can be found,  for instance, in \cite{fr07}  and in \cite[Appendix C]{du96}.

A more geometric description is provided by introducing the notion of canonical form of an oper \cite{DS85,fr07}. Applying the gauge transformation $\exp(-p e)$ to the oper connection
$$\nabla^{\op}_{(p,r)}=\partial_z+f+p(z)h+r(z)e
=\partial_z+
\begin{pmatrix}
p(z)&r(z)\\
1&-p(z)
\end{pmatrix},
$$ 
we get
\beq\label{can oper}
\nabla^{\op}_{(0,q)}=\partial_z+f+q_{(p,r)}(z)e=\partial_z+
\begin{pmatrix}
0&q_{(p,r)}(z)\\
1&0
\end{pmatrix},
\eeq
where $q_{(p,r)}$ is given by \eqref{q p r}. This is the \emph{canonical form} of the oper: each $N_+(\mc{K})$-orbit in $\op_{\slt}(D^\times)$ admits a unique representative of the form \eqref{can oper}, and two oper connections $\nabla^{\op}_{(p,r)}$ and $\nabla^{\op}_{(p',r')}$ have the same canonical form if and only if they belong to the same orbit, namely if and only if  $(p',r')=g_{\sigma}(p,r)$ for some $\sigma \in \mc{K}$, where $g_\sigma$ is given by \eqref{g sigma p r}. In addition $q_{(p,r)}$ is gauge invariant:
$$q_{g_\sigma(p,r)}=(p+\sigma)^2+(p+\sigma)'+r-2p\sigma-\sigma^2-\sigma'=q_{(p,r)}.$$
Requiring the canonical form to be preserved under a change of coordinates determines the transformation law of $q$. More precisely, we have:
$$
\partial_z+
\begin{pmatrix}
0&q\\
1&0
\end{pmatrix}
\xmapsto{\;\;\varphi\;\;}
\partial_z+
\begin{pmatrix}
-\frac12\frac{\varphi''}{\varphi'}&(q\circ\varphi)(\varphi')^2\\
1&\frac12\frac{\varphi''}{\varphi'}
\end{pmatrix}
\xmapsto{\exp(\sigma e)}
\partial_z+
\begin{pmatrix}
0&q^\varphi\\
1&0
\end{pmatrix},
$$
where the first map is the transformation law  \eqref{trans law op conn} in $\op_{\slt}(D^\times)$ under $\varphi\in\Aut\mc{O}$, and the second is the gauge in $N_+(\mc{K})$ with $\sigma=\frac12\frac{\varphi''}{\varphi'}$. The resulting transformation is
$$q\longmapsto q^\varphi =(q\circ\varphi)(\varphi')^2-\frac12\left\{\varphi,z\right\},$$
hence $q$ transforms  as the coefficient of a projective connection. We thus get a map
\beq\label{projconn Op}
\begin{aligned}
\operatorname{ProjConn}(D^\times)&\longrightarrow \Op_{\slt}(D^\times)\\
\partial^2_z-q(z)&\longmapsto [\nabla^{\op}_{(0,q)}],
\end{aligned}
\eeq
which, due to the above discussion, is well-defined,  $(\Der\mc{O},\Aut\mc{O})$-equivariant, and bijective, with inverse map 
$$[\nabla^{\op}_{(p,r)}]\longmapsto \partial^2_z-q_{(p,r)}(z).$$
We thus obtain the following analogue of Theorem \ref{thm:central-character-projective}:
\begin{proposition}\label{thm:opers-projective}
The following diagram commutes:
$$
\begin{tikzcd}[column sep=large,row sep=large]
\operatorname{Conn}\bigl(\Omega^{1/2}(D^\times)\bigr) \times \Omega^2(D^\times)\arrow[r, "\mc{M}", two heads]\arrow[d, "\sim", "{\scriptstyle\eqref{delta mu p r}}"']&\operatorname{ProjConn}(D^\times)\arrow[d, "\sim"]\\
\op_{\slt}(D^\times)\arrow[r,"\eqref{op Op}", two heads]&\Op_{\slt}(D^\times),
\end{tikzcd}
$$
and it is $(\Der\mc{O},\Aut\mc{O})$-equivariant. 
\end{proposition}
From what we constructed so far in this section we obtain that projective connections are are related in a natural way with two distinct objects: with continuous central characters due to \eqref{hom projconn} and with $\slt$-opers due to \eqref{projconn Op}. We now show that the two descriptions are compatible:
\begin{corollary}\label{cor:center-opers-projconn}
Recall the map $\mc{L}$ given by \eqref{L(u,v)}. Let 
$$\partial^2_z-C_{(u,v)}(z),\qquad \partial^2_z-q_{(p,r)}(z)$$ 
be, respectively, the projective connection corresponding to the central character $\chi_{(u,v)}$ and to the oper $[\nabla^{\op}_{(p,r)}]$.
Then
$$C_{(u,v)}(z)=q_{\mathcal L(u,v)}(z).$$
Equivalently, the following diagram is commutative:
$$
\begin{tikzcd}[column sep=large,row sep=large]
\operatorname{ProjConn}(D^\times)
\arrow[d,swap,"\eqref{hom projconn}"]
\arrow[dr,"\eqref{projconn Op}"]&
\\
\operatorname{Hom}_c\bigl(Z_{-2}(\slth),\C\bigr)\arrow[r,"\scriptstyle\overline{\mc{L}}\circ\overline{\Phi}^{-1}"]&\operatorname{Op}_{\slt}(D^\times),
\end{tikzcd}
$$
where $\overline{\mc{L}}$ is  given in \eqref{wak/G = Op} and $\overline{\Phi}$ in \eqref{wak G hom}. 
\end{corollary}
\begin{proof}
By definition of $\mc{L}$ we get
$$
\begin{aligned}
q_{\mathcal L(u,v)}&=q_{(-u/2,v)}=\left(-\frac12u\right)^2+\left(-\frac12u\right)'+v\\
&=\frac14u^2-\frac12u'+v=C_{(u,v)}.
\end{aligned}
$$
Thus the projective connection associated with the oper $[\nabla^{\op}_{\mc{L}(u,v)}]$ coincides with the one associated with the central character \(\chi_{(u,v)}\), which proves the commutativity of the diagram.
\end{proof}

\section{Bosonization and comparison with other Wakimoto realizations}\label{sec:bosonization}
In this section we introduce the Friedan--Martinec--Shenker (FMS) bosonization, which provides a convenient realization of $\operatorname{Loc}M$, and relate our generalized Wakimoto realization to earlier constructions.
Our formulas \eqref{gen wakimoto} are uniform in the level, whereas the earlier realizations considered here were presented separately at noncritical and critical level.

At noncritical level, we use FMS bosonization to compare our realization with the construction of Semikhatov \cite{Semikhatov1994}, following the presentation in \cite{Adamovic2019}. At critical level, we give a direct comparison with the realization of Adamovi\'c, L\"u and Zhao \cite{AdamovicLuZhao2016}. In the latter case, we also explain the distinction between the two realizations concerning compatibility with the quasi-conformal structures introduced in Section~\ref{sec:transformations}.

The FMS bosonization will also be used in the next section to construct intertwiners and determine the isomorphism classes of generalized Wakimoto modules.

\subsection{Friedan–Martinec–Shenker bosonization}
Let us consider the Heisenberg Lie algebra generated by $p_n,q_n$, $n\in\Z$, and $\mathbf{1}$ with relations
$$[p_n,p_m]=n\delta_{n,-m}\mathbf{1},\qquad [q_n,q_m]=-n\delta_{n,-m}\mathbf{1},\qquad [p_n,q_m]=0,$$
where $\mathbf{1}$ is central. We denote
$$p(z)=\sum_{n\in\Z}p_nz^{-n-1},\qquad q(z)=\sum_{n\in\Z}q_nz^{-n-1}.$$
For $\lambda,\mu\in\mathbb C$ let $\Pi_{\lambda,\mu}$ be the Fock representation generated by the vector $|\lambda,\mu\rangle$, such that
$$p_0|\lambda,\mu\rangle=\lambda|\lambda,\mu\rangle,\qquad q_0|\lambda,\mu\rangle=-\mu|\lambda,\mu\rangle,\qquad \mathbf{1}|\lambda,\mu\rangle=|\lambda,\mu\rangle,$$
and
$$p_n|\lambda,\mu\rangle=q_n|\lambda,\mu\rangle=0\qquad n>0.$$
We introduce the translation operators 
$$\mc{T}_{\alpha}:\Pi_{\lambda,\mu}\longrightarrow\Pi_{\lambda+\alpha,\mu+\alpha},$$
such that
$$\mc{T}_{\alpha}|\lambda,\mu\rangle=|\lambda+\alpha,\mu+\alpha\rangle,$$
and commuting with all $p_n,q_n$, $n\neq 0$. It follows from these relations that the translation operators are invertible and that they satify
$$\mc{T}_{\alpha}p_0\mc{T}_{\alpha}^{-1}=p_0-\alpha,\qquad \mc{T}_{\alpha}q_0\mc{T}_{\alpha}^{-1}=q_0+\alpha.$$
For $n\neq0$ we denote
$$\phi_n=-\frac{p_n+q_n}{n},$$
so that
\beq\label{phi p q}
[\phi_n,p_m]=-\delta_{n,-m}, \quad [\phi_n,q_m]=\delta_{n,-m},\qquad n\neq 0,m\in\Z,
\eeq
and
\beq\label{phi_n properties}
[\phi_n,\phi_m]=0,\qquad\mc{T}_\alpha \phi_n\mc{T}_\alpha^{-1}=\phi_n,\qquad  n,m\neq 0.
\eeq
Let
$$\phi_+(z)=\sum_{n<0} \phi_nz^{-n},\qquad \phi_-(z)=\sum_{n>0} \phi_nz^{-n}.$$
In particular, $\phi(z)_-|\lambda,\mu\rangle=0$, and  
$$\phi(z)=\phi_+(z)+\phi_-(z)=\sum_{n\neq 0}\phi_nz^{-n}$$ 
satisfies 
$$\partial_z\phi(z)=p(z)+q(z)-\frac{p_0}{z}-\frac{q_0}{z}.$$ 
Following the usual exponential notation for lattice states, we write
$$e^{\alpha p+\alpha q}(z):\Pi_{\lambda,\lambda}\longrightarrow \Pi_{\lambda+\alpha,\lambda+\alpha}$$
by
$$e^{\alpha p+\alpha q}(z)=\mc T_\alpha e^{\alpha\phi_+(z)}e^{\alpha\phi_-(z)}.$$
The left-hand side denotes the vertex operator, not the ordinary exponential of $\alpha p(z)+\alpha q(z)$. For $\gamma\in\C$ put
$$\Pi_\gamma=\bigoplus_{n\in\Z}\Pi_{\gamma+n,\gamma+n},$$
The vertex operators are therefore operators
$$e^{\alpha p+\alpha q}(z):\Pi_\gamma\longrightarrow\Pi_{\gamma+\alpha},\qquad \alpha,\gamma\in\C,$$
and since  $\Pi_\gamma=\Pi_{\gamma+m}$, $m\in\Z$, we get
$$e^{m p+mq}(z):\Pi_\gamma\longrightarrow\Pi_{\gamma},$$
for every $m\in\Z$. The Friedan–Martinec–Shenker (FMS) bosonization \cite{FMS1986} is equivalent to the following statement \cite[Ch. 7]{fr07}. 
\begin{lemma}
The vector space $\Pi_0$ admits a vertex algebra structure, generated by the fields, $p(z)$, $q(z)$, $e^{n p+nq}(z)$, $n\in\Z$.  The assignment
$$a^n(z)=e^{n p+nq}(z),\,n\in\Z,\qquad a^*(z)=-:p(z)e^{-p-q}(z):,$$
defines an isomorphism of vertex algebras bewteen $\operatorname{Loc}M$ and $\Pi_0$. For $\beta\in\C$, the space $\Pi_\beta$ is a module over $\Pi_0$, and the field
$$a^\beta(z)=e^{\beta p+\beta q}(z):\Pi_0\longrightarrow \Pi_\beta$$
is well-defined.
\end{lemma}
Writing
$$a^\beta(z)=\sum_{m\in\Z}a^\beta_{(m)}z^{-m-1},\qquad a^\beta_{(m)}\in\operatorname{Hom}_{\C}(\Pi_0,\Pi_\beta),$$
we have $a^\beta(z)\vac=|\beta,\beta\rangle+O(z)$. Thus its constant term is the state
$$a^\beta:=a^\beta_{(-1)}\vac=|\beta,\beta\rangle,$$
which we also denote by $e^{\beta p+\beta q}$. In particular, for $n\in\Z$, the FMS isomorphism identifies the previously defined state $a^n\in\operatorname{Loc}M$ with $e^{np+nq}=|n,n\rangle$. Under FMS bosonization, the generalized Wakimoto realization at arbitrary level $k$ takes the form
\begin{subequations}\label{wakimoto fms}
\begin{align}
\widetilde{\omega}_k(e)&=e^{p+q},\\
\widetilde{\omega}_k(h)&=-2q+b,\\
\widetilde{\omega}_k(f)&=
\left((k+1)(p_{-1}^{\,2}-p_{-2})+(k+2)p_{-1}q_{-1}
-p_{-1}b_{-1}+d_{-2}\right)e^{-p-q}.
\end{align}
\end{subequations}
Here the modes in the last expression act on the state $a^{-1}=e^{-p-q}$.

\subsection{Noncritical level} \label{Noncritical level}
For this comparison we assume $k\neq0,-2$ and we set $d=0$ in \eqref{wakimoto fms}, thus recovering the standard Wakimoto realization.  Following \cite{Adamovic2019}, introduce
$$\gamma=p+q-\frac{b}{k+2},\qquad\mu=-q+\frac b2,\qquad\nu=-\frac{k}{2}p-\frac{k+2}{2}q+\frac b2.$$
These are mutually commuting Heisenberg generators, with
$$[\gamma_\lambda\gamma]=\frac{2}{k+2}\lambda,\qquad [\mu_\lambda\mu]=\frac{k}{2}\lambda,\qquad [\nu_\lambda\nu]=-\frac{k}{2}\lambda,$$
and in these generators the Wakimoto currents take the form
\begin{subequations}\label{fms wakimoto}
\begin{align}
\omega_k(e)&=e^{\frac{2}{k}(\mu-\nu)},\\
\omega_k(h)&=2\mu,\\
\omega_k(f)&= \left( (k+2)(L_\gamma)_{(-1)}-\nu_{-1}^{\,2}-(k+1)\nu_{-2} \right)e^{-\frac{2}{k}(\mu-\nu)},
\end{align}
\end{subequations}
where
\[
L_\gamma=
\frac{k+2}{4}:\gamma^2:
-\frac{k+1}{2}\partial\gamma.
\]
The field $L_\gamma$ is a Feigin--Fuchs field of central charge
\[
c_k=1-\frac{6(k+1)^2}{k+2},
\]
and it commutes with the lattice vertex algebra $\Pi_{\mathrm{SA}}$ generated by $\mu,\nu$ and $e^{\pm\frac{2}{k}(\mu-\nu)}$. The dependence of the currents on $\gamma$ occurs only through the Virasoro field $L_\gamma$, and replacing $L_\gamma$ by the abstract generator $\omega$ of the universal Virasoro vertex algebra $\operatorname{Vir}^{c_k}_0$ gives the embedding
\[
\Phi_k:
V_k(\slt)\longrightarrow
\operatorname{Vir}^{c_k}_0\otimes\Pi_{\mathrm{SA}}
\]
of Semikhatov \cite{Semikhatov1994}, stated in \cite{Adamovic2019}. Its defining formulas are the expressions \eqref{fms wakimoto} with $L_\gamma$ replaced by $\omega$. In particular, this embedding is formulated independently of the specific Feigin--Fuchs realization of its Virasoro factor.

We now restore the independent Witt generator $d$.
The field $d/(k+2)$ satisfies the Virasoro relations with
central charge zero and commutes with $\gamma,\mu,\nu$
and $a^{\pm1}$. Consequently,
$$\mathcal V_k=L_\gamma+\frac{d}{k+2}$$
is again a Virasoro field of central charge $c_k$, commuting with $\Pi_{\mathrm{SA}}$. Realizings the auxiliary Virasoro generator of $\Phi_k$ by $\omega\longmapsto\mathcal V_k$ gives
\begin{align*}
\Phi_k(f)\longmapsto{}&\left( (k+2)(\mathcal V_k)_{(-1)} -\nu_{-1}^{\,2}-(k+1)\nu_{-2}\right)a^{-1}\\
&=\omega_{k}(f)+da^{-1}=\widetilde{\omega}_k(f).
\end{align*}
Together with the unchanged expressions for $e$ and $h$, this recovers, for $k\neq 0,-2$, our generalized Wakimoto realization \eqref{gen wakimoto}. Thus the Feigin--Fuchs choice $\omega\mapsto L_\gamma$
recovers the standard Wakimoto realization used in the derivation of the Semikhatov--Adamovi\'c formulas, whereas the choice $\omega\mapsto L_\gamma+d/(k+2)$ recovers our generalized realization.

\subsection{Critical level}
At $k=-2$, the realization of Adamovi\'c, L\"u and Zhao \cite[Proposition~11.3]{AdamovicLuZhao2016} reads, in our
notation,
\[
\Phi_{-2}:
V_{-2}(\slt)\longrightarrow
\operatorname{Loc}M\otimes Z(V_{-2}(\slt)),
\]
with
\begin{align*}
\Phi_{-2}(e)&=a,\\
\Phi_{-2}(h)&=-2:a^*a:,\\
\Phi_{-2}(f)&=
-:(a^*)^2a:-2\partial a^*+Sa^{-1},
\end{align*}
where $S$ denotes a generator of the center. Since at critical level the auxiliary factors are commutative, the assignment
\[
\iota:
Z(V_{-2}(\slt))
\longrightarrow
\pi^0_0\otimes\operatorname{Witt}^0_0,
\qquad
S\longmapsto\frac14b^2-\frac12\partial b+d
\]
defines a vertex-algebra homomorphism. Put
\[
\Psi=
(\operatorname{id}_{\operatorname{Loc}M}\otimes\iota)
\circ\Phi_{-2}.
\]
The field $b$ is central at critical level, so the
automorphism $U_s$ can be specialized to $s=-b/2$.
The resulting automorphism $U_{-b/2}$ fixes $a,b,d$
and sends
\[
a^*\longmapsto a^*-\frac b2a^{-1}.
\]
Its action on the currents gives
\begin{align*}
U_{-b/2}\Psi(e)&=a,\\
U_{-b/2}\Psi(h)&=-2:a^*a:+b,\\
U_{-b/2}\Psi(f)&=
-:(a^*)^2a:-2\partial a^*+ba^*
+\left(\iota(S)-\frac14b^2+\frac12\partial b\right)a^{-1}\\
&=-:(a^*)^2a:-2\partial a^*+ba^*+da^{-1}.
\end{align*}
Hence
$$\widetilde\omega_{-2}=U_{-b/2}\circ(\operatorname{id}_{\operatorname{Loc}M}\otimes\iota)\circ\Phi_{-2}.$$
We make a comment on transformation laws.  As proved in Section~\ref{sec:transformations}, at any level $k$ the homomorphism $\widetilde\omega_k$ preserves the quasi-conformal structures considered in
this paper and, at noncritical level, it preserves the corresponding conformal structures. The critical embedding $\Phi_{-2}$ does not preserve the above chosen structures. This is consistent with the fact that the automorphism $U_{-b/2}$, appearing in the above factorization, is not quasi-conformal for our structures: the specialization $s=-b/2$ identifies a field transforming
as a one-form with one transforming as the coefficient of a connection on $\Omega^{1/2}$.

\begin{remark}\label{rem:adamovic2}
After specializing $b(z)$ to $u(z)$, the parameter $-b/2$ in the above factorization becomes $-u/2$. Indeed, setting $q=C_{(u,v)}$, we have
$$G_{-u/2}(0,q)=(u,v).$$
Thus $(0,q)$ is the unique representative in the orbit of $(u,v)$ with vanishing Cartan parameter. The condition $u=0$ is not preserved by formal coordinate changes, since $u$ transforms as the coefficient of a connection.

The embedding $\Phi_{-2}$ of Adamovi\'c, L\"u and Zhao allows the central field to be specialized to any $q\in\mc K$. Taking $\operatorname{Loc}M$ itself as the module over the localized Weyl factor gives $\mc W_{(0,q)}$.\footnote{To construct non-degenerate Whittaker modules, Adamovi\'c, L\"u and Zhao use instead a Whittaker module over $\operatorname{Loc}M$ and a parameter $q$ with a pole of order three; see \cite[Theorem~11.4]{AdamovicLuZhao2016}.} Thus the modules $\mc W_{(0,q)}$ realize every continuous character of the completed critical center, but they do not exhaust the isomorphism classes in $\genWak$: for $q=C_{(u,v)}$, the modules $\mc W_{(u,v)}$ and $\mc W_{(0,q)}$ need not be isomorphic; see Theorem~\ref{thm:isomorphism-wakimoto}.
\end{remark}

\section{Isomorphisms of generalized Wakimoto modules}\label{sec:isomorphism}
As shown in Section~\ref{sec:center}, two generalized Wakimoto modules have the same central character if and only if they lie in the same $G_{\mc K}$-orbit. It is therefore natural to ask when two modules in the same orbit are isomorphic as $\slth$-modules. The finite-dimensional construction of Section~\ref{sec:fd} suggests an approach to this question: there the intertwiner involves a complex power $\partial^s$, while in the affine setting the FMS bosonization allows us to consider the corresponding complex powers $a^s(z)$.

Using this bosonization, we construct explicit intertwiners, allowing for a shift of FMS sector. The action of the Cartan modes gives necessary conditions for an isomorphism in the original sector. Together, these results yield a complete isomorphism criterion for the family $\genWak$, with a geometric interpretation in terms of opers and gauge classes of connections on $\Omega^{1/2}(D^\times)$. Finally, we use the intertwiners to identify highest weight vectors in suitable FMS sectors.

\subsection{Intertwiners in FMS sectors}
From the explicit expression  \eqref{Us} of the automorphism $U_s$, we know that the fields corresponding to the $U_s$-twisted module $\left(\mc{W}_{(u,v);\sigma}\right)^{U_s}$ introduced in \eqref{Us twisted module} are
$$Y_{\left(\mc{W}_{(u,v);\sigma}\right)^{U_s}}(a^n,z)=a^n(z),\qquad Y_{\left(\mc{W}_{(u,v);\sigma}\right)^{U_s}}(a^*,z)=a^*(z)+\sigma(z)a^{-1}(z),$$
with $n\in\Z$. We now ask whether the automorphism $U_s$ admits an implementation at the level of generalized Wakimoto modules.  Fix $\sigma\in\mc{K}$. Necessarily, an implementation $U_\sigma$ of the $U_s$-twist must satisfy
$$U_\sigma a^n(z)U_\sigma^{-1}=a^n(z),\qquad U_\sigma a^*(z)U_\sigma^{-1}=\bigl(a^*(z)+\sigma(z)a^{-1}(z)\bigr),$$
and since in the FMS bosonization we have $a^n(z)=V_{n,n}(z)$, the former of the above identities suggests that $U_\sigma$ should be constructed from $\sigma(z)$ and $\phi(z)$.  It turns out that the construction depends on the decomposition of $\sigma(z)\in\mc{K}=\C((z))$ in
$$\C((z))=\C[[z]]\oplus\C z^{-1}\oplus z^{-2}\C[z^{-1}],$$
and that the action of $U_\sigma$ might not preserve the factor $\operatorname{Loc}M\simeq\Pi_0$ in the generalized Wakimoto module. To this aim, for $\alpha\in\C$ we define the generalized Wakimoto module in the sector $\Pi_\alpha$ as
\beq\label{W alpha u v}
\mc{W}^\alpha_{(u,v)}=\Pi_\alpha\otimes\C_u\otimes\C_v.
\eeq
Since $\Pi_n=\Pi_0\simeq\operatorname{Loc}M$ for $n\in\Z$, we have that 
$$\mc{W}^n_{(u,v)}\simeq \mc{W}_{(u,v)},\qquad n\in\Z.$$
Similarly, we let
$$\mc{W}^\alpha_{(u,v);\sigma}=\Pi_\alpha\otimes\C_u\otimes\C_v\otimes\C_\sigma,$$
and we consider the $U_s$-twisted module
$$\left(\mc{W}^\alpha_{(u,v);\sigma}\right)^{U_s}\simeq \Pi_\alpha\otimes\C_u\otimes\C_v\otimes\C_\sigma.$$
We formulate the following lemma on the FMS factor $\Pi_\alpha$. All operators are understood to act trivially on the remaining tensor factors; equivalently, they are extended by tensoring with the identity.
\begin{lemma}\label{lemma U sigma}
For 
$$\sigma(z)=\sum_{m\in\Z}\sigma_mz^{-m-1}\in\mc{K}$$
let $D_\sigma:\Pi_0\longrightarrow\Pi_0$ be given by
$$D_\sigma=\res_{z=0}\sigma(z)\phi(z)dz=\sum_{m\neq 0}\sigma_{-m}\phi_m.$$
\begin{enumerate}[(i)]
\item The operator $D_\sigma$ satisfies the relations
\begin{subequations}\label{D sigma relations}
\begin{align}
[D_\sigma,a^n(z)]&=0,\label{D sigma an}\\
[D_\sigma,a^*(z)]&=\left(\sigma(z)-\frac{\sigma_0}{z}\right)a^{-1}(z),\label{D sigma a*}
\end{align}
\end{subequations}
with $n\in\Z$.
\item If $\sigma(z)\in z^{-1}\C[[z]]$ then the operator
\beq\label{U sigma}
U_\sigma=\mc{T}_{\sigma_0}e^{D_\sigma}:\Pi_0\longrightarrow \Pi_{\sigma_0}
\eeq
is well-defined, and it satisfies the relations
\begin{subequations}\label{exp D sigma relations}
\begin{align}
U_\sigma a^n(z)U_\sigma^{-1}&=a^{n}(z),\qquad \qquad \qquad n\in\Z,\\
U_\sigma a^*(z)U_\sigma^{-1}&=a^{*}(z)+\sigma(z)a^{-1}(z).
\end{align}
\end{subequations}
as identities in $\End(\Pi_{\sigma_0})[[z,z^{-1}]]$.
\end{enumerate}
\end{lemma}
\begin{proof}
\begin{enumerate}[(i)]
\item The map $D_\sigma$ is well-defined: since $\sigma\in\mc{K}$ only a finite number of terms with $m<0$ are nonzero, while for $m>0$ every $v\in\Pi_0$ we have  $\phi_mv=0$ for $m$ sufficiently large.  The identity \eqref{D sigma an} follows from the definition $a^n(z)=V_{n,n}(z)$ and from the properties  \eqref{phi_n properties}. For \eqref{D sigma a*}, note that we can write
$$a^*(z)=-:p(z)a^{-1}(z):,$$
so that, using \eqref{D sigma an}, we obtain
$$[D_\sigma,a^*(z)]=-[D_\sigma,:p(z)a^{-1}(z):]=-:[D_\sigma,p(z)]a^{-1}(z):.$$
Moreover, due to  \eqref{phi p q}  we get
$$[\phi_m,p(z)]=\sum_{k\in\Z}[\phi_m,p_{k}]z^{-k-1}=-\sum_{k\in\Z}\delta_{m,-k}z^{-k-1}=-z^{m-1},$$
for every $m\neq 0$, so that
$$[D_\sigma,p(z)]=\sum_{m\neq 0}\sigma_{-m}[\phi_m,p(z)]=-\sum_{m\neq 0}\sigma_{-m}z^{m-1}=\frac{\sigma_0}{z}-\sigma(z).$$
\item Let $\sigma(z)=\sigma_0/z+\tau(z)$, with $\tau(z)\in\C[[z]]$, so that
$$D_\sigma=\sum_{m>0}\sigma_{-m}\phi_m=D_\tau.$$
Since the only the elements $\phi_m$ which appear in  $D_\tau$ are those with $m>0$, the exponential
$$e^{D_\tau}:\Pi_0\longrightarrow\Pi_0,$$
is well defined, and due to \eqref{D sigma relations} it satisfies
$$e^{D_\tau}a^n(z)e^{-D_\tau}=a^n(z),\qquad e^{D_\tau}a^*(z)e^{-D_\tau}=a^*(z)+\tau(z)a^{-1}(z).$$
On the other hand, from the properties of the translation operator $\mc{T}_\alpha$ we obtain
$$\mc{T}_{\alpha}a^n(z)\mc{T}_{\alpha}^{-1}=a^n(z),\qquad\mc{T}_{\alpha}p(z)\mc{T}_{\alpha}^{-1}=p(z)-\frac{\alpha}{z},$$
and therefore
$$\mc{T}_{\alpha}a^*(z)\mc{T}_{\alpha}^{-1}=a^*(z)+\frac{\alpha}{z}a^{-1}(z).$$
It follows from this that the operator \eqref{U sigma}satisfies
$$U_\sigma a^n(z)U^{-1}_\sigma=a^n(z)$$
for $n\in\Z$, and
$$U_\sigma a^*(z)U^{-1}_\sigma=\mc{T}_{\sigma_0}e^{D_\sigma}a^*(z)e^{-D_\sigma}\mc{T}_{\sigma_0}^{-1}=a^*(z)+\sigma(z)a^{-1}(z).$$
\end{enumerate}
\end{proof}
We can now describe a class of isomorphisms between gauge-equivalent generalized Wakimoto modules.
\begin{proposition}\label{prop: Usigma}
Let $\sigma(z)\in z^{-1}\C[[z]]$, and let $\sigma_0=\res\sigma(z)dz$. The operator $U_{-\sigma}$ induces an isomorphism of $\slth$-modules
\beq\label{W G sigma sim Wc}
U_{-\sigma}:\mathcal W_{G_\sigma(u,v)}\xrightarrow{\sim}\mathcal W^{-\sigma_0}_{(u,v)},
\eeq
where $G_\sigma$ is given by \eqref{Gsigma}. If $\sigma_0\in\Z$ then $\Pi_{-\sigma_0}=\Pi_0$, and hence
$$U_{-\sigma}:\mc{W}_{G_\sigma(u,v)}\xrightarrow{\sim}\mc{W}_{(u,v)}.$$
\end{proposition}
\begin{proof} From Lemma \ref{lemma U sigma}, we have that after tensoring with the identity on $C_u\otimes\C_v\otimes\C_\sigma$, the operator $U_\sigma$ induces an isomorphism
\beq\label{U W W}
U_\sigma:\mc{W}_{(u,v);\sigma}\longrightarrow\left(\mc{W}^{\sigma_0}_{(u,v);\sigma}\right)^{U_s}.
\eeq
Now $\mc{W}_{(u,v);\sigma}\simeq \mc{W}_{(u,v)}$, while we know from Lemma \ref{lem:Us-twist-wakimoto} that $\left(\mc{W}_{(u,v);\sigma}\right)^{U_s}\simeq \mc{W}_{G_\sigma(u,v)}$, and in a similar way we can prove
$$\left(\mc{W}^\alpha_{(u,v);\sigma}\right)^{U_s}\simeq \mc{W}^\alpha_{G_\sigma(u,v)},$$ 
for any $\alpha\in\C$, as $\slth$-modules. Thus \eqref{U W W} implies $\mc{W}_{(u,v)}\simeq\mc{W}^{\sigma_0}_{G_\sigma(u,v)}.$ Since $G_{\sigma}^{-1}=G_{-\sigma}$ we obtain
$$U_{-\sigma}:\mc{W}_{G_\sigma(u,v)}\xrightarrow{\sim}\mc{W}^{-\sigma_0}_{G_{-\sigma}G_\sigma(u,v)}\simeq\mc{W}^{-\sigma_0}_{(u,v)}.$$
The case $\sigma_0\in\Z$ follows immediately.
\end{proof}

A few comments are in order.  For $\sigma\in\mc{K}$, the operator $D_\sigma$ is still well-defined on the algebraic FMS space \(\Pi_0\). However, if \(\sigma\) has a pole of order at least two, then \(D_\sigma\) contains negative-index modes \(\phi_{-m}\). Consequently, its exponential generally produces infinite sums of states and is naturally interpreted as a map
$$e^{D_\sigma}:\Pi_0\longrightarrow\widehat{\Pi}_0$$
with values in a suitable completion $\widehat{\Pi}_0$ of $\Pi_0$. We do not develop this completed version here.  Finally, the additivity relation $G_{\sigma_1}\circ G_{\sigma_2}=G_{\sigma_1+\sigma_2}$ allows us to treat separately the three components of the Laurent
expansion of the gauge parameter. Namely, writing
$$\sigma(z)=\tau(z)+\frac{c}{z}+\rho(z),\qquad\tau(z)\in\C[[z]],\quad c\in\C,\quad\rho(z)\in z^{-2}\C[z^{-1}],$$
we have
$$G_\sigma=G_{\tau}\circ G_{c/z}\circ G_{\rho}.$$
The regular component is implemented inside the sector $\Pi_0\simeq\operatorname{Loc}M$ and gives an isomorphic Wakimoto module. The simple-pole component is responsible for the sector shift $\Pi_0\to\Pi_c$. The component with higher-order poles requires the completed FMS space mentioned above.

\subsection{Isomorphism classes of generalized Wakimoto modules}
Combining the description of central characters with the intertwiners constructed above and the action of the Cartan modes, we obtain the following isomorphism criterion for generalized Wakimoto modules.
\begin{theorem}\label{thm:isomorphism-wakimoto}
Let $u,v\in\mc K$.
\begin{enumerate}[(i)]
\item For $\sigma\in\mc K$, the modules
$\mc W_{G_\sigma(u,v)}$ and $\mc W_{(u,v)}$
are isomorphic as $\slth$-modules if and only if
\beq\label{sigma isom}
\sigma\in\mathbb Zz^{-1}+\mc O.
\eeq

\item For $\widetilde u,\widetilde v\in\mc K$, the modules
$\mc W_{(u,v)}$ and $\mc W_{(\widetilde u,\widetilde v)}$
are isomorphic as $\slth$-modules if and only if
\beq\label{C u condition}
C_{(u,v)}=C_{(\widetilde u,\widetilde v)}
\qquad\text{and}\qquad
u-\widetilde u\in2\mathbb Zz^{-1}+\mc O.
\eeq
\end{enumerate}
\end{theorem}%
\begin{proof}
\begin{enumerate}[(i)]
\item If $\sigma$ is of the form \eqref{sigma isom} then from Proposition \ref{prop: Usigma} it follows that the generalized Wakimoto modules $\mc{W}_{(u,v)}$ and $\mc{W}_{G_\sigma(u,v)}$ are isomorphic. Conversely, let $\mc{W}_{(u,v)}$ and $\mc{W}_{G_\sigma(u,v)}$ be isomorphic for some $\sigma\in \mc{K}$. From \eqref{wakimoto fms} it follows that the modes $h_n$ act on $\mc{W}_{(u,v)}$ and $\mc{W}_{G_\sigma(u,v)}$, respectively as
$$\rho_{(u,v)}(h_n)=-2q_n+u_n,\qquad \rho_{G_\sigma(u,v)}(h_n)=-2q_n+u_n-2\sigma_n.$$
Recall that $\mc{W}_{(u,v)}=\operatorname{Loc}M\otimes \C_u\otimes\C_v$ and that, in the $FMS$ bosonization, we have 
$$\operatorname{Loc}M\simeq \Pi_0=\bigoplus_{m\in\Z}\Pi_{m,m}.$$
Since $q_0|m,m\rangle=-m|m,m\rangle$ and $q_0$ commutes with all the oscillators, the spectrum of $\rho_{(u,v)}(h_0)$ in $\mc{W}_{(u,v)}$ is given by $u_0+2\Z$, and the spectrum of $\rho_{G_\sigma(u,v)}(h_0)$ in $\mc{W}_{G_\sigma(u,v)}$ is given by $u_0-2\sigma_0+2\Z$. An isomorphism preserves the spectrum, hence necessarily $\sigma_0\in\Z$. For $n\geq 1$, we know that $q_n$ acts locally nilpotently on $\Pi_0$, hence 
$$\rho_{(u,v)}(h_n)-u_n\operatorname{Id}=-2q_n$$ 
acts locally nilpotently on $\mc{W}_{(u,v)}$. The corresponding element acting on $\mc{W}_{G_\sigma(u,v)}$ is 
$$\rho_{G_\sigma(u,v)}(h_n)-u_n\operatorname{Id}=-2q_n-2\sigma_n\operatorname{Id},$$
but this is not a locally nilpotent operator unless $\sigma_n=0$, since
$$\bigl(\rho_{G_\sigma(u,v)}(h_n)-u_n\operatorname{Id}\bigr)^N|m,m\rangle=(-2\sigma_n)^N|m,m\rangle.$$
An isomorphism preserves local nilpotency, hence necessarily $\sigma\in z^{-1}\mc{O}$, and combining with the result for $n=0$ we get $\sigma\in \Z z^{-1}+\mc{O}$.
\item We know from Theorem \ref{thm:central-character-projective}(ii) that two generalized Wakimoto modules $\mc W_{(u,v)}$ and $\mc W_{(\widetilde u,\widetilde v)}$ have the same central character if and only if they belong to the same $G_{\mc{K}}$ orbit. If $\mc W_{(u,v)}$ and $\mc W_{(\widetilde u,\widetilde v)}$ are isomorphic, they have the same central character, and therefore there exists $\sigma\in\mc{K}$ such that $(\widetilde u,\widetilde v)=G_\sigma(u,v)$. Due to part (i) we have $\sigma\in \Z z^{-1}+\mc{O}$, and since $\tilde{u}=u_\sigma=u-2\sigma$ we get $\tilde{u}-u\in2\Z z^{-1}+\mc{O}$. Conversely, if \eqref{C u condition} holds then putting $\sigma=(u-\tilde{u})/2$ we get $\sigma\in \Z z^{-1}+\mc{O}$ and, moreoveor, $(\widetilde u,\widetilde v)=G_\sigma(u,v)$. From part (i) we conclude that $\mc W_{(u,v)}$ and $\mc W_{(\widetilde u,\widetilde v)}$ are isomorphic. 
\end{enumerate}
\end{proof}
The above result admits the following geometric interpretation. Let
$$\mc{O}^\times=\{g(z)=a_0+a_1z+\dots | a_0\neq 0\},$$
be the subset of invertible elements in $\mc{O}$. Then $\mc{K}^\times=\mc{K}\setminus\{0\}$ are the elements of the form
$$f(z)=z^{n}g(z),\qquad n\in\Z, g\in\mc{O}^\times,$$
and the set $\Z z^{-1}+\mc{O}$ appearing above can equivalently be written as
$$\Z z^{-1}+\mc{O}=\left\{\frac{f'}{f}\,|\,f\in\mc{K}^\times\right\}.$$
For a connection $\partial_z+w(z)\in\operatorname{Conn}(\Omega^\beta(D^\times))$, the gauge action of $f\in\mc{K}^\times$ is given by
$$\partial_z+w\mapsto f\left(\partial_z+w\right)f^{-1}=\partial_z+w-\frac{f'}{f}.$$
Consequently, the second condition in \eqref{C u condition}
is equivalent to gauge equivalence of the connections
\[
\partial_z-\frac12u(z),
\qquad
\partial_z-\frac12\widetilde u(z)
\]
on $\Omega^{1/2}(D^\times)$. We therefore obtain the following geometric description of the isomorphism classes.
\begin{corollary}\label{cor:geometric-classification-wakimoto}
The assignment
\[
\mc W_{(u,v)}
\longmapsto
\left(
\left[\partial_z-\frac12u\right],
\partial_z^2-C_{(u,v)}
\right)
\]
induces a canonical bijection between the isomorphism classes of generalized Wakimoto modules and
$$
\frac{\operatorname{Conn}
\bigl(\Omega^{1/2}(D^\times)\bigr)}
{\mc K^\times}
\times
\operatorname{ProjConn}(D^\times).
$$
Equivalently, two generalized Wakimoto modules are
isomorphic if and only if their associated
$\slt$-opers coincide and their associated connections
on $\Omega^{1/2}(D^\times)$ are gauge equivalent.
The bijection is compatible with formal coordinate changes.
\end{corollary}
\begin{proof}
The isomorphism criterion follows from
Theorem~\ref{thm:isomorphism-wakimoto} and the description
of logarithmic derivatives above.
To prove surjectivity, choose a representative
$\partial_z+p$ of a given gauge class and a projective
connection $\partial_z^2-q$. Setting
\[
u=-2p,\qquad v=q-p^2-p'
\]
gives a generalized Wakimoto module whose image under
the above assignment is
\[
\left([\partial_z+p],\,\partial_z^2-q\right).
\]Compatibility with coordinate changes follows from the
transformation laws of the associated connections
and projective connections.
\end{proof}
\begin{remark}
To each pair $(u,v)$ we associate the scalar differential
operator
\[
L_{(u,v)}=\partial_z^2-u(z)\partial_z-v(z).
\]
The transformation laws of $u$ and $v$ make this the local
expression of an operator
\[
L_{(u,v)}:\mc K\longrightarrow\Omega^2(D^\times).
\]
For $f\in\mc K^\times$, direct computation gives
\[
f^{-1}L_{(u,v)}f
=
L_{\left(u-2f'/f,\;v+uf'/f-f''/f\right)}
=
L_{G_{f'/f}(u,v)}.
\]
Thus Theorem~\ref{thm:isomorphism-wakimoto} can equivalently
be expressed as follows: two generalized Wakimoto modules
are isomorphic if and only if their associated operators
$L_{(u,v)}$ are conjugate by multiplication by an element
of $\mc K^\times$.
\end{remark}

\subsection{Highest weight vectors in generalized Wakimoto modules}
Recall that a vector $w$ in a $\slth$-module $N$ is a highest weight vector if
$$e_{n}w=0,\qquad h_{n+1}w=0,\qquad f_{n+1}w=0,\qquad n\geq 0,$$
together with
$$h_0w=\mu w,\qquad Kw=kw,$$
for some $\mu,k\in\C$, where $k$ is the level of $N$. If  $\mc{W}_{(u)}=M\otimes \C_u$ is a standard Wakimoto module with $\slth$-action, of critical level, induced by the fields \eqref{Y u}, then the vacuum vector $\vac\in\mathcal W_{(u)}$ is a highest weight vector if and only if 
$$u(z)\in z^{-1}\mathbb C[[z]],$$
see for instance \cite{FFT10} and references therein. Thus, in this case, the $\slth$-module generated by $\vac$ is a critical level highest weight module. The above condition on $u$ has a geometric interpretation in terms of the Miura transformation. With the convention used here, the coefficient of the corresponding $\slt$-oper is
$$q(z)=\frac14u(z)^2-\frac12u'(z).$$
Thus $u(z)\in z^{-1}\C[[z]]$ implies $q(z)\in z^{-2}\C[[z]]$. Conversely, every $q(z)\in z^{-2}\C[[z]]$ admits at least one formal Miura preimage $u(z)\in z^{-1}\C[[z]]$. Consequently, for every regular-singular oper $q(z)$, one may choose a Miura lift $u(z)$ such that the vacuum vector of $\mc{W}_{(u)}$ is highest weight.

The generalized realization behaves somewhat differently. For a generalized Wakimoto module $\mc{W}_{(u,v)}$ the coefficient of the corresponding oper is 
$$q(z)=\frac14u(z)^2-\frac12u'(z)+v(z),$$
and in order to get an oper with a regular singularity it is thus natural\footnote{This choice  is not unique, as for a fixed $q\in z^{-2}\mc{O}$ and arbitrary $u\in\mc{K}$ one can simply take $v=q-\frac14u^2+\frac12u'$.} to take $u\in z^{-1}\mc{O}$ and $v\in z^{-2}\mc{O}$.  The oper connection corresponding to such a choice
$$\nabla^{\op}_{\mc{L}(u,v)}=\partial_z+f-\frac12 u(z)h+v(z)e.$$
has at most a Fuchsian singularity at $z=0$ in the terminology of \cite{MR1}. In particular, the underlying connection has slope zero, with slope understood as in \cite{frgr09}. It turns out that for oper connections with a Fuchsian singularity, the vacuum vector $\vac\in\mc{W}_{(u,v)}$ is a highest weight vector provided $v\in z^{-1}\mc{O}$. If $\res zv(z)dz\neq 0$ then the vacuum in $\mc{W}_{(u,v)}$ is not a highest weight, but a highest weight vector can still be found in a generalized Wakimoto module $\mc{W}^c_{(u,v)}$ built as above from a shifted FMS sector $\Pi_c$, where $c\in\mathbb C$ is determined by the leading Laurent coefficients of $u$ and $v$.

Before stating the result we recall the expression of the normal ordering in terms of modes. For
$$A(z)=\sum_{m\in\mathbb Z}A_mz^{-m-\alpha}, \qquad B(z)=\sum_{m\in\mathbb Z}B_mz^{-m-\beta},$$
with \(\alpha,\beta\in\mathbb Z\), we have
$$:A(z)B(z):=\sum_{n\in\mathbb Z}:AB:_nz^{-n-(\alpha+\beta)},$$
where
\beq\label{:AB:n}
:AB:_n=\sum_{m\geq\alpha}A_{-m}B_{n+m}+\sum_{m\geq1-\alpha}B_{n-m}A_m.
\eeq
This is consistent with the usual identity $:A(z)B(z):=A_+(z)B(z)+B(z)A_-(z),$ with
$$A_+(z)=\sum_{m\leq -\alpha}A_mz^{-m-\alpha},\qquad A_-(z)=\sum_{m\geq 1-\alpha}A_mz^{-m-\alpha}.$$
\begin{lemma}\label{lem highest weight W  u v}
Let $u,v\in\mc{K}$, and let $\mc{W}_{(u,v)}$ be the corresponding generalized Wakimoto module. The vacuum vector $\vac\in\mc{W}_{(u,v)}$ is a highest weight vector for the $\slth$-action induced by the generalized Wakimoto map if and only if  $u,v\in z^{-1}\mc{O}$.
\end{lemma}
\begin{proof}
The computations involving $e(z)$ and $h(z)$ are identical to those in the classical Wakimoto realization,  implying the usual condition $u(z)\in z^{-1}\mc{O}$. For $f(z)$, the only new contribution is the term $v(z)a^{-1}(z)$. For completeness, we provide the full proof; we will repeatedly use \eqref{:AB:n}. Let
$$a^\beta(z)=\sum_{m\in\Z}a^\beta_mz^{-m-\beta},\qquad a^*(z)=\sum_{m\in\Z}a^*_mz^{-m},$$
with $\beta\in\Z$, and
$$u(z)=\sum_{m\in\Z}u_mz^{-m-1},\qquad v(z)=\sum_{m\in\Z}v_mz^{-m-2}.$$
In $\operatorname{Loc}M$ we have
$$a^\beta_m\vac=0,\quad m\geq 1-\beta,\qquad a^*_{m}\vac=0,\quad m\geq 1,$$ 
from which it follows that 
$$:a^*a:_m\vac=:(a^*)^2a:_m\vac=(\partial a^*)_m\vac=0,\qquad m\geq0,$$
where $(\partial a^*)_m=-ma^*_m$. Hence 
$$e_n\vac=a_n\vac=0,\qquad n\geq0,$$ 
while 
$$h_n\vac=-2:a^*a:_n\vac+u_n\vac=u_n\vac,\qquad n\geq 0,$$
from which we obtain $h_0\vac=u_0\vac$ and that $h_n\vac=0$ for all $n\geq 1$ if and only if $u(z)\in z^{-1}\mc{O}$. The last condition implies
$$:ua^*:_n\vac=0,\qquad n\geq 1.$$
Finally, for $n\geq 1$ we have
\begin{align*}
f_n\vac&=-:(a^*)^2a:_n\vac-2(\partial a^*)_n\vac+:ua^*:_n\vac+:va^{-1}:_n\vac\\
&=:va^{-1}:_n\vac.
\end{align*}
Since $a^{-1}(z)\vac=a^{-1}+O(z)$ with $a^{-1}\neq0$, the product $v(z)a^{-1}(z)\vac$ has the same pole order as $v(z)$ whenever $v(z)$ has a pole. Hence $f_n\vac=0$ for every $n\geq1$ if and only if $v(z)\in z^{-1}\mc O$.
\end{proof}
If $u(z)\in z^{-1}\mc{O}$ and $v(z)\in z^{-2}\mc{O}$, with  $\res zv(z)dz\neq 0$, then the vacuum vector in $\mc{W}_{(u,v)}$ is not a highest weight vector. We can find such a vector by using a translated  generalized Wakimoto module as in  \eqref{W alpha u v}, together with  an appropriate gauge:
\begin{proposition}
Let \(u\in z^{-1}\mc O\) and \(v\in z^{-2}\mc O\), with
$$u(z)=u_0z^{-1}+O(1),\qquad v(z)=v_0z^{-2}+O(z^{-1}).$$
\begin{enumerate}[(i)]
\item If $c\in\C$ satisfies the equation
\beq\label{eqc}
c^2+(u_0+1)c-v_0=0
\eeq
then the vector
\beq\label{ac prop}
a^c=|c,c\rangle\in\mc W^c_{(u,v)}
\eeq
is a highest weight vector, with $h_0a^c=(u_0+2c)a^c$ and $Ka^c=-2a^c$. In particular, if a solution $c=n\in\Z$, then \(a^n\) is a highest weight vector in \(\mc W_{(u,v)}\).
\item Conversely, if $a^c$ in \eqref{ac prop} is a highest weight vector, then $c$ satisfies \eqref{eqc}.
\end{enumerate}
\end{proposition}
\begin{proof}
Let $c\in\C$  be arbitrary, and consider the gauge $\sigma=-c/z$, for which $U_{-\sigma}=U_{c/z}=\mc{T}_c$.  By Proposition~\ref{prop: Usigma} we get an isomorphism
$$\mc{T}_c:\mathcal W_{G_\sigma(u,v)}\xrightarrow{\sim}\mathcal W^{-\sigma_0}_{(u,v)}=\mathcal W^c_{(u,v)},$$
and the vacuum vector $|0,0\rangle$ in $\mathcal W_{G_\sigma(u,v)}$ is mapped to
$$\mathcal T_c|0,0\rangle=|c,c\rangle=a^c.$$
Hence, $a^c\in \mathcal W^c_{(u,v)}$ is a highest weight vector if and only if $|0,0\rangle\in \mathcal W_{G_\sigma(u,v)}$ is a highest weight vector. For $\sigma(z)=-c/z$  the map \eqref{Gsigma} gives
$$u_\sigma(z)=u(z)+\frac{2c}{z}\in z^{-1}\mc{O},$$
and
$$v_\sigma(z)=v(z)-\frac{c}{z}u(z)-\frac{c^2+c}{z^2}=\frac{v_0-c(u_0+1)-c^2}{z^2}+\tau(z),$$
with $\tau(z)\in z^{-1}\mc{O}$.  Since $u_\sigma\in z^{-1}\mc O$, Lemma~\ref{lem highest weight W  u v} implies that the vacuum vector of $\mc W_{G_\sigma(u,v)}$ is a highest weight vector if and only if $v_\sigma\in z^{-1}\mc O$. By the above expression for $v_\sigma$, this is equivalent to \eqref{eqc}.

Moreover, the vacuum vector of $\mc W_{G_\sigma(u,v)}$ has $h_0$-eigenvalue $(u_\sigma)_0=u_0+2c$. Since $\mc T_c$ intertwines the affine actions and maps the vacuum to $a^c$, we obtain
$$h_0a^c=(u_0+2c)a^c,\qquad Ka^c=-2a^c,$$
where the second identity follows from the critical level. Finally, if $c=n$ is an integral solution of \eqref{eqc}, then $\Pi_n=\Pi_0$, so $a^n$ is a highest weight vector in $\mc W_{(u,v)}$ itself.
\end{proof}

\subsection*{Acknowledgements.}
I thank Beno\^{i}t Vicedo for helpful discussions at an early stage
of this project, and Davide Masoero for drawing my attention to
\cite{AdamovicLuZhao2016}.
The author is a member of GNFM (Gruppo Nazionale per la Fisica
Matematica) of INdAM (Istituto Nazionale di Alta Matematica).
Partial financial support from INFN (Istituto Nazionale di Fisica
Nucleare) through the project IS-CSN4 MMNLP (Mathematical Methods
in Non Linear Physics) is gratefully acknowledged.

\subsection*{Statement on the use of artificial intelligence}
During the preparation of this work, the author used ChatGPT (OpenAI) to clarify background material on vertex algebras, locate and discuss relevant literature, and revise the
exposition. Some of the arguments concerning module isomorphisms, including their interpretation in terms of scalar gauge transformations, were developed in discussions with ChatGPT. The author verified the arguments and calculations and takes full responsibility for the content of the manuscript.

\bibliographystyle{alpha}
\bibliography{biblio}

\end{document}